\documentclass[notitlepage,aps,prl,reprint,twocolumn,longbibliography,superscriptaddress]
{revtex4-1}
\usepackage{graphicx}
\usepackage{amsmath}
\usepackage{amssymb}
\usepackage{comment}
\usepackage[colorlinks, allcolors=blue]{hyperref}
\usepackage[all]{hypcap}
\usepackage[mathlines]{lineno}
\usepackage{physics}
\usepackage{braket}
\usepackage{wrapfig}
\usepackage{lipsum}
\usepackage[normalem]{ulem}
\usepackage{array}
\usepackage{bbold}
\usepackage{animate}
\usepackage{float}

\newcommand{\pref}[2]{\hyperref[#1]{\ref{#1}(#2)}}
\newcommand{\preff}[2]{\hyperref[#1]{\ref{#1}#2}}
\newcommand{\eqpref}[1]{\hyperref[#1]{(\ref{#1})}}

\newcommand{\squig}{{\raise.17ex\hbox{$\scriptstyle\sim$}}}

\begin{document}
	\title{Freezing and thermalization of quantum membrane states in dipolar Rydberg arrays}
\author{Matthew A. Krebs}
 \affiliation{Department of Physics, The Pennsylvania State University, University Park, Pennsylvania 16802, USA}
 \author{Sayak Guha Roy}
        \affiliation{Department of Physics and Astronomy, Rice University, Houston, TX 77005, USA}
\author{Chenxi Huang}
\affiliation{Department of Physics, The Pennsylvania State University, University Park, Pennsylvania 16802, USA}
\affiliation{Department of Physics, University of Illinois at Urbana-Champaign, Urbana, IL 61801-3080, USA}
\author{Vaibhav Sharma}
        \thanks{Present address: Rigetti Computing, Berkeley, CA, USA}
        \affiliation{Department of Physics and Astronomy, Rice University, Houston, TX 77005, USA}
        \affiliation{Smalley-Curl Institute, Rice University, Houston, TX 77005, USA}
\author{Qian Liang}
 \affiliation{Department of Physics, The Pennsylvania State University, University Park, Pennsylvania 16802, USA}
\author{Ethan Springhorn}
\affiliation{Department of Physics, The Pennsylvania State University, University Park, Pennsylvania 16802, USA}
\author{Ruiyu Li}
\affiliation{Department of Physics, The Pennsylvania State University, University Park, Pennsylvania 16802, USA}
\author{Mingsheng Tian}
\affiliation{Department of Physics, The Pennsylvania State University, University Park, Pennsylvania 16802, USA}
\author{Tao Chen}
        \thanks{Present address: School of Physics, Xi’an Jiaotong University, Xi’an, China}
\affiliation{Department of Physics, The Pennsylvania State University, University Park, Pennsylvania 16802, USA}
\affiliation{Department of Physics, University of Illinois at Urbana-Champaign, Urbana, IL 61801-3080, USA}
 
 \author{Kaden R.~A.~Hazzard}
 \email{kaden@rice.edu}
        \affiliation{Department of Physics and Astronomy, Rice University, Houston, TX 77005, USA}
        \affiliation{Smalley-Curl Institute, Rice University, Houston, TX 77005, USA}
\author{Bryce Gadway}
\email{bgadway@psu.edu}
 \affiliation{Department of Physics, The Pennsylvania State University, University Park, Pennsylvania 16802, USA}
	\date{\today}
 
\begin{abstract}
Dipole–dipole interactions drive collective phenomena across biology, chemistry, and physics---from resonant energy transfer in biomolecular assemblies to quantum optical effects in metallic nanostructures. In cold atoms and molecules, these long-range couplings can produce emergent quantum magnetism with unconventional properties. We explore the dynamics of recently predicted quantum membrane states in two-dimensional atom arrays augmented by a Rydberg-state synthetic dimension. We study how the competition between dipolar interactions and synthetic-space tunneling drives an order-disorder transition between frozen quantum membrane states and a free gas of Rydberg electrons. We further investigate how the unbinding of quantum membranes leads to thermalizing dynamics in the synthetic dimension, ushered in by rapid correlation spreading in real space. These studies demonstrate the rich quantum dynamics of interacting dipoles in higher-dimensional systems.
\end{abstract}

\maketitle
\let\origaddcontentsline\addcontentsline\renewcommand{\addcontentsline}[3]{}

Dimensionality has a central influence on the equilibrium and dynamical transport properties of quantum systems, determining, e.g., the existence or absence of insulator-metal transitions in disordered systems, the stability of solitonic states, and the presence of long-ranged ordered states in magnetic systems. The development of \textit{synthetic dimensions}~\cite{celi2014synthetic,boada_quantum_2012,ozawa_topological_2019,Hazz-SynthDim-Rev,Yuan:18,Yu-syndimrev-photonicsinsights-2025,Arguello-Luengo2024,Fabre_2024}, where coupling between internal degrees of freedom enables the simulation of dynamics along an auxiliary dimension, has had profound impacts on the experimental exploration of exotic scenarios, such as twisted boundaries~\cite{Chen2025-cage}, non-Abelian lattices~\cite{Liang2024,Cheng2025}, and four-dimensional systems~\cite{4D-qh}.

The unique, system-specific structure of interactions in internal space opens up possibilities for observing unique many-body phases~\cite{Barbarino2015,Barbarino_2016,Cenke-Interaction,geraghty2026fatefractionalcherninsulator} as well as new opportunities for quantum control~\cite{gorlach2025supercoherenceharnessinglongrangeinteractions}. For synthetic dimensions based on molecules~\cite{Raghuram2026} and Rydberg atoms~\cite{Kanungo2022}, it has been predicted~\cite{sundar_synthetic_2018,sundar_strings_2019,feng_quantum_2022,Sohail-finiteT} that the exchange interactions native to dipolar systems lead to many-body bound states dubbed quantum strings and membranes. Dipolar synthetic dimensions have been unique in their ability to host stable interactions along a large synthetic dimension, complementing work on few-level alkaline earth atoms~\cite{zhou2022observation}.

\begin{figure}[t!]
	\includegraphics[width=0.48\textwidth]{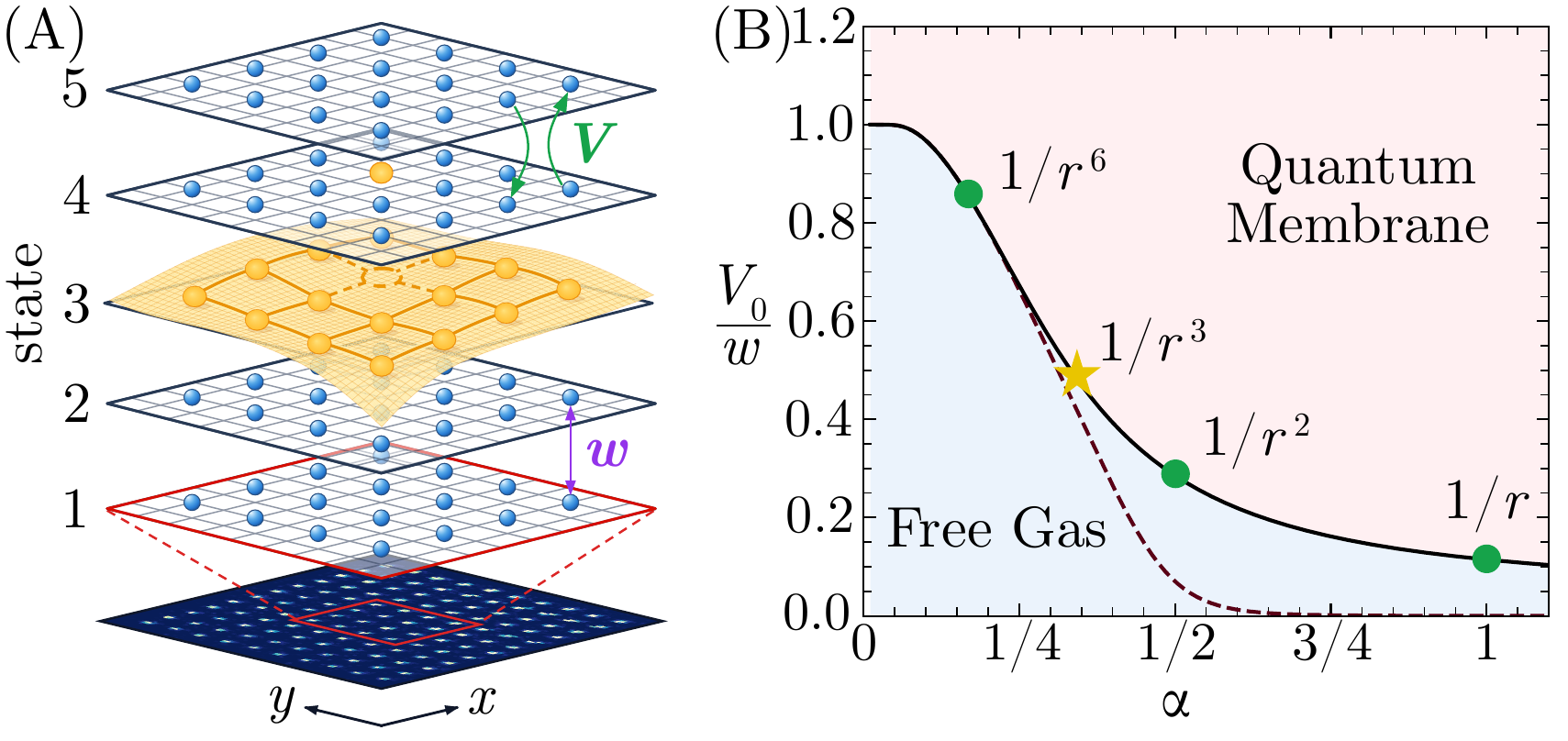}
        \centering
    \vspace{-15pt}
\caption{\textbf{Many-body phases of Rydberg excitations on a hybrid real-synthetic lattice.} 
\textbf{(A)}~Rydberg atoms in a two-dimensional array experience microwave-driven hopping (rate $w/h$) along an internal synthetic dimension. Pairwise ``flip-flop'' interactions lead to anti-correlated pair hopping (rate $V/h$). The interactions are roughly nearest-neighbor in synthetic space but have a power-law dependence on the real-space separation $r$, with $V(r)\propto r^{-1/\alpha}$ and $\alpha = 1/3$ ($V_0$ for nearest neighbors).
\textbf{(B)}~Schematic phase diagram (vs. $V_0/w$ and $\alpha$) featuring an uncorrelated free gas (FG) phase and self-bound quantum membrane (QM) phase.
Solid and dashed lines show the estimated FG-QM phase boundary, $(V_0/w)_c = 4/z$ with $z$ the connectivity of the central atom, for $L\times L$ square arrays with $L = 11$ and $10,001$, respectively. Markers indicate power laws $1/r^{6}$, $1/r^{2}$, and $1/r$ (green circles) and the dipolar $1/r^{3}$ of this work (gold star).}
\label{FIG:fig1}
\end{figure}

Here, we report the experimental exploration of highly excited quantum membrane states in two-dimensional (2D) Rydberg arrays through their nonequilibrium dynamics. We contrast the frozen dynamics of membrane states with the mobility of free atoms and bound pairs, and we study the interaction-driven transition from free dynamics to self-immobilization for 2D arrays and few-atom clusters.
We study correlation dynamics for quenches to the free-to-bound transition, finding a rapid rise and fall of long-ranged real-space correlations that ushers in an apparent thermalization in synthetic space.

\vspace{9 pt}

\noindent
\textbf{\textit{Experimental setup and model}}

\noindent
Our experiments start by initializing individual $^{87}$Rb atoms in 2D arrays of optical tweezers. Atoms are suddenly released from the tweezers and recaptured after 7~$\mu$s. During this release time, the atoms are excited to the Rydberg level $\ket{r_i}$ ($\ket{nL} = \ket{62S}$ with $\ket{J,m_J}=\ket{1/2,1/2}$), undergo microwave-driven dynamics within a manifold of Rydberg levels that constitutes an effective \textit{synthetic dimension}~\cite{Hazz-SynthDim-Rev}, and are then de-excited from $\ket{r_i}$ to the electronic ground state. De-excited atoms are then recaptured and detected via fluorescence imaging~\cite{SuppMats}.

Figure~\pref{FIG:fig1}{A} depicts the hybrid real-synthetic lattice spanned by the atomic real-space positions and the internal Rydberg levels. Rydberg electrons can move in this real-synthetic lattice in two ways. They undergo uncorrelated ``hopping'' between adjacent internal states, with a rate $w/h$. They also move via the dipolar exchange interactions (DEIs) between pairs of atoms residing at distinct real-space positions. The DEIs relate to a correlated anti-hopping process in the synthetic lattice, whereby pairs of Rydberg atoms swap their internal state through dipolar ``flip-flop'' interactions~\cite{Browaeys_2016}, relevant when the excitations occupy neighboring synthetic sites. Such DEIs proceed with a rate $V_{ij}/h  = (V_0/h) (d/ r_{ij})^{1/\alpha}$ that is long-ranged in real-space, with $V_0$ the DEI between nearest neighbor atoms of separation $d$, 
$r_{ij}$ the spatial separation between atoms with indices $i$ and $j$, and $\alpha = 1/3$ the dipolar power-law decay exponent indicated in Fig.~\pref{FIG:fig1}{B}. In 2D, the exponent $\alpha = 1/3$ is intermediate-ranged, giving rise to anomalous dynamics~\cite{Buchler-2012}, long-ranged ferromagnetic ordering~\cite{Chen2023}, and other unique properties~\cite{defenu-LR,Bornet2023,Block2024}.

We use microwave coupling to compose an internal space spanned by five Rydberg levels, as depicted in Fig.~\pref{FIG:fig1}{A}. This modest-sized synthetic lattice
displays the main phenomena associated with an extra, synthetic dimension. The synthetic sites are labeled as $\{\ket{1},\ket{2},\ket{3},\ket{4},\ket{5}\}\equiv\{\ket{61S},\ket{61P},\ket{62S},\ket{62P},\ket{63S}\}$, and atoms are initialized in $\ket{3}$, the central site. Following evolution, we use level-selective de-excitation followed by fluorescence imaging to measure the position-resolved occupation in a given Rydberg level, as in Refs.~\cite{Chen2024,Chen2024a,Chen2025-cage,huang-prx}.

The real-synthetic Hamiltonian for this system is
\begin{equation}\label{eqn:ham}
\begin{split}
    H = 
    & \ V_0\sum_{i < j}\sum_{m} \frac{c^{\dagger}_{m+1,i} c^{\dagger}_{m,j}c^{\phantom \dagger}_{m,i}c^{\phantom \dagger}_{m+1,j}}{(r_{ij}/d)^{1/\alpha} } \\
    & \ + w \sum_{i} \sum_{m} c^{\dagger}_{m+1,i} c^{\phantom \dagger}_{m,i}
     + \rm{h.c.} \ ,
\end{split}
\end{equation}
where $i,j$ denote atom array positions and $m$ is the internal state index.
By construction, we maintain approximate discrete translation symmetry along the synthetic dimension.
The hopping terms are all calibrated to a common value $w$, based on uniformized Rabi rates $\Omega$ ($w/h = \Omega / 2$) for each set of adjacent states.  Similarly, the choice of Rydberg levels yields approximately uniform DEIs between nearest-neighbors in the synthetic dimension, taking values of $V^{m,m+1}_0 \approx V_0$ for all $m$~\cite{huang-prx,SuppMats}.

\begin{figure}[t]
\includegraphics[width=0.48\textwidth]{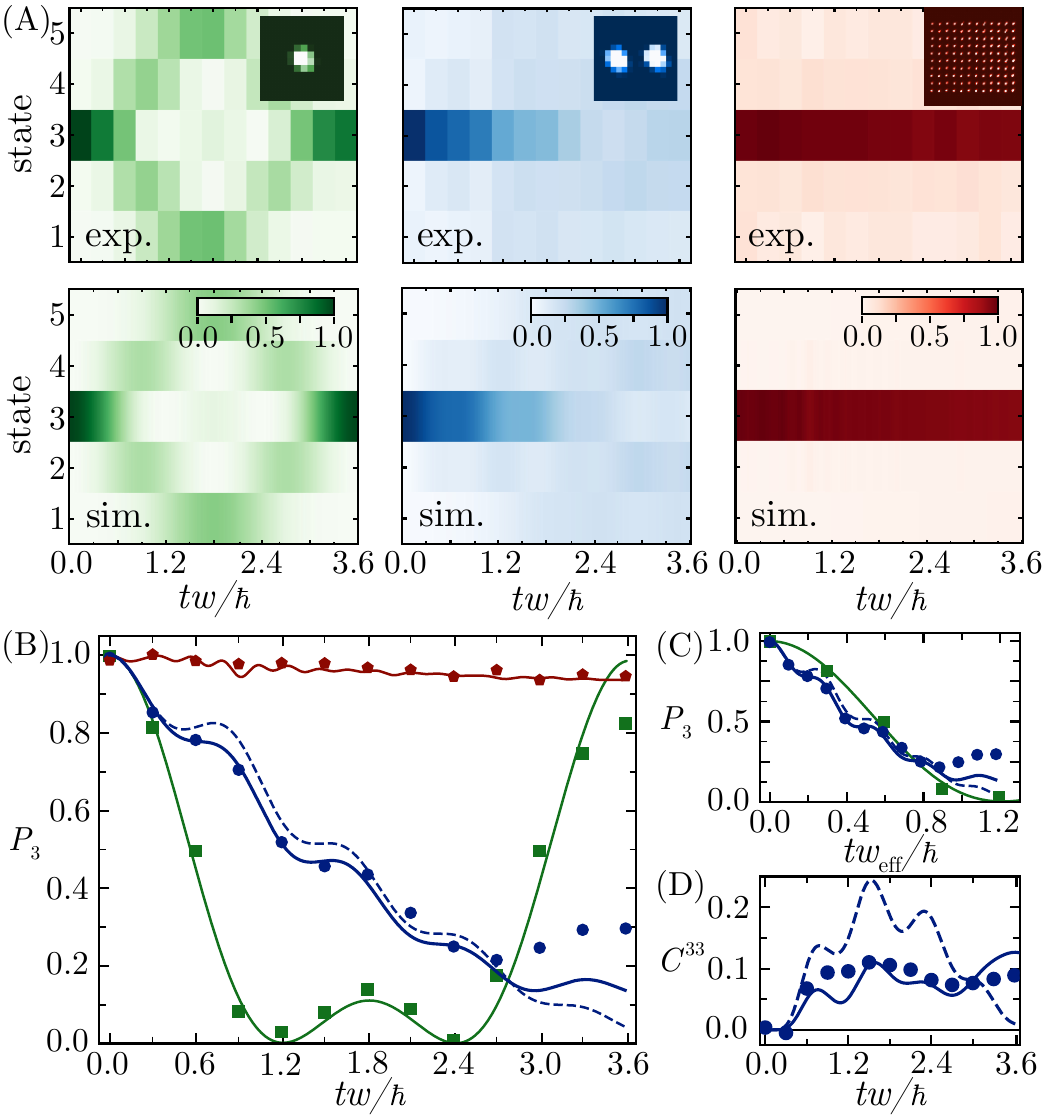}
\vspace{-13 pt}
        \centering
\caption{\textbf{Excitation dynamics in the synthetic dimension for one-, two-, and many-atom arrays.}
        All data use hopping rate $w/h=0.48(1)$~MHz and nearest-neighbor dipolar interaction $V_0/h = 2.89(4)$~MHz (10.8~$\mu$m spacing).
        \textbf{(A)}~State-resolved population dynamics for single atoms (left), pairs (middle), and $10\times12$ square arrays (right), measured (upper; insets, fluorescence images) and simulated (lower; models of (B)), with common color bars. Data are array-averaged measurements of states $\ket{1}$, $\ket{2}$, and $\ket{3}$, corrected for state preparation and measurement (SPAM) errors and symmetrized by setting $P_4 = P_2$ and $P_5 = P_1$~\cite{SuppMats}.
        \textbf{(B)}~$P_3$ dynamics for single atoms (green squares), pairs (blue circles), and arrays (red pentagons). Solid lines are our best models: TDVP for singles and $4\times6$ arrays (uniform exchange $V_0^{m,m+1}\equiv V_0$), and ED including failed excitations for pairs; the dashed line is the ideal pair~\cite{SuppMats}.
        \textbf{(C)}~Data from (B) for singles (green squares) and pairs (blue circles), with pairs scaled by their effective tunneling, $w_\textrm{eff} = 2 w^{2} / V_0$ (for $V_0 \gg w$).
        \textbf{(D)}~Connected correlator $C^{33}$ for the pairs (blue circles). The dashed line is the ideal pair; the solid line is a Monte Carlo simulation including thermal motion and SPAM errors~\cite{SuppMats}.
        Error bars are standard errors of the mean (SEM) from bootstrap methods~\cite{SuppMats}, typically smaller than the markers.}
\label{FIG:fig2}
\end{figure}

The many-body ground states of Eq.~\eqref{eqn:ham} have been explored theoretically in Refs.~\cite{sundar_synthetic_2018,sundar_strings_2019,feng_quantum_2022,Sohail-finiteT}. At the most basic level, the competition between uncorrelated hopping (kinetic terms) and correlated DEIs (interaction terms) drives a disorder-order transition for increasing $V_0/w$, with a ``free gas'' of excitations that move independently along the synthetic dimension giving way to self-bound quantum string and membrane states in 1D and 2D, respectively. The string and membrane states spontaneously break the discrete translation symmetry of the synthetic lattice
and are characterized by excitations that are bound together and effectively immobilized by kinetic constraints: low-order hopping processes are suppressed by interactions and even high-order processes are non-resonant~\cite{SuppMats}. Figure~\pref{FIG:fig1}{B} sketches the dependence of the 2D free gas-to-quantum membrane (FG-QM) transition on $V_0/w$ and $\alpha$, estimated from determining when the per-atom interaction energy $z V_0$  ($z$ the real-space connectivity, which depends both on the array geometry and the power-law exponent $\alpha$) is equal to the synthetic-space kinetic energy bandwidth of $4w$. 
Here, we probe the FG-QM transition through 
nonequilibrium quench experiments and simulations [exact diagonalization (ED) and time-dependent variational principle (TDVP)~\cite{PhysRevLett.131.150401,Haegeman_TDVP,PhysRevB.94.165116,SuppMats}].

\vspace{2 pt}

\noindent
\textbf{\textit{Frozen membranes and mobile bound pairs}}

\noindent
We first illustrate %
dynamics
along the synthetic dimension in a regime where single atoms, atom pairs, and atom arrays all display qualitatively different behavior.
Figure~\pref{FIG:fig2}{A} contrasts the measured and simulated population dynamics of individual atoms (left), isolated pairs (middle), and large 120-atom arrays (right). Experimental plots are symmetrized based on SPAM-corrected %
state
$\ket{1}$, $\ket{2}$, and $\ket{3}$ measurements~\cite{SuppMats}.
Figure~\pref{FIG:fig2}{B} further contrasts the state $\ket{3}$ population dynamics of singles, pairs, and arrays. All data are taken for $w/h \approx 0.5$~MHz and $V_0 \approx 5w$, with all atoms initialized in state $\ket{3}$.

The one-atom dynamics are characteristic of a simple 
quantum walk~\cite{Signoles2014,Chen2024a}, with population reflecting from the synthetic boundaries and refocusing at a time $t_r = (h/w)/\sqrt{3} \approx  1.2$~$\mu$s.
The Rydberg excitations of atom pairs similarly delocalize, however on a slower timescale, as captured by the simulation curves. These slow delocalizing dynamics, with apparent fast, small-amplitude oscillations, are indicative of the perturbative hopping of dipolar-bound pairs~\cite{Interlayer-pair,Preiss-QWalk}. The dynamics of singles and pairs, scaled according to their expected tunneling rates ($w_\textrm{eff} \approx2 w^2/V_0$ for pairs), are compared in Fig.~\pref{FIG:fig2}{C}.
We further characterize the correlations that develop as bound pairs collectively delocalize, plotting in Fig.~\pref{FIG:fig2}{D} the state $\ket{3}$ connected correlation $C^{33}_{ij} = \Braket{n_{3,i} n_{3,j}} - \Braket{n_{3,i}} \Braket{n_{3,j}}$~\cite{SuppMats}.
Finally, the delocalizing dynamics of singles and pairs are contrasted with the nearly-frozen dynamics of excitations in the 120-atom array, confined to the zero-energy product state of all atoms in state $\ket{3}$. This confined behavior
results from kinetic constraints imposed by dipolar interactions.

\begin{figure}[!t]
	\includegraphics[width=0.48\textwidth]{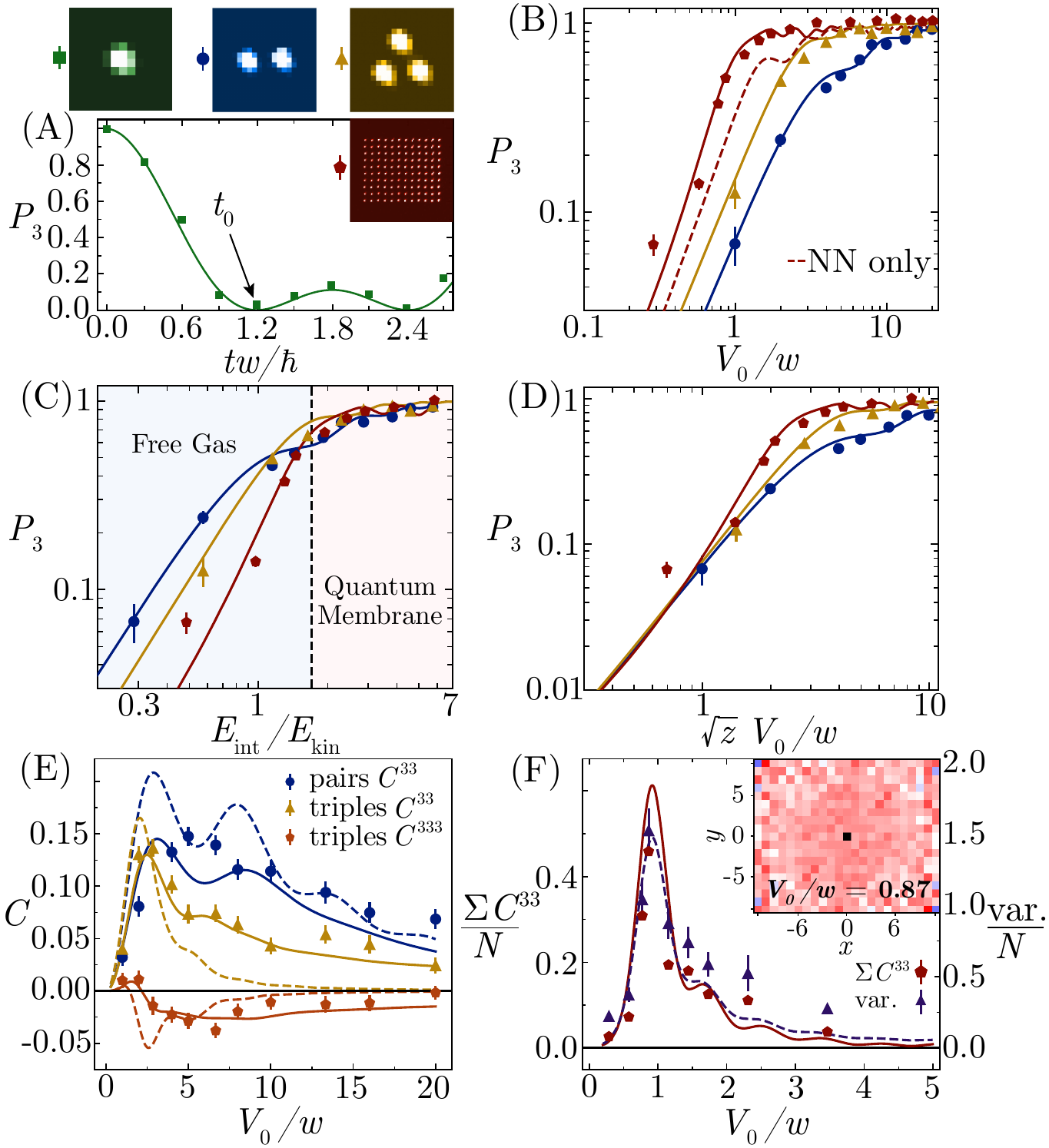}
    \vspace{-12 pt}
        \centering
\caption{\textbf{Interaction-induced immobilization and correlations of Rydberg excitations.}
    \textbf{(A)}~For single atoms (green squares), population initialized in state $\ket{3}$ reaches a minimum at time $t_{0} = h/(3\sqrt{3}w)$ (data from Fig.~\ref{FIG:fig2}).
    \textbf{(B to D)}~$P_3(t_0)$ for pairs (blue circles), triples (gold triangles), and arrays (red pentagons) versus $V_0/w$ (B), $E_{\rm{int}}/E_{\rm{kin}}$ (C), and $\sqrt{z}\,V_0/w$ (D). $w$ is tuned at fixed $V_0/h$ [1.89(3)~MHz for pairs and triples, 2.89(4)~MHz for the array]. $E_{\rm{int}} = z V_0$ is the interaction energy, $E_{\rm{kin}} = 2 \sqrt{3} w$ the synthetic-dimension bandwidth, and $z = 1$, 2, and $\bar{z}_{2D}\approx 5.86$ for pairs, triples, and the array. Lines are exact (pairs, triples) and $5\times7$ TDVP (array) simulations; the dashed line in (B) keeps only nearest-neighbor-in-space interactions. The dashed line in (C) marks the semiclassical estimate of the FG-QM transition~\cite{SuppMats}.
    \textbf{(E)}~Correlators $C^{33}$ for pairs (circles) and triples (triangles) and $C^{333}$ for triples (diamonds). Dashed lines are ideal simulations; solid lines add thermal motion and SPAM errors~\cite{SuppMats}.
    \textbf{(F)}~Summed correlators $\Sigma C^{33}/N$ (pentagons, left axis) and variances $\mathrm{var}/N$ (triangles, right axis) for the array, with TDVP (solid, dashed) over all sites of the $5\times7$ array; (B to D) use its central atom~\cite{SuppMats}. Inset: $C^{33}$ versus separation for $V_0/w = 0.87(1)$.
    Error bars are SEM based on bootstrap methods~\cite{SuppMats}.}
\label{FIG:fig3}
\end{figure}

\vspace{2 pt}

\noindent
\textbf{\textit{Thawing of dipolar-bound membrane states}}

\noindent
We now explore the interaction-dependence of the observed immobilization along the synthetic dimension. Focusing on short-time dynamics, we measure the probability for atoms to remain in state $\ket{3}$ at time $t_0 = t_r/3$, when non-interacting excitations first fully depart state $\ket{3}$ as seen in Fig.~\pref{FIG:fig3}{A}. With a fixed interaction strength $V_0$, we tune the interaction-to-hopping ratio
by varying $w$ and measuring at appropriately scaled %
times $t_0$.

For the 120-atom arrays, we observe in Fig.~\pref{FIG:fig3}{B} a fairly sharp crossover between interaction-driven immobilization and delocalization, occurring at $V_0 \approx w$. We compare the data to short-time TDVP simulations for somewhat smaller arrays ($5\times7$), finding good agreement. We also compare to TDVP simulations that 
truncate the longer-ranged DEI to nearest neighbors
(dashed line), which clearly overestimate the $V_0/w$ value required to induce freezing.
For contrast, we also study the response of atom trimers and pairs, which reveal similar delocalization-to-bound state transitions, albeit at larger values of $V_0/w$ and featuring less steep of a transition.

The regime of frozen dynamics at large $V_0/w$ can be understood to result from the kinetic energy (bandwidth) along the synthetic dimension, $E_\text{kin} = 2\sqrt{3}w$ (\textit{cf}. $4w$ for a many-state lattice), being dominated by an effective DEI energy barrier.
We can define the average interaction
shift to the elementary excitations -- states with a single atom displaced in the synthetic direction, superposed over all real-space locations,
$E_\text{int} =zV_0$. Here, the connectivity $z$ captures the effective number of real-space ``neighbors'' per atom. For the pairs ($z=1$) and trimers ($z=2$), $z$ is simply the number of nearest neighbors in space. For our 2D array, considering the average connectivity
$\bar{z} = \frac{1}{N_\text{real}}\sum_j \sum_{i\neq j} (a/r_{ij})^3 \approx 6.5$ 
and also accounting for the finite fraction of atoms excited to the Rydberg manifold ($\sim 90\%$~\cite{SuppMats}), we find $\bar{z}_{2D}\approx 5.86$.

Figure~\pref{FIG:fig3}{C} plots the population data and simulations against the interaction-to-kinetic energy ratio $E_\text{int}/E_\text{kin}$ for pairs, trimers, and arrays. With this scaling by connectivity, we find an approximate collapse of the transition from frozen to free behavior appearing at $E_\text{int}/E_\text{kin} \approx 1$, revealing the simple mechanism for the stability of interaction-confined membrane states (\textit{cf.} observations of collapse in Rydberg experiments with van der Waals interactions~\cite{bensch2026observationfarfromequilibriumscalingtransient}). When the excitations are non-confined, for $E_\text{int} < E_\text{kin}$, the pairs, trimers, and arrays show markedly different response. The behavior in this regime is better captured by a scaling of $\sqrt{z} (V_0/w)$, as shown in Fig.~\pref{FIG:fig3}{D}, which can be understood by perturbative dephasing arguments when $E_\text{int} \ll E_\text{kin}$~\cite{SuppMats}.

\begin{figure*}[!t]
	\includegraphics[width=0.98\textwidth]{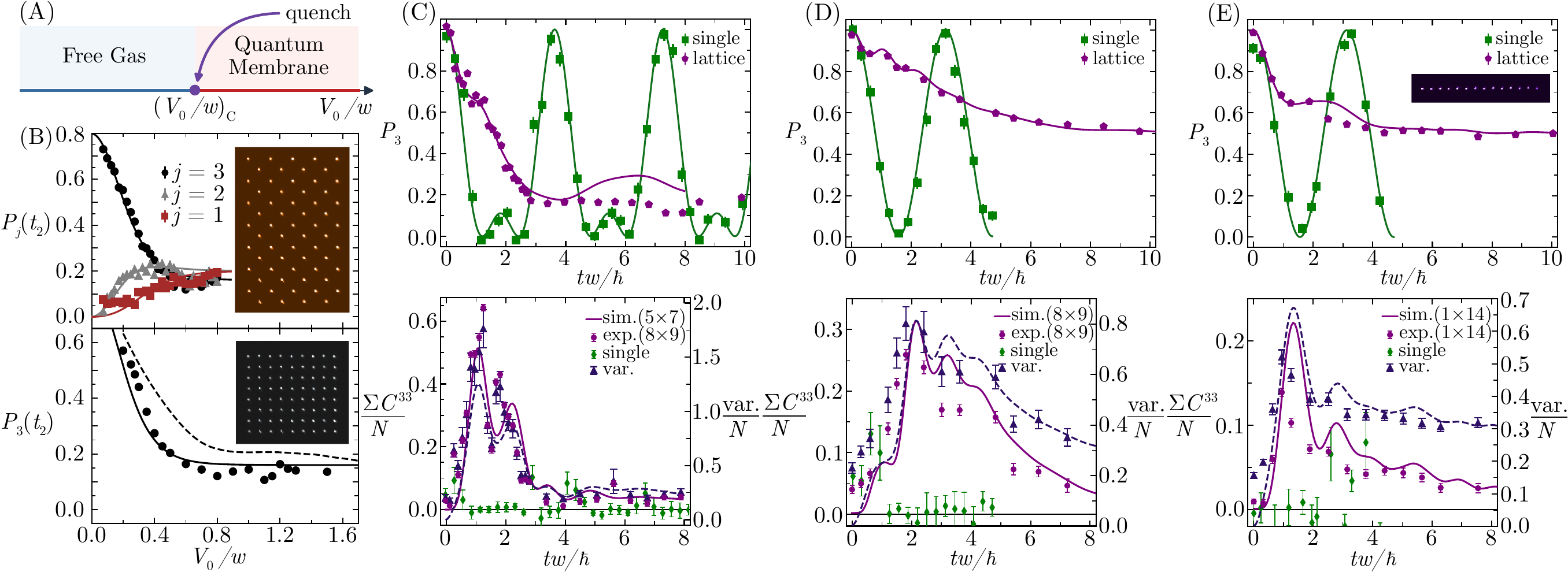}
        \centering
\caption{\textbf{Quenching to the FG-QM critical region: population relaxation and correlation dynamics.} 
\textbf{(A)}~Starting with atoms in state $\ket{3}$, we suddenly quench to the critical $V_0/w$ region separating the free gas (FG) and quantum membrane (QM) phases. 
\textbf{(B)}~Post-quench populations $P_j$ at $t_{2} = 2t_r = 2h/(\sqrt{3}w)$ versus $V_0/w$, for the inset arrays with $V_0/h = 0.382(2)$~MHz (upper, central 12 atoms) and $1.08(1)$~MHz (lower, central 20 atoms). Solid lines are a Lindblad model and the dashed line is a $4\times5$ TDVP model~\cite{SuppMats}; the $P_{3}$ theory lines are scaled by 0.8 to account for an apparent issue with $P_3$ SPAM correction.
\textbf{(C to E)}~Each column shows (upper) $P_3$ dynamics for singles (green squares) and the array (purple pentagons), and (lower) summed correlators $\Sigma C^{33}/N$ (purple disks) and variances $\mathrm{var}/N$ (dark triangles) of the array, with $\Sigma C^{33}/N$ for the singles (green diamonds). Array lines are TDVP simulations (solid, $P_3$ and $\Sigma C^{33}/N$; dashed, $\mathrm{var}/N$), and green lines are single-atom theory.
\textbf{(C)}~Five-level $8\times9$ array, $V_0/w = 1.20(1)$; TDVP $5\times7$, $V_{0}/w=1.08$.
\textbf{(D)}~2D dipolar XY model (states $\ket{3}$ and $\ket{4}$ only), $8\times9$ array, $V_0/w=1.20(1)$; TDVP $8\times9$, $V_{0}/w=0.98$.
\textbf{(E)}~XY model in 1D chains of 14 atoms, $V_0/w=2.88(3)$; TDVP $1\times14$, $V_{0}/w=1.75$.
Error bars are SEM based on bootstrap methods~\cite{SuppMats}.}
\label{FIG:fig4}
\end{figure*}

At the boundary between confined and free behavior, we find that the atoms exhibit correlations in their measured state populations. Figure~\pref{FIG:fig3}{E} shows the 2-body connected correlations for pairs and triples, as well as a genuine 3-body correlator $C^{333}_{123} = \Braket{n_{3,1} n_{3,2} n_{3,3}} - \Braket{n_{3,1} n_{3,2}} \Braket{n_{3,3}} - \Braket{n_{3,2} n_{3,3}} \Braket{n_{3,1}} - \Braket{n_{3,3} n_{3,1}} \Braket{n_{3,2}} + 2 \Braket{n_{3,1}} \Braket{n_{3,2}} \Braket{n_{3,3}}$ for triples, all in qualitative agreement with the theory curves.
Figure~\pref{FIG:fig3}{F} shows the analogous trend for the 120-atom array, in terms of the summed connected correlator $\Sigma C^{33}/N = N^{-1}\sum_{i<j} C^{33}_{ij}$, taken over all pairs of distinct atoms with $r_{ij} \leq 7d$, and the variance $\mathrm{var}/N$ of the number of atoms detected in $\ket{3}$, with an inset showing the full spatial distribution of connected correlators at $V_0/w = 0.87(1)$~\cite{SuppMats}. The two measures are related, $\mathrm{var}/N = N^{-1}\sum_i \braket{n_{3,i}}(1-\braket{n_{3,i}}) + 2\,\Sigma C^{33}/N$ when all pairs are included, but the variance additionally contains the on-site fluctuations of each atom~\cite{SuppMats}.
While the mean population ($P_3$) data in Fig.~\pref{FIG:fig3}{A-D} are renormalized to account for SPAM~\cite{SuppMats}, we present the raw (uncorrected) connected correlators and variances in Fig.~\pref{FIG:fig3}{E,F}, which thus tend to display smaller values than the ideal simulations. Nevertheless, both the data and theory suggest a somewhat sharp (at least for the arrays) increase of correlations at the FG-QM crossover region, which we now explore further.

\vspace{2 pt}

\noindent
\textbf{\textit{Population relaxation and correlation dynamics}}

\noindent
We now investigate array dynamics when quenching near to the apparent free-to-bound transition, as depicted in Fig.~\pref{FIG:fig4}{A}. We use larger-spaced arrays, with $V_0/h = 1.08(1)$~MHz ($8 \times 9$ array) and $V_0/h = 0.382(2)$~MHz (63-atom checkerboard), to improve our ability to read out populations from multiple states~\cite{SuppMats}.
Measuring at a later time ($t_{2}=2t_r = 6t_0$) corresponding to the second single-particle $P_3$ revival, we vary $V_0/w$ and measure $P_{1-3}$. Figure~\pref{FIG:fig4}{B} shows that, for $V_0 \approx w$, the populations at different synthetic sites appear to equilibrate at $P \approx 1/N_\text{synth}=0.2$, consistent with the relaxation or apparent thermalization of macrostate observables along the synthetic dimension. The data are in qualitative agreement with theory, where we compare to TDVP simulations of small $4\times 5$ arrays (dashed line) as well as an effective Lindblad model (solid lines), motivated by considering an effective dephasing of each atoms' dynamics due to their interactions with surrounding ``bath'' atoms.

Figure~\pref{FIG:fig4}{C} (upper) shows the time dynamics of $P_3$, which displays coherent oscillations for single atoms and a nearly pure damping to a long-time value of $P_3 \approx 0.2$ for $V_0/w =1.20(1)$.  Figure~\pref{FIG:fig4}{C} (lower) displays how strong quantum correlations build up and then decay as the averaged populations undergo relaxation. The rise and fall (and transient oscillations) of the correlations, as characterized by the $P_3$ variances (triangles) and the summed-over-distance correlators $C^{33}$ (disks),
agree well with achievable TDVP simulations on a $5\times7$ grid. 
We choose the ratio $V_0/w = 1.08$ for the theory curves based on finding the best match to the dynamics of the first-moment observable $P_3$ (using this same approach below).

To help contextualize the dynamics of our five-state dipolar model, we contrast to the simpler scenarios of two-state array dynamics in 2D and 1D. These cases are also described by Eq.~\eqref{eqn:ham}, but with only two synthetic sites, $m\in \{3,4\}$.
For the 2D array of dipolar Rydbergs, described by a long-ranged XY model, we find that $V_0/w = 1.20(1)$ leads to a ``critical'' magnetization damping, with $P_3$ smoothly falling to 0.5 as seen in Fig.~\pref{FIG:fig4}{D} (upper). Concomitant with this relaxation, we observe in Fig.~\pref{FIG:fig4}{D} (lower) that correlations build up and then decay, albeit more slowly and with smaller maximum values as compared to the five-state case.
Even for the 1D arrays (taken for $V_0/w = 2.88(3)$ to account for the lower spatial connectivity in 1D), we find in Fig.~\pref{FIG:fig4}{E} a similar trend of population relaxation accompanied by a rise and decay of correlations. Notably the correlations are more persistent at late times in the restricted 1D geometry.

Overall, we find good quantitative agreement between the experimental correlation dynamics and that expected from theory. In comparing the dynamics of the five-state model to that of its two-level counterparts, the most notable distinctions are that the correlations rise more rapidly and appear to decay more quickly as well.
The rapid rise and fall may be simply attributed to the larger ``internal'' kinetic energy bandwidth and state space associated with the five-state synthetic lattice.
Beyond these simple population correlations, it would be interesting to explore the dynamics of transverse correlations (inter-state coherences) in multi-state XY-like models, to see if scalable multi-mode squeezing follows from the same considerations that govern two-state dipolar XY models~\cite{Bornet2023}.

\vspace{2 pt}

\noindent
\textbf{\textit{Discussion and outlook}}

\noindent
We have extended Rydberg synthetic dimensions to the regime of many-atom, strongly-correlated dynamics. In particular, we have used nonequilibrium dynamical response to probe the underlying FG-QM phase transition predicted for dipolar synthetic dimensions~\cite{sundar_synthetic_2018,sundar_strings_2019,feng_quantum_2022,Sohail-finiteT}, further exploring the rise and fall of quantum correlations when quenching to the apparent critical region separating these disordered and ordered phases.

This first exploration of truly many-body Rydberg synthetic dimensions promises several new and exciting directions. The qualitative connections~\cite{huang-prx} between quantum membrane states~\cite{sundar_synthetic_2018} and self-localized solitons of classical nonlinear fluids~\cite{Soliton} can be further explored, including in experiments with engineered Potts-like interactions. While here we have implemented the simplest possible synthetic lattice, more exotic phases are expected to emerge from complex lattices featuring flat or topological bands~\cite{Chen2025-cage,huang-prx}, including lattices with multiple synthetic dimensions and non-standard topologies~\cite{Hazz-SynthDim-Rev}. The introduction of local-in-space optical addressing~\cite{Sylvain} can further access different symmetry sectors~\cite{Chen2023} of the many-body system. Finally, one of the most exciting prospects is to explore the
emergent paraparticle statistics~\cite{Wang2025} of the low-energy excitations of few-level dipoles in one dimension in the $V_0 \gg w$ limit.

\section*{Data availability}
All data needed to evaluate the conclusions of the paper are present in the paper and the supplemental material. The plotted data for all figures, the raw experimental data, and the analysis and simulation code are archived at Zenodo~\cite{Krebs2026Zenodo}.

\section*{AI usage}
We used AI tools from Anthropic (Claude Opus 5 and 5.5) and OpenAI (GPT-5, GPT-6, GPT-6.2). Claude Opus 5.5 assisted with coding and analysis for the experimental data and with drafting and editing parts of the supplement. GPT-5 assisted with writing the simulation code and GPT-6 with porting it to GPU. Claude Opus 5 and GPT-6 also assisted with early analysis of the simulation data. The final simulation analysis code was written with minimal AI assistance. GPT-6 assisted with code that generated elements of the membrane schematics, which the authors refined. GPT-6.2 assisted with the weak-coupling perturbation theory, which the authors verified against exact numerical simulations and wrote in the supplement. The authors checked all AI-assisted code, results and interpretations and take full responsibility for them.

\section*{Acknowledgments}
We thank Anatoli Polkovnikov, Peter Schmelcher, Rohan Srikumar, and Benedikt Kloss for helpful discussions.
This material is based upon work supported in part by the AFOSR MURI program under agreement number FA9550-22-1-0339, by the National Science Foundation under grant No.~2438226, and by the Gordon and Betty Moore Foundation, grant DOI 10.37807/GBMF13778.
This work was supported in part by the NOTS and RANGE clusters operated by Rice University's Center for Research Computing (CRC).
K.R.A.H., V.S., and S.G.R.  are supported in part by the W. M. Keck
Foundation (Grant No. 995764) and K.R.A.H. is supported in part by National Science Foundation (NSF
DGE-2346014). K.R.A.H. performed  part  of  this  work  at  the  Aspen  Center  for  Physics, which  is  supported  in  part  by  the  National  Science  Foundation (PHY - 1066293), and  in part at the Kavli Institute for Theoretical Physics (KITP) supported by grant NSF PHY-2309135.

\bibliographystyle{apsrev4-1}
\bibliography{Ryd-v3-arxiv}

\begin{thebibliography}{61}%
\makeatletter
\providecommand \@ifxundefined [1]{%
 \@ifx{#1\undefined}
}%
\providecommand \@ifnum [1]{%
 \ifnum #1\expandafter \@firstoftwo
 \else \expandafter \@secondoftwo
 \fi
}%
\providecommand \@ifx [1]{%
 \ifx #1\expandafter \@firstoftwo
 \else \expandafter \@secondoftwo
 \fi
}%
\providecommand \natexlab [1]{#1}%
\providecommand \enquote  [1]{``#1''}%
\providecommand \bibnamefont  [1]{#1}%
\providecommand \bibfnamefont [1]{#1}%
\providecommand \citenamefont [1]{#1}%
\providecommand \href@noop [0]{\@secondoftwo}%
\providecommand \href [0]{\begingroup \@sanitize@url \@href}%
\providecommand \@href[1]{\@@startlink{#1}\@@href}%
\providecommand \@@href[1]{\endgroup#1\@@endlink}%
\providecommand \@sanitize@url [0]{\catcode `\\12\catcode `\$12\catcode
  `\&12\catcode `\#12\catcode `\^12\catcode `\_12\catcode `\%12\relax}%
\providecommand \@@startlink[1]{}%
\providecommand \@@endlink[0]{}%
\providecommand \url  [0]{\begingroup\@sanitize@url \@url }%
\providecommand \@url [1]{\endgroup\@href {#1}{\urlprefix }}%
\providecommand \urlprefix  [0]{URL }%
\providecommand \Eprint [0]{\href }%
\providecommand \doibase [0]{http://dx.doi.org/}%
\providecommand \selectlanguage [0]{\@gobble}%
\providecommand \bibinfo  [0]{\@secondoftwo}%
\providecommand \bibfield  [0]{\@secondoftwo}%
\providecommand \translation [1]{[#1]}%
\providecommand \BibitemOpen [0]{}%
\providecommand \bibitemStop [0]{}%
\providecommand \bibitemNoStop [0]{.\EOS\space}%
\providecommand \EOS [0]{\spacefactor3000\relax}%
\providecommand \BibitemShut  [1]{\csname bibitem#1\endcsname}%
\let\auto@bib@innerbib\@empty
\bibitem [{\citenamefont {Celi}\ \emph {et~al.}(2014)\citenamefont {Celi},
  \citenamefont {Massignan}, \citenamefont {Ruseckas}, \citenamefont {Goldman},
  \citenamefont {Spielman}, \citenamefont {Juzeli\ifmmode~\bar{u}\else
  \={u}\fi{}nas},\ and\ \citenamefont {Lewenstein}}]{celi2014synthetic}%
  \BibitemOpen
  \bibfield  {author} {\bibinfo {author} {\bibfnamefont {A.}~\bibnamefont
  {Celi}}, \bibinfo {author} {\bibfnamefont {P.}~\bibnamefont {Massignan}},
  \bibinfo {author} {\bibfnamefont {J.}~\bibnamefont {Ruseckas}}, \bibinfo
  {author} {\bibfnamefont {N.}~\bibnamefont {Goldman}}, \bibinfo {author}
  {\bibfnamefont {I.~B.}\ \bibnamefont {Spielman}}, \bibinfo {author}
  {\bibfnamefont {G.}~\bibnamefont {Juzeli\ifmmode~\bar{u}\else
  \={u}\fi{}nas}}, \ and\ \bibinfo {author} {\bibfnamefont {M.}~\bibnamefont
  {Lewenstein}},\ }\href {\doibase 10.1103/PhysRevLett.112.043001} {\bibfield
  {journal} {\bibinfo  {journal} {Phys. Rev. Lett.}\ }\textbf {\bibinfo
  {volume} {112}},\ \bibinfo {pages} {043001} (\bibinfo {year}
  {2014})}\BibitemShut {NoStop}%
\bibitem [{\citenamefont {Boada}\ \emph {et~al.}(2012)\citenamefont {Boada},
  \citenamefont {Celi}, \citenamefont {Latorre},\ and\ \citenamefont
  {Lewenstein}}]{boada_quantum_2012}%
  \BibitemOpen
  \bibfield  {author} {\bibinfo {author} {\bibfnamefont {O.}~\bibnamefont
  {Boada}}, \bibinfo {author} {\bibfnamefont {A.}~\bibnamefont {Celi}},
  \bibinfo {author} {\bibfnamefont {J.~I.}\ \bibnamefont {Latorre}}, \ and\
  \bibinfo {author} {\bibfnamefont {M.}~\bibnamefont {Lewenstein}},\ }\href
  {\doibase 10.1103/PhysRevLett.108.133001} {\bibfield  {journal} {\bibinfo
  {journal} {Phys. Rev. Lett.}\ }\textbf {\bibinfo {volume} {108}},\ \bibinfo
  {pages} {133001} (\bibinfo {year} {2012})}\BibitemShut {NoStop}%
\bibitem [{\citenamefont {Ozawa}\ and\ \citenamefont
  {Price}(2019)}]{ozawa_topological_2019}%
  \BibitemOpen
  \bibfield  {author} {\bibinfo {author} {\bibfnamefont {T.}~\bibnamefont
  {Ozawa}}\ and\ \bibinfo {author} {\bibfnamefont {H.~M.}\ \bibnamefont
  {Price}},\ }\href {\doibase 10.1038/s42254-019-0045-3} {\bibfield  {journal}
  {\bibinfo  {journal} {Nature Reviews Physics}\ }\textbf {\bibinfo {volume}
  {1}},\ \bibinfo {pages} {349} (\bibinfo {year} {2019})}\BibitemShut {NoStop}%
\bibitem [{\citenamefont {Hazzard}\ and\ \citenamefont
  {Gadway}(2023)}]{Hazz-SynthDim-Rev}%
  \BibitemOpen
  \bibfield  {author} {\bibinfo {author} {\bibfnamefont {K.~R.~A.}\
  \bibnamefont {Hazzard}}\ and\ \bibinfo {author} {\bibfnamefont
  {B.}~\bibnamefont {Gadway}},\ }\href {\doibase 10.1063/PT.3.5225} {\bibfield
  {journal} {\bibinfo  {journal} {Physics Today}\ }\textbf {\bibinfo {volume}
  {76}},\ \bibinfo {pages} {62} (\bibinfo {year} {2023})}\BibitemShut {NoStop}%
\bibitem [{\citenamefont {Yuan}\ \emph {et~al.}(2018)\citenamefont {Yuan},
  \citenamefont {Lin}, \citenamefont {Xiao},\ and\ \citenamefont
  {Fan}}]{Yuan:18}%
  \BibitemOpen
  \bibfield  {author} {\bibinfo {author} {\bibfnamefont {L.}~\bibnamefont
  {Yuan}}, \bibinfo {author} {\bibfnamefont {Q.}~\bibnamefont {Lin}}, \bibinfo
  {author} {\bibfnamefont {M.}~\bibnamefont {Xiao}}, \ and\ \bibinfo {author}
  {\bibfnamefont {S.}~\bibnamefont {Fan}},\ }\href {\doibase
  10.1364/OPTICA.5.001396} {\bibfield  {journal} {\bibinfo  {journal} {Optica}\
  }\textbf {\bibinfo {volume} {5}},\ \bibinfo {pages} {1396} (\bibinfo {year}
  {2018})}\BibitemShut {NoStop}%
\bibitem [{\citenamefont {Yu}\ \emph {et~al.}(2025)\citenamefont {Yu},
  \citenamefont {Song}, \citenamefont {Wang}, \citenamefont {Srikanth},
  \citenamefont {Sridhar}, \citenamefont {Chen}, \citenamefont {Huang},
  \citenamefont {Li}, \citenamefont {Qiao}, \citenamefont {Wu}, \citenamefont
  {Dong}, \citenamefont {He}, \citenamefont {Xiao}, \citenamefont {Chen},
  \citenamefont {Dutt}, \citenamefont {Gadway},\ and\ \citenamefont
  {Yuan}}]{Yu-syndimrev-photonicsinsights-2025}%
  \BibitemOpen
  \bibfield  {author} {\bibinfo {author} {\bibfnamefont {D.}~\bibnamefont
  {Yu}}, \bibinfo {author} {\bibfnamefont {W.}~\bibnamefont {Song}}, \bibinfo
  {author} {\bibfnamefont {L.}~\bibnamefont {Wang}}, \bibinfo {author}
  {\bibfnamefont {R.}~\bibnamefont {Srikanth}}, \bibinfo {author}
  {\bibfnamefont {S.~K.}\ \bibnamefont {Sridhar}}, \bibinfo {author}
  {\bibfnamefont {T.}~\bibnamefont {Chen}}, \bibinfo {author} {\bibfnamefont
  {C.}~\bibnamefont {Huang}}, \bibinfo {author} {\bibfnamefont
  {G.}~\bibnamefont {Li}}, \bibinfo {author} {\bibfnamefont {X.}~\bibnamefont
  {Qiao}}, \bibinfo {author} {\bibfnamefont {X.}~\bibnamefont {Wu}}, \bibinfo
  {author} {\bibfnamefont {Z.}~\bibnamefont {Dong}}, \bibinfo {author}
  {\bibfnamefont {Y.}~\bibnamefont {He}}, \bibinfo {author} {\bibfnamefont
  {M.}~\bibnamefont {Xiao}}, \bibinfo {author} {\bibfnamefont {X.}~\bibnamefont
  {Chen}}, \bibinfo {author} {\bibfnamefont {A.}~\bibnamefont {Dutt}}, \bibinfo
  {author} {\bibfnamefont {B.}~\bibnamefont {Gadway}}, \ and\ \bibinfo {author}
  {\bibfnamefont {L.}~\bibnamefont {Yuan}},\ }\href {\doibase
  10.3788/PI.2025.R06} {\bibfield  {journal} {\bibinfo  {journal} {Photonics
  Insights}\ }\textbf {\bibinfo {volume} {4}},\ \bibinfo {pages} {R06}
  (\bibinfo {year} {2025})}\BibitemShut {NoStop}%
\bibitem [{\citenamefont {Arg{\"u}ello-Luengo}\ \emph
  {et~al.}(2024)\citenamefont {Arg{\"u}ello-Luengo}, \citenamefont
  {Bhattacharya}, \citenamefont {Celi}, \citenamefont {Chhajlany},
  \citenamefont {Grass}, \citenamefont {P{\l}odzie{\'{n}}}, \citenamefont
  {Rakshit}, \citenamefont {Salamon}, \citenamefont {Stornati}, \citenamefont
  {Tarruell},\ and\ \citenamefont {Lewenstein}}]{Arguello-Luengo2024}%
  \BibitemOpen
  \bibfield  {author} {\bibinfo {author} {\bibfnamefont {J.}~\bibnamefont
  {Arg{\"u}ello-Luengo}}, \bibinfo {author} {\bibfnamefont {U.}~\bibnamefont
  {Bhattacharya}}, \bibinfo {author} {\bibfnamefont {A.}~\bibnamefont {Celi}},
  \bibinfo {author} {\bibfnamefont {R.~W.}\ \bibnamefont {Chhajlany}}, \bibinfo
  {author} {\bibfnamefont {T.}~\bibnamefont {Grass}}, \bibinfo {author}
  {\bibfnamefont {M.}~\bibnamefont {P{\l}odzie{\'{n}}}}, \bibinfo {author}
  {\bibfnamefont {D.}~\bibnamefont {Rakshit}}, \bibinfo {author} {\bibfnamefont
  {T.}~\bibnamefont {Salamon}}, \bibinfo {author} {\bibfnamefont
  {P.}~\bibnamefont {Stornati}}, \bibinfo {author} {\bibfnamefont
  {L.}~\bibnamefont {Tarruell}}, \ and\ \bibinfo {author} {\bibfnamefont
  {M.}~\bibnamefont {Lewenstein}},\ }\href {\doibase
  10.1038/s42005-024-01636-3} {\bibfield  {journal} {\bibinfo  {journal}
  {Communications Physics}\ }\textbf {\bibinfo {volume} {7}},\ \bibinfo {pages}
  {143} (\bibinfo {year} {2024})}\BibitemShut {NoStop}%
\bibitem [{\citenamefont {Fabre}\ and\ \citenamefont
  {Nascimbene}(2024)}]{Fabre_2024}%
  \BibitemOpen
  \bibfield  {author} {\bibinfo {author} {\bibfnamefont {A.}~\bibnamefont
  {Fabre}}\ and\ \bibinfo {author} {\bibfnamefont {S.}~\bibnamefont
  {Nascimbene}},\ }\href {\doibase 10.1209/0295-5075/ad2ff6} {\bibfield
  {journal} {\bibinfo  {journal} {Europhysics Letters}\ }\textbf {\bibinfo
  {volume} {145}},\ \bibinfo {pages} {65001} (\bibinfo {year}
  {2024})}\BibitemShut {NoStop}%
\bibitem [{\citenamefont {Chen}\ \emph {et~al.}(2025)\citenamefont {Chen},
  \citenamefont {Huang}, \citenamefont {Velkovsky}, \citenamefont {Ozawa},
  \citenamefont {Price}, \citenamefont {Covey},\ and\ \citenamefont
  {Gadway}}]{Chen2025-cage}%
  \BibitemOpen
  \bibfield  {author} {\bibinfo {author} {\bibfnamefont {T.}~\bibnamefont
  {Chen}}, \bibinfo {author} {\bibfnamefont {C.}~\bibnamefont {Huang}},
  \bibinfo {author} {\bibfnamefont {I.}~\bibnamefont {Velkovsky}}, \bibinfo
  {author} {\bibfnamefont {T.}~\bibnamefont {Ozawa}}, \bibinfo {author}
  {\bibfnamefont {H.}~\bibnamefont {Price}}, \bibinfo {author} {\bibfnamefont
  {J.~P.}\ \bibnamefont {Covey}}, \ and\ \bibinfo {author} {\bibfnamefont
  {B.}~\bibnamefont {Gadway}},\ }\href {\doibase 10.1038/s41567-024-02714-7}
  {\bibfield  {journal} {\bibinfo  {journal} {Nature Physics}\ }\textbf
  {\bibinfo {volume} {21}},\ \bibinfo {pages} {221} (\bibinfo {year}
  {2025})}\BibitemShut {NoStop}%
\bibitem [{\citenamefont {Liang}\ \emph {et~al.}(2024)\citenamefont {Liang},
  \citenamefont {Dong}, \citenamefont {Pan}, \citenamefont {Wang},
  \citenamefont {Li}, \citenamefont {Yang}, \citenamefont {Yi},\ and\
  \citenamefont {Yan}}]{Liang2024}%
  \BibitemOpen
  \bibfield  {author} {\bibinfo {author} {\bibfnamefont {Q.}~\bibnamefont
  {Liang}}, \bibinfo {author} {\bibfnamefont {Z.}~\bibnamefont {Dong}},
  \bibinfo {author} {\bibfnamefont {J.-S.}\ \bibnamefont {Pan}}, \bibinfo
  {author} {\bibfnamefont {H.}~\bibnamefont {Wang}}, \bibinfo {author}
  {\bibfnamefont {H.}~\bibnamefont {Li}}, \bibinfo {author} {\bibfnamefont
  {Z.}~\bibnamefont {Yang}}, \bibinfo {author} {\bibfnamefont {W.}~\bibnamefont
  {Yi}}, \ and\ \bibinfo {author} {\bibfnamefont {B.}~\bibnamefont {Yan}},\
  }\href {\doibase 10.1038/s41567-024-02644-4} {\bibfield  {journal} {\bibinfo
  {journal} {Nature Physics}\ }\textbf {\bibinfo {volume} {20}},\ \bibinfo
  {pages} {1738} (\bibinfo {year} {2024})}\BibitemShut {NoStop}%
\bibitem [{\citenamefont {Cheng}\ \emph {et~al.}(2025)\citenamefont {Cheng},
  \citenamefont {Wang}, \citenamefont {Roques-Carmes}, \citenamefont {Lustig},
  \citenamefont {Long}, \citenamefont {Wang},\ and\ \citenamefont
  {Fan}}]{Cheng2025}%
  \BibitemOpen
  \bibfield  {author} {\bibinfo {author} {\bibfnamefont {D.}~\bibnamefont
  {Cheng}}, \bibinfo {author} {\bibfnamefont {K.}~\bibnamefont {Wang}},
  \bibinfo {author} {\bibfnamefont {C.}~\bibnamefont {Roques-Carmes}}, \bibinfo
  {author} {\bibfnamefont {E.}~\bibnamefont {Lustig}}, \bibinfo {author}
  {\bibfnamefont {O.~Y.}\ \bibnamefont {Long}}, \bibinfo {author}
  {\bibfnamefont {H.}~\bibnamefont {Wang}}, \ and\ \bibinfo {author}
  {\bibfnamefont {S.}~\bibnamefont {Fan}},\ }\href {\doibase
  10.1038/s41586-024-08259-2} {\bibfield  {journal} {\bibinfo  {journal}
  {Nature}\ }\textbf {\bibinfo {volume} {637}},\ \bibinfo {pages} {52}
  (\bibinfo {year} {2025})}\BibitemShut {NoStop}%
\bibitem [{\citenamefont {Bouhiron}\ \emph {et~al.}(2024)\citenamefont
  {Bouhiron}, \citenamefont {Fabre}, \citenamefont {Liu}, \citenamefont
  {Redon}, \citenamefont {Mittal}, \citenamefont {Satoor}, \citenamefont
  {Lopes},\ and\ \citenamefont {Nascimbene}}]{4D-qh}%
  \BibitemOpen
  \bibfield  {author} {\bibinfo {author} {\bibfnamefont {J.-B.}\ \bibnamefont
  {Bouhiron}}, \bibinfo {author} {\bibfnamefont {A.}~\bibnamefont {Fabre}},
  \bibinfo {author} {\bibfnamefont {Q.}~\bibnamefont {Liu}}, \bibinfo {author}
  {\bibfnamefont {Q.}~\bibnamefont {Redon}}, \bibinfo {author} {\bibfnamefont
  {N.}~\bibnamefont {Mittal}}, \bibinfo {author} {\bibfnamefont
  {T.}~\bibnamefont {Satoor}}, \bibinfo {author} {\bibfnamefont
  {R.}~\bibnamefont {Lopes}}, \ and\ \bibinfo {author} {\bibfnamefont
  {S.}~\bibnamefont {Nascimbene}},\ }\href {\doibase 10.1126/science.adf8459}
  {\bibfield  {journal} {\bibinfo  {journal} {Science}\ }\textbf {\bibinfo
  {volume} {384}},\ \bibinfo {pages} {223} (\bibinfo {year}
  {2024})}\BibitemShut {NoStop}%
\bibitem [{\citenamefont {Barbarino}\ \emph {et~al.}(2015)\citenamefont
  {Barbarino}, \citenamefont {Taddia}, \citenamefont {Rossini}, \citenamefont
  {Mazza},\ and\ \citenamefont {Fazio}}]{Barbarino2015}%
  \BibitemOpen
  \bibfield  {author} {\bibinfo {author} {\bibfnamefont {S.}~\bibnamefont
  {Barbarino}}, \bibinfo {author} {\bibfnamefont {L.}~\bibnamefont {Taddia}},
  \bibinfo {author} {\bibfnamefont {D.}~\bibnamefont {Rossini}}, \bibinfo
  {author} {\bibfnamefont {L.}~\bibnamefont {Mazza}}, \ and\ \bibinfo {author}
  {\bibfnamefont {R.}~\bibnamefont {Fazio}},\ }\href {\doibase
  10.1038/ncomms9134} {\bibfield  {journal} {\bibinfo  {journal} {Nature
  Communications}\ }\textbf {\bibinfo {volume} {6}},\ \bibinfo {pages} {8134}
  (\bibinfo {year} {2015})}\BibitemShut {NoStop}%
\bibitem [{\citenamefont {Barbarino}\ \emph {et~al.}(2016)\citenamefont
  {Barbarino}, \citenamefont {Taddia}, \citenamefont {Rossini}, \citenamefont
  {Mazza},\ and\ \citenamefont {Fazio}}]{Barbarino_2016}%
  \BibitemOpen
  \bibfield  {author} {\bibinfo {author} {\bibfnamefont {S.}~\bibnamefont
  {Barbarino}}, \bibinfo {author} {\bibfnamefont {L.}~\bibnamefont {Taddia}},
  \bibinfo {author} {\bibfnamefont {D.}~\bibnamefont {Rossini}}, \bibinfo
  {author} {\bibfnamefont {L.}~\bibnamefont {Mazza}}, \ and\ \bibinfo {author}
  {\bibfnamefont {R.}~\bibnamefont {Fazio}},\ }\href {\doibase
  10.1088/1367-2630/18/3/035010} {\bibfield  {journal} {\bibinfo  {journal}
  {New Journal of Physics}\ }\textbf {\bibinfo {volume} {18}},\ \bibinfo
  {pages} {035010} (\bibinfo {year} {2016})}\BibitemShut {NoStop}%
\bibitem [{\citenamefont {Jian}\ and\ \citenamefont
  {Xu}(2018)}]{Cenke-Interaction}%
  \BibitemOpen
  \bibfield  {author} {\bibinfo {author} {\bibfnamefont {C.-M.}\ \bibnamefont
  {Jian}}\ and\ \bibinfo {author} {\bibfnamefont {C.}~\bibnamefont {Xu}},\
  }\href {\doibase 10.1103/PhysRevX.8.041030} {\bibfield  {journal} {\bibinfo
  {journal} {Phys. Rev. X}\ }\textbf {\bibinfo {volume} {8}},\ \bibinfo {pages}
  {041030} (\bibinfo {year} {2018})}\BibitemShut {NoStop}%
\bibitem [{\citenamefont {Geraghty}\ \emph {et~al.}(2026)\citenamefont
  {Geraghty}, \citenamefont {Nardin}, \citenamefont {Mazza},\ and\
  \citenamefont {Rizzi}}]{geraghty2026fatefractionalcherninsulator}%
  \BibitemOpen
  \bibfield  {author} {\bibinfo {author} {\bibfnamefont {P.~L.}\ \bibnamefont
  {Geraghty}}, \bibinfo {author} {\bibfnamefont {A.}~\bibnamefont {Nardin}},
  \bibinfo {author} {\bibfnamefont {L.}~\bibnamefont {Mazza}}, \ and\ \bibinfo
  {author} {\bibfnamefont {M.}~\bibnamefont {Rizzi}},\ }\href@noop {} {\enquote
  {\bibinfo {title} {Fate of a fractional {Chern} insulator under nonlocal
  interactions in synthetic dimensions},}\ } (\bibinfo {year} {2026}),\ \Eprint
  {http://arxiv.org/abs/2603.16724} {arXiv:2603.16724 [cond-mat.quant-gas]}
  \BibitemShut {NoStop}%
\bibitem [{\citenamefont {Gorlach}\ \emph {et~al.}(2025)\citenamefont
  {Gorlach}, \citenamefont {Pizzi}, \citenamefont {Mølmer}, \citenamefont
  {Avron}, \citenamefont {Segev},\ and\ \citenamefont
  {Kaminer}}]{gorlach2025supercoherenceharnessinglongrangeinteractions}%
  \BibitemOpen
  \bibfield  {author} {\bibinfo {author} {\bibfnamefont {A.}~\bibnamefont
  {Gorlach}}, \bibinfo {author} {\bibfnamefont {A.}~\bibnamefont {Pizzi}},
  \bibinfo {author} {\bibfnamefont {K.}~\bibnamefont {Mølmer}}, \bibinfo
  {author} {\bibfnamefont {J.}~\bibnamefont {Avron}}, \bibinfo {author}
  {\bibfnamefont {M.}~\bibnamefont {Segev}}, \ and\ \bibinfo {author}
  {\bibfnamefont {I.}~\bibnamefont {Kaminer}},\ }\href@noop {} {\enquote
  {\bibinfo {title} {Supercoherence: Harnessing long-range interactions to
  preserve collective coherence in disordered systems},}\ } (\bibinfo {year}
  {2025}),\ \Eprint {http://arxiv.org/abs/2508.06238} {arXiv:2508.06238
  [quant-ph]} \BibitemShut {NoStop}%
\bibitem [{\citenamefont {Raghuram}\ \emph {et~al.}(2026)\citenamefont
  {Raghuram}, \citenamefont {Blondell}, \citenamefont {Mortlock}, \citenamefont
  {Maddox}, \citenamefont {Dasgupta}, \citenamefont {Middleton-Spencer},
  \citenamefont {Hazzard}, \citenamefont {Price}, \citenamefont {Gregory},\
  and\ \citenamefont {Cornish}}]{Raghuram2026}%
  \BibitemOpen
  \bibfield  {author} {\bibinfo {author} {\bibfnamefont {A.~P.}\ \bibnamefont
  {Raghuram}}, \bibinfo {author} {\bibfnamefont {F.~M.}\ \bibnamefont
  {Blondell}}, \bibinfo {author} {\bibfnamefont {J.~M.}\ \bibnamefont
  {Mortlock}}, \bibinfo {author} {\bibfnamefont {B.~P.}\ \bibnamefont
  {Maddox}}, \bibinfo {author} {\bibfnamefont {S.}~\bibnamefont {Dasgupta}},
  \bibinfo {author} {\bibfnamefont {H.~A.~J.}\ \bibnamefont
  {Middleton-Spencer}}, \bibinfo {author} {\bibfnamefont {K.~R.~A.}\
  \bibnamefont {Hazzard}}, \bibinfo {author} {\bibfnamefont {H.~M.}\
  \bibnamefont {Price}}, \bibinfo {author} {\bibfnamefont {P.~D.}\ \bibnamefont
  {Gregory}}, \ and\ \bibinfo {author} {\bibfnamefont {S.~L.}\ \bibnamefont
  {Cornish}},\ }\href {\doibase 10.1038/s41467-026-79032-4} {\bibfield
  {journal} {\bibinfo  {journal} {Nature Communications}\ } (\bibinfo {year}
  {2026}),\ 10.1038/s41467-026-79032-4}\BibitemShut {NoStop}%
\bibitem [{\citenamefont {Kanungo}\ \emph {et~al.}(2022)\citenamefont
  {Kanungo}, \citenamefont {Whalen}, \citenamefont {Lu}, \citenamefont {Yuan},
  \citenamefont {Dasgupta}, \citenamefont {Dunning}, \citenamefont {Hazzard},\
  and\ \citenamefont {Killian}}]{Kanungo2022}%
  \BibitemOpen
  \bibfield  {author} {\bibinfo {author} {\bibfnamefont {S.~K.}\ \bibnamefont
  {Kanungo}}, \bibinfo {author} {\bibfnamefont {J.~D.}\ \bibnamefont {Whalen}},
  \bibinfo {author} {\bibfnamefont {Y.}~\bibnamefont {Lu}}, \bibinfo {author}
  {\bibfnamefont {M.}~\bibnamefont {Yuan}}, \bibinfo {author} {\bibfnamefont
  {S.}~\bibnamefont {Dasgupta}}, \bibinfo {author} {\bibfnamefont {F.~B.}\
  \bibnamefont {Dunning}}, \bibinfo {author} {\bibfnamefont {K.~R.~A.}\
  \bibnamefont {Hazzard}}, \ and\ \bibinfo {author} {\bibfnamefont {T.~C.}\
  \bibnamefont {Killian}},\ }\href {\doibase 10.1038/s41467-022-28550-y}
  {\bibfield  {journal} {\bibinfo  {journal} {Nature Communications}\ }\textbf
  {\bibinfo {volume} {13}},\ \bibinfo {pages} {972} (\bibinfo {year}
  {2022})}\BibitemShut {NoStop}%
\bibitem [{\citenamefont {Sundar}\ \emph {et~al.}(2018)\citenamefont {Sundar},
  \citenamefont {Gadway},\ and\ \citenamefont
  {Hazzard}}]{sundar_synthetic_2018}%
  \BibitemOpen
  \bibfield  {author} {\bibinfo {author} {\bibfnamefont {B.}~\bibnamefont
  {Sundar}}, \bibinfo {author} {\bibfnamefont {B.}~\bibnamefont {Gadway}}, \
  and\ \bibinfo {author} {\bibfnamefont {K.~R.~A.}\ \bibnamefont {Hazzard}},\
  }\href {\doibase 10.1038/s41598-018-21699-x} {\bibfield  {journal} {\bibinfo
  {journal} {Scientific Reports}\ }\textbf {\bibinfo {volume} {8}},\ \bibinfo
  {pages} {3422} (\bibinfo {year} {2018})}\BibitemShut {NoStop}%
\bibitem [{\citenamefont {Sundar}\ \emph {et~al.}(2019)\citenamefont {Sundar},
  \citenamefont {Thibodeau}, \citenamefont {Wang}, \citenamefont {Gadway},\
  and\ \citenamefont {Hazzard}}]{sundar_strings_2019}%
  \BibitemOpen
  \bibfield  {author} {\bibinfo {author} {\bibfnamefont {B.}~\bibnamefont
  {Sundar}}, \bibinfo {author} {\bibfnamefont {M.}~\bibnamefont {Thibodeau}},
  \bibinfo {author} {\bibfnamefont {Z.}~\bibnamefont {Wang}}, \bibinfo {author}
  {\bibfnamefont {B.}~\bibnamefont {Gadway}}, \ and\ \bibinfo {author}
  {\bibfnamefont {K.~R.~A.}\ \bibnamefont {Hazzard}},\ }\href {\doibase
  10.1103/PhysRevA.99.013624} {\bibfield  {journal} {\bibinfo  {journal} {Phys.
  Rev. A}\ }\textbf {\bibinfo {volume} {99}},\ \bibinfo {pages} {013624}
  (\bibinfo {year} {2019})}\BibitemShut {NoStop}%
\bibitem [{\citenamefont {Feng}\ \emph {et~al.}(2022)\citenamefont {Feng},
  \citenamefont {Manetsch}, \citenamefont {Rousseau}, \citenamefont {Hazzard},\
  and\ \citenamefont {Scalettar}}]{feng_quantum_2022}%
  \BibitemOpen
  \bibfield  {author} {\bibinfo {author} {\bibfnamefont {C.}~\bibnamefont
  {Feng}}, \bibinfo {author} {\bibfnamefont {H.}~\bibnamefont {Manetsch}},
  \bibinfo {author} {\bibfnamefont {V.~G.}\ \bibnamefont {Rousseau}}, \bibinfo
  {author} {\bibfnamefont {K.~R.~A.}\ \bibnamefont {Hazzard}}, \ and\ \bibinfo
  {author} {\bibfnamefont {R.}~\bibnamefont {Scalettar}},\ }\href {\doibase
  10.1103/PhysRevA.105.063320} {\bibfield  {journal} {\bibinfo  {journal}
  {Phys. Rev. A}\ }\textbf {\bibinfo {volume} {105}},\ \bibinfo {pages}
  {063320} (\bibinfo {year} {2022})}\BibitemShut {NoStop}%
\bibitem [{\citenamefont {Dasgupta}\ \emph {et~al.}(2024)\citenamefont
  {Dasgupta}, \citenamefont {Feng}, \citenamefont {Gadway}, \citenamefont
  {Scalettar},\ and\ \citenamefont {Hazzard}}]{Sohail-finiteT}%
  \BibitemOpen
  \bibfield  {author} {\bibinfo {author} {\bibfnamefont {S.}~\bibnamefont
  {Dasgupta}}, \bibinfo {author} {\bibfnamefont {C.}~\bibnamefont {Feng}},
  \bibinfo {author} {\bibfnamefont {B.}~\bibnamefont {Gadway}}, \bibinfo
  {author} {\bibfnamefont {R.~T.}\ \bibnamefont {Scalettar}}, \ and\ \bibinfo
  {author} {\bibfnamefont {K.~R.~A.}\ \bibnamefont {Hazzard}},\ }\href
  {\doibase 10.1103/PhysRevA.109.063322} {\bibfield  {journal} {\bibinfo
  {journal} {Phys. Rev. A}\ }\textbf {\bibinfo {volume} {109}},\ \bibinfo
  {pages} {063322} (\bibinfo {year} {2024})}\BibitemShut {NoStop}%
\bibitem [{\citenamefont {Zhou}\ \emph {et~al.}(2023)\citenamefont {Zhou},
  \citenamefont {Cappellini}, \citenamefont {Tusi}, \citenamefont {Franchi},
  \citenamefont {Parravicini}, \citenamefont {Repellin}, \citenamefont
  {Greschner}, \citenamefont {Inguscio}, \citenamefont {Giamarchi},
  \citenamefont {Filippone}, \citenamefont {Catani},\ and\ \citenamefont
  {Fallani}}]{zhou2022observation}%
  \BibitemOpen
  \bibfield  {author} {\bibinfo {author} {\bibfnamefont {T.-W.}\ \bibnamefont
  {Zhou}}, \bibinfo {author} {\bibfnamefont {G.}~\bibnamefont {Cappellini}},
  \bibinfo {author} {\bibfnamefont {D.}~\bibnamefont {Tusi}}, \bibinfo {author}
  {\bibfnamefont {L.}~\bibnamefont {Franchi}}, \bibinfo {author} {\bibfnamefont
  {J.}~\bibnamefont {Parravicini}}, \bibinfo {author} {\bibfnamefont
  {C.}~\bibnamefont {Repellin}}, \bibinfo {author} {\bibfnamefont
  {S.}~\bibnamefont {Greschner}}, \bibinfo {author} {\bibfnamefont
  {M.}~\bibnamefont {Inguscio}}, \bibinfo {author} {\bibfnamefont
  {T.}~\bibnamefont {Giamarchi}}, \bibinfo {author} {\bibfnamefont
  {M.}~\bibnamefont {Filippone}}, \bibinfo {author} {\bibfnamefont
  {J.}~\bibnamefont {Catani}}, \ and\ \bibinfo {author} {\bibfnamefont
  {L.}~\bibnamefont {Fallani}},\ }\href {\doibase 10.1126/science.add1969}
  {\bibfield  {journal} {\bibinfo  {journal} {Science}\ }\textbf {\bibinfo
  {volume} {381}},\ \bibinfo {pages} {427} (\bibinfo {year}
  {2023})}\BibitemShut {NoStop}%
\bibitem [{Sup()}]{SuppMats}%
  \BibitemOpen
  \href@noop {} {}\bibinfo {note} {See Supplemental Material for more
  experimental details and details on the theoretical formulation.}\BibitemShut
  {Stop}%
\bibitem [{\citenamefont {Browaeys}\ \emph {et~al.}(2016)\citenamefont
  {Browaeys}, \citenamefont {Barredo},\ and\ \citenamefont
  {Lahaye}}]{Browaeys_2016}%
  \BibitemOpen
  \bibfield  {author} {\bibinfo {author} {\bibfnamefont {A.}~\bibnamefont
  {Browaeys}}, \bibinfo {author} {\bibfnamefont {D.}~\bibnamefont {Barredo}}, \
  and\ \bibinfo {author} {\bibfnamefont {T.}~\bibnamefont {Lahaye}},\ }\href
  {\doibase 10.1088/0953-4075/49/15/152001} {\bibfield  {journal} {\bibinfo
  {journal} {Journal of Physics B: Atomic, Molecular and Optical Physics}\
  }\textbf {\bibinfo {volume} {49}},\ \bibinfo {pages} {152001} (\bibinfo
  {year} {2016})}\BibitemShut {NoStop}%
\bibitem [{\citenamefont {Peter}\ \emph {et~al.}(2012)\citenamefont {Peter},
  \citenamefont {M\"uller}, \citenamefont {Wessel},\ and\ \citenamefont
  {B\"uchler}}]{Buchler-2012}%
  \BibitemOpen
  \bibfield  {author} {\bibinfo {author} {\bibfnamefont {D.}~\bibnamefont
  {Peter}}, \bibinfo {author} {\bibfnamefont {S.}~\bibnamefont {M\"uller}},
  \bibinfo {author} {\bibfnamefont {S.}~\bibnamefont {Wessel}}, \ and\ \bibinfo
  {author} {\bibfnamefont {H.~P.}\ \bibnamefont {B\"uchler}},\ }\href {\doibase
  10.1103/PhysRevLett.109.025303} {\bibfield  {journal} {\bibinfo  {journal}
  {Phys. Rev. Lett.}\ }\textbf {\bibinfo {volume} {109}},\ \bibinfo {pages}
  {025303} (\bibinfo {year} {2012})}\BibitemShut {NoStop}%
\bibitem [{\citenamefont {Chen}\ \emph {et~al.}(2023)\citenamefont {Chen},
  \citenamefont {Bornet}, \citenamefont {Bintz}, \citenamefont {Emperauger},
  \citenamefont {Leclerc}, \citenamefont {Liu}, \citenamefont {Scholl},
  \citenamefont {Barredo}, \citenamefont {Hauschild}, \citenamefont
  {Chatterjee}, \citenamefont {Schuler}, \citenamefont {L{\"a}uchli},
  \citenamefont {Zaletel}, \citenamefont {Lahaye}, \citenamefont {Yao},\ and\
  \citenamefont {Browaeys}}]{Chen2023}%
  \BibitemOpen
  \bibfield  {author} {\bibinfo {author} {\bibfnamefont {C.}~\bibnamefont
  {Chen}}, \bibinfo {author} {\bibfnamefont {G.}~\bibnamefont {Bornet}},
  \bibinfo {author} {\bibfnamefont {M.}~\bibnamefont {Bintz}}, \bibinfo
  {author} {\bibfnamefont {G.}~\bibnamefont {Emperauger}}, \bibinfo {author}
  {\bibfnamefont {L.}~\bibnamefont {Leclerc}}, \bibinfo {author} {\bibfnamefont
  {V.~S.}\ \bibnamefont {Liu}}, \bibinfo {author} {\bibfnamefont
  {P.}~\bibnamefont {Scholl}}, \bibinfo {author} {\bibfnamefont
  {D.}~\bibnamefont {Barredo}}, \bibinfo {author} {\bibfnamefont
  {J.}~\bibnamefont {Hauschild}}, \bibinfo {author} {\bibfnamefont
  {S.}~\bibnamefont {Chatterjee}}, \bibinfo {author} {\bibfnamefont
  {M.}~\bibnamefont {Schuler}}, \bibinfo {author} {\bibfnamefont {A.~M.}\
  \bibnamefont {L{\"a}uchli}}, \bibinfo {author} {\bibfnamefont {M.~P.}\
  \bibnamefont {Zaletel}}, \bibinfo {author} {\bibfnamefont {T.}~\bibnamefont
  {Lahaye}}, \bibinfo {author} {\bibfnamefont {N.~Y.}\ \bibnamefont {Yao}}, \
  and\ \bibinfo {author} {\bibfnamefont {A.}~\bibnamefont {Browaeys}},\ }\href
  {\doibase 10.1038/s41586-023-05859-2} {\bibfield  {journal} {\bibinfo
  {journal} {Nature}\ }\textbf {\bibinfo {volume} {616}},\ \bibinfo {pages}
  {691} (\bibinfo {year} {2023})}\BibitemShut {NoStop}%
\bibitem [{\citenamefont {Defenu}\ \emph {et~al.}(2023)\citenamefont {Defenu},
  \citenamefont {Donner}, \citenamefont {Macr\`{\i}}, \citenamefont {Pagano},
  \citenamefont {Ruffo},\ and\ \citenamefont {Trombettoni}}]{defenu-LR}%
  \BibitemOpen
  \bibfield  {author} {\bibinfo {author} {\bibfnamefont {N.}~\bibnamefont
  {Defenu}}, \bibinfo {author} {\bibfnamefont {T.}~\bibnamefont {Donner}},
  \bibinfo {author} {\bibfnamefont {T.}~\bibnamefont {Macr\`{\i}}}, \bibinfo
  {author} {\bibfnamefont {G.}~\bibnamefont {Pagano}}, \bibinfo {author}
  {\bibfnamefont {S.}~\bibnamefont {Ruffo}}, \ and\ \bibinfo {author}
  {\bibfnamefont {A.}~\bibnamefont {Trombettoni}},\ }\href {\doibase
  10.1103/RevModPhys.95.035002} {\bibfield  {journal} {\bibinfo  {journal}
  {Rev. Mod. Phys.}\ }\textbf {\bibinfo {volume} {95}},\ \bibinfo {pages}
  {035002} (\bibinfo {year} {2023})}\BibitemShut {NoStop}%
\bibitem [{\citenamefont {Bornet}\ \emph {et~al.}(2023)\citenamefont {Bornet},
  \citenamefont {Emperauger}, \citenamefont {Chen}, \citenamefont {Ye},
  \citenamefont {Block}, \citenamefont {Bintz}, \citenamefont {Boyd},
  \citenamefont {Barredo}, \citenamefont {Comparin}, \citenamefont {Mezzacapo},
  \citenamefont {Roscilde}, \citenamefont {Lahaye}, \citenamefont {Yao},\ and\
  \citenamefont {Browaeys}}]{Bornet2023}%
  \BibitemOpen
  \bibfield  {author} {\bibinfo {author} {\bibfnamefont {G.}~\bibnamefont
  {Bornet}}, \bibinfo {author} {\bibfnamefont {G.}~\bibnamefont {Emperauger}},
  \bibinfo {author} {\bibfnamefont {C.}~\bibnamefont {Chen}}, \bibinfo {author}
  {\bibfnamefont {B.}~\bibnamefont {Ye}}, \bibinfo {author} {\bibfnamefont
  {M.}~\bibnamefont {Block}}, \bibinfo {author} {\bibfnamefont
  {M.}~\bibnamefont {Bintz}}, \bibinfo {author} {\bibfnamefont {J.~A.}\
  \bibnamefont {Boyd}}, \bibinfo {author} {\bibfnamefont {D.}~\bibnamefont
  {Barredo}}, \bibinfo {author} {\bibfnamefont {T.}~\bibnamefont {Comparin}},
  \bibinfo {author} {\bibfnamefont {F.}~\bibnamefont {Mezzacapo}}, \bibinfo
  {author} {\bibfnamefont {T.}~\bibnamefont {Roscilde}}, \bibinfo {author}
  {\bibfnamefont {T.}~\bibnamefont {Lahaye}}, \bibinfo {author} {\bibfnamefont
  {N.~Y.}\ \bibnamefont {Yao}}, \ and\ \bibinfo {author} {\bibfnamefont
  {A.}~\bibnamefont {Browaeys}},\ }\href {\doibase 10.1038/s41586-023-06414-9}
  {\bibfield  {journal} {\bibinfo  {journal} {Nature}\ }\textbf {\bibinfo
  {volume} {621}},\ \bibinfo {pages} {728} (\bibinfo {year}
  {2023})}\BibitemShut {NoStop}%
\bibitem [{\citenamefont {Block}\ \emph {et~al.}(2024)\citenamefont {Block},
  \citenamefont {Ye}, \citenamefont {Roberts}, \citenamefont {Chern},
  \citenamefont {Wu}, \citenamefont {Wang}, \citenamefont {Pollet},
  \citenamefont {Davis}, \citenamefont {Halperin},\ and\ \citenamefont
  {Yao}}]{Block2024}%
  \BibitemOpen
  \bibfield  {author} {\bibinfo {author} {\bibfnamefont {M.}~\bibnamefont
  {Block}}, \bibinfo {author} {\bibfnamefont {B.}~\bibnamefont {Ye}}, \bibinfo
  {author} {\bibfnamefont {B.}~\bibnamefont {Roberts}}, \bibinfo {author}
  {\bibfnamefont {S.}~\bibnamefont {Chern}}, \bibinfo {author} {\bibfnamefont
  {W.}~\bibnamefont {Wu}}, \bibinfo {author} {\bibfnamefont {Z.}~\bibnamefont
  {Wang}}, \bibinfo {author} {\bibfnamefont {L.}~\bibnamefont {Pollet}},
  \bibinfo {author} {\bibfnamefont {E.~J.}\ \bibnamefont {Davis}}, \bibinfo
  {author} {\bibfnamefont {B.~I.}\ \bibnamefont {Halperin}}, \ and\ \bibinfo
  {author} {\bibfnamefont {N.~Y.}\ \bibnamefont {Yao}},\ }\href {\doibase
  10.1038/s41567-024-02562-5} {\bibfield  {journal} {\bibinfo  {journal}
  {Nature Physics}\ }\textbf {\bibinfo {volume} {20}},\ \bibinfo {pages} {1575}
  (\bibinfo {year} {2024})}\BibitemShut {NoStop}%
\bibitem [{\citenamefont {Chen}\ \emph
  {et~al.}(2024{\natexlab{a}})\citenamefont {Chen}, \citenamefont {Huang},
  \citenamefont {Velkovsky}, \citenamefont {Hazzard}, \citenamefont {Covey},\
  and\ \citenamefont {Gadway}}]{Chen2024}%
  \BibitemOpen
  \bibfield  {author} {\bibinfo {author} {\bibfnamefont {T.}~\bibnamefont
  {Chen}}, \bibinfo {author} {\bibfnamefont {C.}~\bibnamefont {Huang}},
  \bibinfo {author} {\bibfnamefont {I.}~\bibnamefont {Velkovsky}}, \bibinfo
  {author} {\bibfnamefont {K.~R.~A.}\ \bibnamefont {Hazzard}}, \bibinfo
  {author} {\bibfnamefont {J.~P.}\ \bibnamefont {Covey}}, \ and\ \bibinfo
  {author} {\bibfnamefont {B.}~\bibnamefont {Gadway}},\ }\href {\doibase
  10.1038/s41467-024-46823-6} {\bibfield  {journal} {\bibinfo  {journal}
  {Nature Communications}\ }\textbf {\bibinfo {volume} {15}},\ \bibinfo {pages}
  {2675} (\bibinfo {year} {2024}{\natexlab{a}})}\BibitemShut {NoStop}%
\bibitem [{\citenamefont {Chen}\ \emph
  {et~al.}(2024{\natexlab{b}})\citenamefont {Chen}, \citenamefont {Huang},
  \citenamefont {Gadway},\ and\ \citenamefont {Covey}}]{Chen2024a}%
  \BibitemOpen
  \bibfield  {author} {\bibinfo {author} {\bibfnamefont {T.}~\bibnamefont
  {Chen}}, \bibinfo {author} {\bibfnamefont {C.}~\bibnamefont {Huang}},
  \bibinfo {author} {\bibfnamefont {B.}~\bibnamefont {Gadway}}, \ and\ \bibinfo
  {author} {\bibfnamefont {J.~P.}\ \bibnamefont {Covey}},\ }\href {\doibase
  10.1103/PhysRevLett.133.120604} {\bibfield  {journal} {\bibinfo  {journal}
  {Phys. Rev. Lett.}\ }\textbf {\bibinfo {volume} {133}},\ \bibinfo {pages}
  {120604} (\bibinfo {year} {2024}{\natexlab{b}})}\BibitemShut {NoStop}%
\bibitem [{\citenamefont {Huang}\ \emph {et~al.}(2026)\citenamefont {Huang},
  \citenamefont {Chen}, \citenamefont {Liang}, \citenamefont {Krebs},
  \citenamefont {Springhorn}, \citenamefont {Li}, \citenamefont {Tian},
  \citenamefont {Hazzard}, \citenamefont {Covey},\ and\ \citenamefont
  {Gadway}}]{huang-prx}%
  \BibitemOpen
  \bibfield  {author} {\bibinfo {author} {\bibfnamefont {C.}~\bibnamefont
  {Huang}}, \bibinfo {author} {\bibfnamefont {T.}~\bibnamefont {Chen}},
  \bibinfo {author} {\bibfnamefont {Q.}~\bibnamefont {Liang}}, \bibinfo
  {author} {\bibfnamefont {M.~A.}\ \bibnamefont {Krebs}}, \bibinfo {author}
  {\bibfnamefont {E.}~\bibnamefont {Springhorn}}, \bibinfo {author}
  {\bibfnamefont {R.}~\bibnamefont {Li}}, \bibinfo {author} {\bibfnamefont
  {M.}~\bibnamefont {Tian}}, \bibinfo {author} {\bibfnamefont {K.~R.~A.}\
  \bibnamefont {Hazzard}}, \bibinfo {author} {\bibfnamefont {J.~P.}\
  \bibnamefont {Covey}}, \ and\ \bibinfo {author} {\bibfnamefont
  {B.}~\bibnamefont {Gadway}},\ }\href {\doibase 10.1103/bf85-ydvh} {\bibfield
  {journal} {\bibinfo  {journal} {Phys. Rev. X}\ }\textbf {\bibinfo {volume}
  {16}},\ \bibinfo {pages} {031075} (\bibinfo {year} {2026})}\BibitemShut
  {NoStop}%
\bibitem [{\citenamefont {Muleady}\ \emph {et~al.}(2023)\citenamefont
  {Muleady}, \citenamefont {Yang}, \citenamefont {White},\ and\ \citenamefont
  {Rey}}]{PhysRevLett.131.150401}%
  \BibitemOpen
  \bibfield  {author} {\bibinfo {author} {\bibfnamefont {S.~R.}\ \bibnamefont
  {Muleady}}, \bibinfo {author} {\bibfnamefont {M.}~\bibnamefont {Yang}},
  \bibinfo {author} {\bibfnamefont {S.~R.}\ \bibnamefont {White}}, \ and\
  \bibinfo {author} {\bibfnamefont {A.~M.}\ \bibnamefont {Rey}},\ }\href
  {\doibase 10.1103/PhysRevLett.131.150401} {\bibfield  {journal} {\bibinfo
  {journal} {Phys. Rev. Lett.}\ }\textbf {\bibinfo {volume} {131}},\ \bibinfo
  {pages} {150401} (\bibinfo {year} {2023})}\BibitemShut {NoStop}%
\bibitem [{\citenamefont {Haegeman}\ \emph {et~al.}(2011)\citenamefont
  {Haegeman}, \citenamefont {Cirac}, \citenamefont {Osborne}, \citenamefont
  {Pi{\ifmmode \check{z}\else \v{z}\fi{}}orn}, \citenamefont {Verschelde},\
  and\ \citenamefont {Verstraete}}]{Haegeman_TDVP}%
  \BibitemOpen
  \bibfield  {author} {\bibinfo {author} {\bibfnamefont {J.}~\bibnamefont
  {Haegeman}}, \bibinfo {author} {\bibfnamefont {J.~I.}\ \bibnamefont {Cirac}},
  \bibinfo {author} {\bibfnamefont {T.~J.}\ \bibnamefont {Osborne}}, \bibinfo
  {author} {\bibfnamefont {I.}~\bibnamefont {Pi{\ifmmode \check{z}\else
  \v{z}\fi{}}orn}}, \bibinfo {author} {\bibfnamefont {H.}~\bibnamefont
  {Verschelde}}, \ and\ \bibinfo {author} {\bibfnamefont {F.}~\bibnamefont
  {Verstraete}},\ }\href {\doibase 10.1103/PhysRevLett.107.070601} {\bibfield
  {journal} {\bibinfo  {journal} {Phys. Rev. Lett.}\ }\textbf {\bibinfo
  {volume} {107}},\ \bibinfo {pages} {070601} (\bibinfo {year}
  {2011})}\BibitemShut {NoStop}%
\bibitem [{\citenamefont {Haegeman}\ \emph {et~al.}(2016)\citenamefont
  {Haegeman}, \citenamefont {Lubich}, \citenamefont {Oseledets}, \citenamefont
  {Vandereycken},\ and\ \citenamefont {Verstraete}}]{PhysRevB.94.165116}%
  \BibitemOpen
  \bibfield  {author} {\bibinfo {author} {\bibfnamefont {J.}~\bibnamefont
  {Haegeman}}, \bibinfo {author} {\bibfnamefont {C.}~\bibnamefont {Lubich}},
  \bibinfo {author} {\bibfnamefont {I.}~\bibnamefont {Oseledets}}, \bibinfo
  {author} {\bibfnamefont {B.}~\bibnamefont {Vandereycken}}, \ and\ \bibinfo
  {author} {\bibfnamefont {F.}~\bibnamefont {Verstraete}},\ }\href {\doibase
  10.1103/PhysRevB.94.165116} {\bibfield  {journal} {\bibinfo  {journal} {Phys.
  Rev. B}\ }\textbf {\bibinfo {volume} {94}},\ \bibinfo {pages} {165116}
  (\bibinfo {year} {2016})}\BibitemShut {NoStop}%
\bibitem [{\citenamefont {Signoles}\ \emph {et~al.}(2014)\citenamefont
  {Signoles}, \citenamefont {Facon}, \citenamefont {Grosso}, \citenamefont
  {Dotsenko}, \citenamefont {Haroche}, \citenamefont {Raimond}, \citenamefont
  {Brune},\ and\ \citenamefont {Gleyzes}}]{Signoles2014}%
  \BibitemOpen
  \bibfield  {author} {\bibinfo {author} {\bibfnamefont {A.}~\bibnamefont
  {Signoles}}, \bibinfo {author} {\bibfnamefont {A.}~\bibnamefont {Facon}},
  \bibinfo {author} {\bibfnamefont {D.}~\bibnamefont {Grosso}}, \bibinfo
  {author} {\bibfnamefont {I.}~\bibnamefont {Dotsenko}}, \bibinfo {author}
  {\bibfnamefont {S.}~\bibnamefont {Haroche}}, \bibinfo {author} {\bibfnamefont
  {J.-M.}\ \bibnamefont {Raimond}}, \bibinfo {author} {\bibfnamefont
  {M.}~\bibnamefont {Brune}}, \ and\ \bibinfo {author} {\bibfnamefont
  {S.}~\bibnamefont {Gleyzes}},\ }\href {\doibase 10.1038/nphys3076} {\bibfield
   {journal} {\bibinfo  {journal} {Nature Physics}\ }\textbf {\bibinfo {volume}
  {10}},\ \bibinfo {pages} {715} (\bibinfo {year} {2014})}\BibitemShut
  {NoStop}%
\bibitem [{\citenamefont {Pikovski}\ \emph {et~al.}(2010)\citenamefont
  {Pikovski}, \citenamefont {Klawunn}, \citenamefont {Shlyapnikov},\ and\
  \citenamefont {Santos}}]{Interlayer-pair}%
  \BibitemOpen
  \bibfield  {author} {\bibinfo {author} {\bibfnamefont {A.}~\bibnamefont
  {Pikovski}}, \bibinfo {author} {\bibfnamefont {M.}~\bibnamefont {Klawunn}},
  \bibinfo {author} {\bibfnamefont {G.~V.}\ \bibnamefont {Shlyapnikov}}, \ and\
  \bibinfo {author} {\bibfnamefont {L.}~\bibnamefont {Santos}},\ }\href
  {\doibase 10.1103/PhysRevLett.105.215302} {\bibfield  {journal} {\bibinfo
  {journal} {Phys. Rev. Lett.}\ }\textbf {\bibinfo {volume} {105}},\ \bibinfo
  {pages} {215302} (\bibinfo {year} {2010})}\BibitemShut {NoStop}%
\bibitem [{\citenamefont {Preiss}\ \emph {et~al.}(2015)\citenamefont {Preiss},
  \citenamefont {Ma}, \citenamefont {Tai}, \citenamefont {Lukin}, \citenamefont
  {Rispoli}, \citenamefont {Zupancic}, \citenamefont {Lahini}, \citenamefont
  {Islam},\ and\ \citenamefont {Greiner}}]{Preiss-QWalk}%
  \BibitemOpen
  \bibfield  {author} {\bibinfo {author} {\bibfnamefont {P.~M.}\ \bibnamefont
  {Preiss}}, \bibinfo {author} {\bibfnamefont {R.}~\bibnamefont {Ma}}, \bibinfo
  {author} {\bibfnamefont {M.~E.}\ \bibnamefont {Tai}}, \bibinfo {author}
  {\bibfnamefont {A.}~\bibnamefont {Lukin}}, \bibinfo {author} {\bibfnamefont
  {M.}~\bibnamefont {Rispoli}}, \bibinfo {author} {\bibfnamefont
  {P.}~\bibnamefont {Zupancic}}, \bibinfo {author} {\bibfnamefont
  {Y.}~\bibnamefont {Lahini}}, \bibinfo {author} {\bibfnamefont
  {R.}~\bibnamefont {Islam}}, \ and\ \bibinfo {author} {\bibfnamefont
  {M.}~\bibnamefont {Greiner}},\ }\href {\doibase 10.1126/science.1260364}
  {\bibfield  {journal} {\bibinfo  {journal} {Science}\ }\textbf {\bibinfo
  {volume} {347}},\ \bibinfo {pages} {1229} (\bibinfo {year}
  {2015})}\BibitemShut {NoStop}%
\bibitem [{\citenamefont {Bensch}\ \emph {et~al.}(2026)\citenamefont {Bensch},
  \citenamefont {Borla}, \citenamefont {Balducci}, \citenamefont {Osterholz},
  \citenamefont {Tang}, \citenamefont {Sheela}, \citenamefont {Chandran},
  \citenamefont {Moessner}, \citenamefont {Halimeh},\ and\ \citenamefont
  {Groß}}]{bensch2026observationfarfromequilibriumscalingtransient}%
  \BibitemOpen
  \bibfield  {author} {\bibinfo {author} {\bibfnamefont {F.}~\bibnamefont
  {Bensch}}, \bibinfo {author} {\bibfnamefont {U.}~\bibnamefont {Borla}},
  \bibinfo {author} {\bibfnamefont {F.}~\bibnamefont {Balducci}}, \bibinfo
  {author} {\bibfnamefont {P.}~\bibnamefont {Osterholz}}, \bibinfo {author}
  {\bibfnamefont {S.}~\bibnamefont {Tang}}, \bibinfo {author} {\bibfnamefont
  {S.~B.}\ \bibnamefont {Sheela}}, \bibinfo {author} {\bibfnamefont
  {A.}~\bibnamefont {Chandran}}, \bibinfo {author} {\bibfnamefont
  {R.}~\bibnamefont {Moessner}}, \bibinfo {author} {\bibfnamefont {J.~C.}\
  \bibnamefont {Halimeh}}, \ and\ \bibinfo {author} {\bibfnamefont
  {C.}~\bibnamefont {Groß}},\ }\href@noop {} {\enquote {\bibinfo {title}
  {Observation of far-from-equilibrium scaling in the transient dynamics of
  {2D} quantum magnets},}\ } (\bibinfo {year} {2026}),\ \Eprint
  {http://arxiv.org/abs/2608.07211} {arXiv:2608.07211 [cond-mat.quant-gas]}
  \BibitemShut {NoStop}%
\bibitem [{\citenamefont {Kartashov}\ \emph {et~al.}(2011)\citenamefont
  {Kartashov}, \citenamefont {Malomed},\ and\ \citenamefont
  {Torner}}]{Soliton}%
  \BibitemOpen
  \bibfield  {author} {\bibinfo {author} {\bibfnamefont {Y.~V.}\ \bibnamefont
  {Kartashov}}, \bibinfo {author} {\bibfnamefont {B.~A.}\ \bibnamefont
  {Malomed}}, \ and\ \bibinfo {author} {\bibfnamefont {L.}~\bibnamefont
  {Torner}},\ }\href {\doibase 10.1103/RevModPhys.83.247} {\bibfield  {journal}
  {\bibinfo  {journal} {Rev. Mod. Phys.}\ }\textbf {\bibinfo {volume} {83}},\
  \bibinfo {pages} {247} (\bibinfo {year} {2011})}\BibitemShut {NoStop}%
\bibitem [{\citenamefont {de~L\'es\'eleuc}\ \emph {et~al.}(2017)\citenamefont
  {de~L\'es\'eleuc}, \citenamefont {Barredo}, \citenamefont {Lienhard},
  \citenamefont {Browaeys},\ and\ \citenamefont {Lahaye}}]{Sylvain}%
  \BibitemOpen
  \bibfield  {author} {\bibinfo {author} {\bibfnamefont {S.}~\bibnamefont
  {de~L\'es\'eleuc}}, \bibinfo {author} {\bibfnamefont {D.}~\bibnamefont
  {Barredo}}, \bibinfo {author} {\bibfnamefont {V.}~\bibnamefont {Lienhard}},
  \bibinfo {author} {\bibfnamefont {A.}~\bibnamefont {Browaeys}}, \ and\
  \bibinfo {author} {\bibfnamefont {T.}~\bibnamefont {Lahaye}},\ }\href
  {\doibase 10.1103/PhysRevLett.119.053202} {\bibfield  {journal} {\bibinfo
  {journal} {Phys. Rev. Lett.}\ }\textbf {\bibinfo {volume} {119}},\ \bibinfo
  {pages} {053202} (\bibinfo {year} {2017})}\BibitemShut {NoStop}%
\bibitem [{\citenamefont {Wang}\ and\ \citenamefont
  {Hazzard}(2025)}]{Wang2025}%
  \BibitemOpen
  \bibfield  {author} {\bibinfo {author} {\bibfnamefont {Z.}~\bibnamefont
  {Wang}}\ and\ \bibinfo {author} {\bibfnamefont {K.~R.~A.}\ \bibnamefont
  {Hazzard}},\ }\href {\doibase 10.1038/s41586-024-08262-7} {\bibfield
  {journal} {\bibinfo  {journal} {Nature}\ }\textbf {\bibinfo {volume} {637}},\
  \bibinfo {pages} {314} (\bibinfo {year} {2025})}\BibitemShut {NoStop}%
\bibitem [{\citenamefont {Krebs}\ \emph {et~al.}(2026)\citenamefont {Krebs},
  \citenamefont {Guha~Roy}, \citenamefont {Huang}, \citenamefont {Liang},
  \citenamefont {Springhorn}, \citenamefont {Sharma}, \citenamefont {Li},
  \citenamefont {Tian}, \citenamefont {Chen}, \citenamefont {Hazzard},\ and\
  \citenamefont {Gadway}}]{Krebs2026Zenodo}%
  \BibitemOpen
  \bibfield  {author} {\bibinfo {author} {\bibfnamefont {M.~A.}\ \bibnamefont
  {Krebs}}, \bibinfo {author} {\bibfnamefont {S.}~\bibnamefont {Guha~Roy}},
  \bibinfo {author} {\bibfnamefont {C.}~\bibnamefont {Huang}}, \bibinfo
  {author} {\bibfnamefont {Q.}~\bibnamefont {Liang}}, \bibinfo {author}
  {\bibfnamefont {E.}~\bibnamefont {Springhorn}}, \bibinfo {author}
  {\bibfnamefont {V.}~\bibnamefont {Sharma}}, \bibinfo {author} {\bibfnamefont
  {R.}~\bibnamefont {Li}}, \bibinfo {author} {\bibfnamefont {M.}~\bibnamefont
  {Tian}}, \bibinfo {author} {\bibfnamefont {T.}~\bibnamefont {Chen}}, \bibinfo
  {author} {\bibfnamefont {K.~R.~A.}\ \bibnamefont {Hazzard}}, \ and\ \bibinfo
  {author} {\bibfnamefont {B.}~\bibnamefont {Gadway}},\ }\href@noop {}
  {\enquote {\bibinfo {title} {{Data for `Freezing and thermalization of
  quantum membrane states in dipolar Rydberg arrays'}},}\ }\bibinfo
  {howpublished} {Zenodo,
  \href{https://doi.org/10.5281/zenodo.24790212}{10.5281/zenodo.24790212}}
  (\bibinfo {year} {2026})\BibitemShut {NoStop}%
\bibitem [{\citenamefont {Brown}\ \emph {et~al.}(2019)\citenamefont {Brown},
  \citenamefont {Thiele}, \citenamefont {Kiehl}, \citenamefont {Hsu},\ and\
  \citenamefont {Regal}}]{brown_gray-molasses_2019}%
  \BibitemOpen
  \bibfield  {author} {\bibinfo {author} {\bibfnamefont {M.~O.}\ \bibnamefont
  {Brown}}, \bibinfo {author} {\bibfnamefont {T.}~\bibnamefont {Thiele}},
  \bibinfo {author} {\bibfnamefont {C.}~\bibnamefont {Kiehl}}, \bibinfo
  {author} {\bibfnamefont {T.-W.}\ \bibnamefont {Hsu}}, \ and\ \bibinfo
  {author} {\bibfnamefont {C.~A.}\ \bibnamefont {Regal}},\ }\href {\doibase
  10.1103/PhysRevX.9.011057} {\bibfield  {journal} {\bibinfo  {journal} {Phys.
  Rev. X}\ }\textbf {\bibinfo {volume} {9}},\ \bibinfo {pages} {011057}
  (\bibinfo {year} {2019})}\BibitemShut {NoStop}%
\bibitem [{\citenamefont {Glicenstein}\ \emph {et~al.}(2021)\citenamefont
  {Glicenstein}, \citenamefont {Ferioli}, \citenamefont {Brossard},
  \citenamefont {Sortais}, \citenamefont {Barredo}, \citenamefont {Nogrette},
  \citenamefont {Ferrier-Barbut},\ and\ \citenamefont {Browaeys}}]{Brow-GM}%
  \BibitemOpen
  \bibfield  {author} {\bibinfo {author} {\bibfnamefont {A.}~\bibnamefont
  {Glicenstein}}, \bibinfo {author} {\bibfnamefont {G.}~\bibnamefont
  {Ferioli}}, \bibinfo {author} {\bibfnamefont {L.}~\bibnamefont {Brossard}},
  \bibinfo {author} {\bibfnamefont {Y.~R.~P.}\ \bibnamefont {Sortais}},
  \bibinfo {author} {\bibfnamefont {D.}~\bibnamefont {Barredo}}, \bibinfo
  {author} {\bibfnamefont {F.}~\bibnamefont {Nogrette}}, \bibinfo {author}
  {\bibfnamefont {I.}~\bibnamefont {Ferrier-Barbut}}, \ and\ \bibinfo {author}
  {\bibfnamefont {A.}~\bibnamefont {Browaeys}},\ }\href {\doibase
  10.1103/PhysRevA.103.043301} {\bibfield  {journal} {\bibinfo  {journal}
  {Phys. Rev. A}\ }\textbf {\bibinfo {volume} {103}},\ \bibinfo {pages}
  {043301} (\bibinfo {year} {2021})}\BibitemShut {NoStop}%
\bibitem [{\citenamefont {Ang'ong'a}\ \emph {et~al.}(2022)\citenamefont
  {Ang'ong'a}, \citenamefont {Huang}, \citenamefont {Covey},\ and\
  \citenamefont {Gadway}}]{JacksonPRR}%
  \BibitemOpen
  \bibfield  {author} {\bibinfo {author} {\bibfnamefont {J.}~\bibnamefont
  {Ang'ong'a}}, \bibinfo {author} {\bibfnamefont {C.}~\bibnamefont {Huang}},
  \bibinfo {author} {\bibfnamefont {J.~P.}\ \bibnamefont {Covey}}, \ and\
  \bibinfo {author} {\bibfnamefont {B.}~\bibnamefont {Gadway}},\ }\href
  {\doibase 10.1103/PhysRevResearch.4.013240} {\bibfield  {journal} {\bibinfo
  {journal} {Phys. Rev. Res.}\ }\textbf {\bibinfo {volume} {4}},\ \bibinfo
  {pages} {013240} (\bibinfo {year} {2022})}\BibitemShut {NoStop}%
\bibitem [{\citenamefont {Tian}\ \emph {et~al.}(2023)\citenamefont {Tian},
  \citenamefont {Wee}, \citenamefont {Qu}, \citenamefont {Lim}, \citenamefont
  {Datla}, \citenamefont {Koh},\ and\ \citenamefont
  {Loh}}]{tian_parallel_2023}%
  \BibitemOpen
  \bibfield  {author} {\bibinfo {author} {\bibfnamefont {W.}~\bibnamefont
  {Tian}}, \bibinfo {author} {\bibfnamefont {W.~J.}\ \bibnamefont {Wee}},
  \bibinfo {author} {\bibfnamefont {A.}~\bibnamefont {Qu}}, \bibinfo {author}
  {\bibfnamefont {B.~J.~M.}\ \bibnamefont {Lim}}, \bibinfo {author}
  {\bibfnamefont {P.~R.}\ \bibnamefont {Datla}}, \bibinfo {author}
  {\bibfnamefont {V.~P.~W.}\ \bibnamefont {Koh}}, \ and\ \bibinfo {author}
  {\bibfnamefont {H.}~\bibnamefont {Loh}},\ }\href {\doibase
  10.1103/PhysRevApplied.19.034048} {\bibfield  {journal} {\bibinfo  {journal}
  {Phys. Rev. Appl.}\ }\textbf {\bibinfo {volume} {19}},\ \bibinfo {pages}
  {034048} (\bibinfo {year} {2023})}\BibitemShut {NoStop}%
\bibitem [{\citenamefont {{\v{S}}ibali{\'c}}\ \emph {et~al.}(2017)\citenamefont
  {{\v{S}}ibali{\'c}}, \citenamefont {Pritchard}, \citenamefont {Adams},\ and\
  \citenamefont {Weatherill}}]{Sibalic2017ARC}%
  \BibitemOpen
  \bibfield  {author} {\bibinfo {author} {\bibfnamefont {N.}~\bibnamefont
  {{\v{S}}ibali{\'c}}}, \bibinfo {author} {\bibfnamefont {J.~D.}\ \bibnamefont
  {Pritchard}}, \bibinfo {author} {\bibfnamefont {C.~S.}\ \bibnamefont
  {Adams}}, \ and\ \bibinfo {author} {\bibfnamefont {K.~J.}\ \bibnamefont
  {Weatherill}},\ }\href {\doibase 10.1016/j.cpc.2017.06.015} {\bibfield
  {journal} {\bibinfo  {journal} {Comput. Phys. Commun.}\ }\textbf {\bibinfo
  {volume} {220}},\ \bibinfo {pages} {319} (\bibinfo {year}
  {2017})}\BibitemShut {NoStop}%
\bibitem [{\citenamefont {Robertson}\ \emph {et~al.}(2021)\citenamefont
  {Robertson}, \citenamefont {{\v{S}}ibali{\'c}}, \citenamefont {Potvliege},\
  and\ \citenamefont {Jones}}]{Robertson2021ARC3}%
  \BibitemOpen
  \bibfield  {author} {\bibinfo {author} {\bibfnamefont {E.~J.}\ \bibnamefont
  {Robertson}}, \bibinfo {author} {\bibfnamefont {N.}~\bibnamefont
  {{\v{S}}ibali{\'c}}}, \bibinfo {author} {\bibfnamefont {R.~M.}\ \bibnamefont
  {Potvliege}}, \ and\ \bibinfo {author} {\bibfnamefont {M.~P.~A.}\
  \bibnamefont {Jones}},\ }\href {\doibase 10.1016/j.cpc.2020.107814}
  {\bibfield  {journal} {\bibinfo  {journal} {Comput. Phys. Commun.}\ }\textbf
  {\bibinfo {volume} {261}},\ \bibinfo {pages} {107814} (\bibinfo {year}
  {2021})}\BibitemShut {NoStop}%
\bibitem [{\citenamefont {Yan}\ \emph {et~al.}(2013)\citenamefont {Yan},
  \citenamefont {Moses}, \citenamefont {Gadway}, \citenamefont {Covey},
  \citenamefont {Hazzard}, \citenamefont {Rey}, \citenamefont {Jin},\ and\
  \citenamefont {Ye}}]{Yan2013}%
  \BibitemOpen
  \bibfield  {author} {\bibinfo {author} {\bibfnamefont {B.}~\bibnamefont
  {Yan}}, \bibinfo {author} {\bibfnamefont {S.~A.}\ \bibnamefont {Moses}},
  \bibinfo {author} {\bibfnamefont {B.}~\bibnamefont {Gadway}}, \bibinfo
  {author} {\bibfnamefont {J.~P.}\ \bibnamefont {Covey}}, \bibinfo {author}
  {\bibfnamefont {K.~R.~A.}\ \bibnamefont {Hazzard}}, \bibinfo {author}
  {\bibfnamefont {A.~M.}\ \bibnamefont {Rey}}, \bibinfo {author} {\bibfnamefont
  {D.~S.}\ \bibnamefont {Jin}}, \ and\ \bibinfo {author} {\bibfnamefont
  {J.}~\bibnamefont {Ye}},\ }\href {\doibase 10.1038/nature12483} {\bibfield
  {journal} {\bibinfo  {journal} {Nature}\ }\textbf {\bibinfo {volume} {501}},\
  \bibinfo {pages} {521} (\bibinfo {year} {2013})}\BibitemShut {NoStop}%
\bibitem [{\citenamefont {Weber}\ \emph {et~al.}(2017)\citenamefont {Weber},
  \citenamefont {Tresp}, \citenamefont {Menke}, \citenamefont {Urvoy},
  \citenamefont {Firstenberg}, \citenamefont {B{\"u}chler},\ and\ \citenamefont
  {Hofferberth}}]{Weber2017PairInteraction}%
  \BibitemOpen
  \bibfield  {author} {\bibinfo {author} {\bibfnamefont {S.}~\bibnamefont
  {Weber}}, \bibinfo {author} {\bibfnamefont {C.}~\bibnamefont {Tresp}},
  \bibinfo {author} {\bibfnamefont {H.}~\bibnamefont {Menke}}, \bibinfo
  {author} {\bibfnamefont {A.}~\bibnamefont {Urvoy}}, \bibinfo {author}
  {\bibfnamefont {O.}~\bibnamefont {Firstenberg}}, \bibinfo {author}
  {\bibfnamefont {H.~P.}\ \bibnamefont {B{\"u}chler}}, \ and\ \bibinfo {author}
  {\bibfnamefont {S.}~\bibnamefont {Hofferberth}},\ }\href {\doibase
  10.1088/1361-6455/aa743a} {\bibfield  {journal} {\bibinfo  {journal} {J.
  Phys. B: At. Mol. Opt. Phys.}\ }\textbf {\bibinfo {volume} {50}},\ \bibinfo
  {pages} {133001} (\bibinfo {year} {2017})}\BibitemShut {NoStop}%
\bibitem [{\citenamefont {Wang}\ \emph {et~al.}(2021)\citenamefont {Wang},
  \citenamefont {Foss-Feig},\ and\ \citenamefont
  {Hazzard}}]{Zhiyuan_finite_size}%
  \BibitemOpen
  \bibfield  {author} {\bibinfo {author} {\bibfnamefont {Z.}~\bibnamefont
  {Wang}}, \bibinfo {author} {\bibfnamefont {M.}~\bibnamefont {Foss-Feig}}, \
  and\ \bibinfo {author} {\bibfnamefont {K.~R.~A.}\ \bibnamefont {Hazzard}},\
  }\href {\doibase 10.1103/PhysRevResearch.3.L032047} {\bibfield  {journal}
  {\bibinfo  {journal} {Phys. Rev. Res.}\ }\textbf {\bibinfo {volume} {3}},\
  \bibinfo {pages} {L032047} (\bibinfo {year} {2021})}\BibitemShut {NoStop}%
\bibitem [{\citenamefont {Efron}(1979)}]{Efron1979Bootstrap}%
  \BibitemOpen
  \bibfield  {author} {\bibinfo {author} {\bibfnamefont {B.}~\bibnamefont
  {Efron}},\ }\href {\doibase 10.1214/aos/1176344552} {\bibfield  {journal}
  {\bibinfo  {journal} {Ann. Statist.}\ }\textbf {\bibinfo {volume} {7}},\
  \bibinfo {pages} {1} (\bibinfo {year} {1979})}\BibitemShut {NoStop}%
\bibitem [{\citenamefont {Efron}\ and\ \citenamefont
  {Tibshirani}(1993)}]{Efron1993Bootstrap}%
  \BibitemOpen
  \bibfield  {author} {\bibinfo {author} {\bibfnamefont {B.}~\bibnamefont
  {Efron}}\ and\ \bibinfo {author} {\bibfnamefont {R.~J.}\ \bibnamefont
  {Tibshirani}},\ }\href@noop {} {\emph {\bibinfo {title} {An Introduction to
  the Bootstrap}}}\ (\bibinfo  {publisher} {Chapman \& Hall},\ \bibinfo
  {address} {New York},\ \bibinfo {year} {1993})\BibitemShut {NoStop}%
\bibitem [{\citenamefont {Jeffreys}(1961)}]{Jeffreys1961}%
  \BibitemOpen
  \bibfield  {author} {\bibinfo {author} {\bibfnamefont {H.}~\bibnamefont
  {Jeffreys}},\ }\href@noop {} {\emph {\bibinfo {title} {Theory of
  Probability}}},\ \bibinfo {edition} {3rd}\ ed.\ (\bibinfo  {publisher}
  {Oxford University Press},\ \bibinfo {address} {Oxford},\ \bibinfo {year}
  {1961})\BibitemShut {NoStop}%
\bibitem [{\citenamefont {Brasil}\ \emph {et~al.}(2013)\citenamefont {Brasil},
  \citenamefont {Fanchini},\ and\ \citenamefont {Napolitano}}]{lindblad1}%
  \BibitemOpen
  \bibfield  {author} {\bibinfo {author} {\bibfnamefont {C.~A.}\ \bibnamefont
  {Brasil}}, \bibinfo {author} {\bibfnamefont {F.~F.}\ \bibnamefont
  {Fanchini}}, \ and\ \bibinfo {author} {\bibfnamefont {R.~d.~J.}\ \bibnamefont
  {Napolitano}},\ }\href {\doibase 10.1590/s1806-11172013000100003} {\bibfield
  {journal} {\bibinfo  {journal} {Revista Brasileira de Ensino de Física}\
  }\textbf {\bibinfo {volume} {35}},\ \bibinfo {pages} {01–09} (\bibinfo
  {year} {2013})}\BibitemShut {NoStop}%
\bibitem [{\citenamefont {Stefanini}\ \emph {et~al.}(2026)\citenamefont
  {Stefanini}, \citenamefont {Ziolkowska}, \citenamefont {Budker},
  \citenamefont {Poschinger}, \citenamefont {Schmidt-Kaler}, \citenamefont
  {Browaeys}, \citenamefont {Imamoglu}, \citenamefont {Chang},\ and\
  \citenamefont {Marino}}]{lindblad2}%
  \BibitemOpen
  \bibfield  {author} {\bibinfo {author} {\bibfnamefont {M.}~\bibnamefont
  {Stefanini}}, \bibinfo {author} {\bibfnamefont {A.~A.}\ \bibnamefont
  {Ziolkowska}}, \bibinfo {author} {\bibfnamefont {D.}~\bibnamefont {Budker}},
  \bibinfo {author} {\bibfnamefont {U.}~\bibnamefont {Poschinger}}, \bibinfo
  {author} {\bibfnamefont {F.}~\bibnamefont {Schmidt-Kaler}}, \bibinfo {author}
  {\bibfnamefont {A.}~\bibnamefont {Browaeys}}, \bibinfo {author}
  {\bibfnamefont {A.}~\bibnamefont {Imamoglu}}, \bibinfo {author}
  {\bibfnamefont {D.}~\bibnamefont {Chang}}, \ and\ \bibinfo {author}
  {\bibfnamefont {J.}~\bibnamefont {Marino}},\ }\href {\doibase
  10.21468/SciPostPhysLectNotes.129} {\bibfield  {journal} {\bibinfo  {journal}
  {SciPost Phys. Lect. Notes}\ }\textbf {\bibinfo {volume} {129}} (\bibinfo
  {year} {2026}),\ 10.21468/SciPostPhysLectNotes.129}\BibitemShut {NoStop}%
\bibitem [{\citenamefont {Fishman}\ \emph {et~al.}(2022)\citenamefont
  {Fishman}, \citenamefont {White},\ and\ \citenamefont
  {Stoudenmire}}]{SciPostPhysCodeb.4}%
  \BibitemOpen
  \bibfield  {author} {\bibinfo {author} {\bibfnamefont {M.}~\bibnamefont
  {Fishman}}, \bibinfo {author} {\bibfnamefont {S.}~\bibnamefont {White}}, \
  and\ \bibinfo {author} {\bibfnamefont {E.~M.}\ \bibnamefont {Stoudenmire}},\
  }\href {\doibase 10.21468/SciPostPhysCodeb.4} {\bibfield  {journal} {\bibinfo
   {journal} {SciPost Phys. Codebases}\ }\textbf {\bibinfo {volume} {4}}
  (\bibinfo {year} {2022}),\ 10.21468/SciPostPhysCodeb.4}\BibitemShut {NoStop}%
\bibitem [{\citenamefont {Yang}\ and\ \citenamefont
  {White}(2020)}]{PhysRevB.102.094315}%
  \BibitemOpen
  \bibfield  {author} {\bibinfo {author} {\bibfnamefont {M.}~\bibnamefont
  {Yang}}\ and\ \bibinfo {author} {\bibfnamefont {S.~R.}\ \bibnamefont
  {White}},\ }\href {\doibase 10.1103/PhysRevB.102.094315} {\bibfield
  {journal} {\bibinfo  {journal} {Phys. Rev. B}\ }\textbf {\bibinfo {volume}
  {102}},\ \bibinfo {pages} {094315} (\bibinfo {year} {2020})}\BibitemShut
  {NoStop}%
\end{thebibliography}%

\clearpage

\renewcommand{\thefigure}{S\arabic{figure}}
\renewcommand{\thetable}{S\Roman{table}}
\renewcommand{\theequation}{S\arabic{equation}}
\renewcommand{\thepage}{S\arabic{page}}
\setcounter{figure}{0}
\setcounter{table}{0}
\setcounter{equation}{0}
\renewcommand{\theHfigure}{S\arabic{figure}}\renewcommand{\theHtable}{S\Roman{table}}\renewcommand{\theHequation}{S\arabic{equation}}
\setcounter{page}{1}

\setcounter{section}{0}
\setcounter{secnumdepth}{3}
\renewcommand{\thesection}{\Roman{section}}
\renewcommand{\thesubsection}{\Alph{subsection}}
\renewcommand{\thesubsubsection}{\arabic{subsubsection}}
\setcounter{tocdepth}{2}

\begin{widetext}

\begin{center}
{\large \textbf{Supplemental Material for: \\
``Freezing and thermalization of quantum membrane states in dipolar Rydberg arrays''}}
\end{center}

\let\addcontentsline\origaddcontentsline
{\small\tableofcontents}

\newpage

\section{Experimental system details}

\subsection{Experimental setup}

These experiments are based on a two-chamber apparatus for $^{87}$Rb atom arrays. The source chamber utilizes current-controlled rubidium dispensers (situated in the arm of a custom glass cell from Precision Glassblowing) to feed a two-dimensional magneto-optical trap (2D-MOT). The 2D-MOT is formed by a quadrupole magnetic field and a pair of elliptical-profile, retro-reflected cycling (780~nm, detuned by $\approx$10~MHz from the $\ket{5S_{1/2}, F=2}$ to $\ket{5P_{3/2}, F'=3}$ D$_{2}$ transition) and repump (795~nm, resonant with the $\ket{5S_{1/2}, F=1}$ to $\ket{5P_{1/2}, F'=2}$ D$_{1}$ transition) beams. The 2D-MOT transversely cools and confines atoms that effusively leak out into a separated (by a differential pumping tube) science chamber. 

The octagonal quartz cell (Precision Glassblowing) of the science chamber and much of its surrounding environment are depicted in Fig.~\ref{FIG:figS1}. The 2D-MOT source feeds atoms into a 3D-MOT centered in the science cell, similarly operating with near-resonant D$_{2}$ cycling light ($\approx$20~MHz detuning) and resonant D$_{1}$ repump light. After 3D-MOT loading for 300~ms, the 2D-MOT light is turned off and the atoms of the 3D-MOT are further cooled by D$_{1}$ gray molasses (GM). The GM utilizes two D$_1$ beams (fulfilling a $\Lambda$ Raman condition) that are blue-detuned from the $\ket{5S_{1/2}, F=2}$ to $\ket{5P_{1/2}, F'=2}$ and the $\ket{5S_{1/2}, F=1}$ to $\ket{5P_{1/2}, F'=2}$ transitions, respectively. The GM beams co-propagate with 3D-MOT beam paths. All $\rm{D}_{1}$ and $\rm{D}_{2}$ cycling beams originate from Toptica TA Pro lasers frequency-locked to  $^{87}$Rb Doppler-free modulation transfer spectroscopy, and the $\rm{D}_{1}$ repump beams are from a Vescent D2 DBR laser offset locked to the $\rm{D}_{1}$ Toptica TA Pro by the $^{87}$Rb ground-state hyperfine splitting. 

During the first step of GM cooling, atoms are loaded into an underlying optical tweezer array operating at a wavelength of 845~nm (Precilasers narrow linewidth fiber laser with sum-frequency generation), formed by diffraction of a high-power beam from a two-axis acousto-optic deflector (AOD), driven by RF tones from a Spectrum Instrumentation AWG card (M4i.6622-x8) and amplified, and focused by a high-numerical-aperture (high-NA) microscope objective (Special Optics). 

\begin{figure*}[!b]
\includegraphics[width=0.9\textwidth]{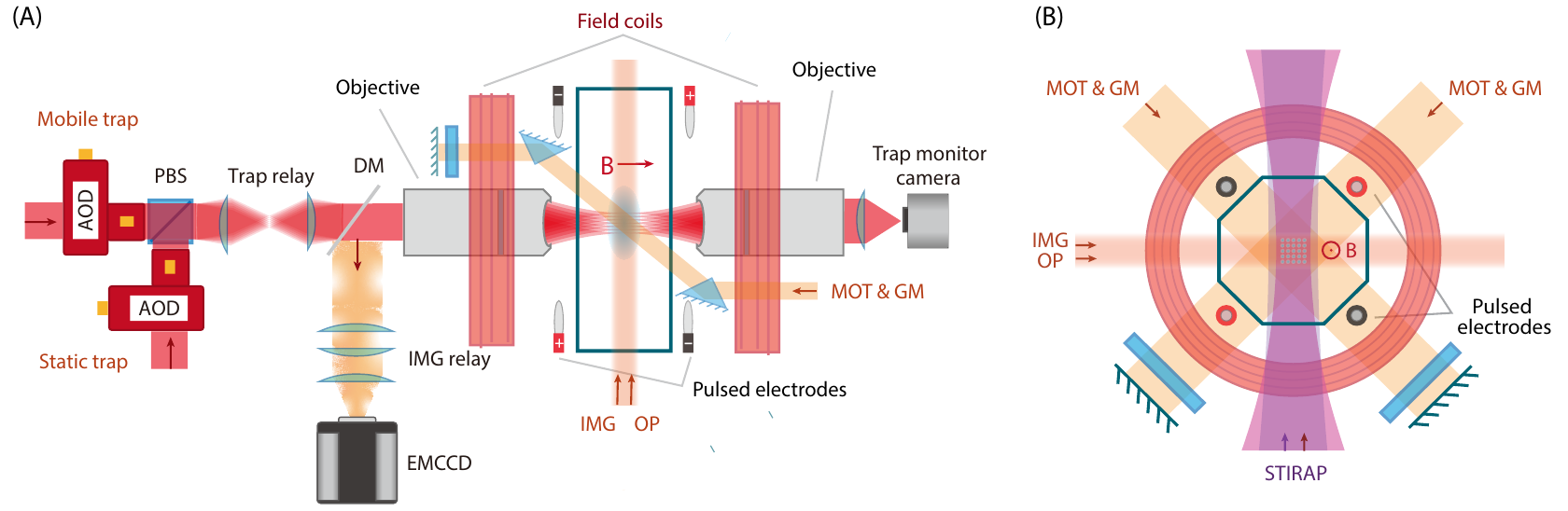}
\caption{\textbf{Schematic of experiment setup for atom trapping, state preparation, and fluorescence imaging.} 
        \textbf{(A)}~Top and \textbf{(B)}~side views. D$_{2}$ $780$ nm Magneto-optical trap (MOT), D$_{1}$ $795$ nm repump, and D$_{1}$ $795$ nm gray molasses (GM) beams co-propagate: two beams cross in the vertical plane and a third is steered around the objectives by reflective prisms. Individual tweezers are formed from the $852$ nm trap beam by a two-axis acousto-optic deflector (AOD) and relayed to an input objective with lenses. The objective focuses the tweezer light into the cell center, where global D$_{2}$ fluorescence imaging (IMG) light, D$_{1}$ optical pumping (OP) light, and stimulated Raman adiabatic passage (STIRAP) beams ($1013$ nm and $420$ nm) overlap with the tweezer array. A bias magnetic field of $B=75$~G, oriented orthogonal to the plane of the tweezer array, sets the quantization axis for STIRAP, Rydberg dynamics, and optical de-excitation. Tweezer light is collected with a secondary objective and relayed to a trap monitor camera. Eight pulsed electrodes are fixed outside the cell. Atom fluorescence is captured by the input objective and filtered using a dichroic mirror (DM). Lenses and $780$ nm line filters magnify, relay, and filter the fluorescence to an EMCCD camera.}
\label{FIG:figS1}
\end{figure*}

The $845$~nm static optical tweezer array consists of $20 \times 12$ tweezers arranged into a square lattice pattern, with $10.8$ $\rm{ \mu m }$ separation between tweezers corresponding to $2$ MHz frequency difference for tones driving the AOD. Each static tweezer has a 1.2 $\rm{ \mu m }$ waist and trap depth of 1 mK. As detailed in a later section, we overlap a $852$~nm mobile tweezer array (Toptica TA Pro) of $10$ traps with $10$ $\rm{\mu K}$ depth (per tweezer) for use in atom rearrangement.

\subsection{Atom imaging}

Trapped atoms are imaged via near-resonant fluorescence imaging on the D$_{2}$ cycling transition, illuminated by a single ``scattering beam'' (labeled IMG in Fig.~\ref{FIG:figS1}). In-trap GM cooling is applied during the imaging process to counteract heating and prevent atom losses. We collect scattered D$_2$ light in our imaging system (filtering our D$_1$ light through the use of $780$~nm line filters) through the same objective as used for tweezer projection. The total imaging systems, including the objective and several relay and magnifying lenses, results in a total magnification of $\times 14$ onto our Andor electron multiplying charge-coupled device (EMCCD) camera. 

Intensity peaks are located during image processing to determine presence or absence of an atom. First, peak locations are determined using peak-finding algorithms available in scikit-image (skimage). Then, $3 \times 3$ pixel blocks are centered on each atom's location to locally integrate fluorescence counts. With sufficient count separation between single-atom fluorescence and the background (as in Fig.~\ref{FIG:figS3}) for a fixed imaging duration, we set a detection threshold to binarize presence or absence of an atom. Loading probabilities exceeding $0.6$ are achievable long-term (as high as 0.85 for short periods); our platform utilizes enhanced loading expected for D$_{1}$ $\Lambda$-GM loading schemes~\cite{brown_gray-molasses_2019,Brow-GM}.

\subsection{Tweezer array uniformization}

The fluorescence-per-atom in trap is also used as part of an initial feedback on the amplitudes for frequency tones driving the trap AOD. A series of deflector tones oriented perpendicularly diffract in the $X$ and $Y$ directions to realize a number of rows $N_{r}$ and number of columns $N_{c}$ for rectangular arrays. In general, the waveforms $w_{X}$ and $w_{Y}$ sent to the AODS have summed-sinusoidal forms:

\begin{equation}\label{eqn:aodwaveform}
 w_X(t)=\sum_{c=1}^{N_c}a^X_c\sin(2\pi f^X_c t+\phi^X_c),\qquad
 w_Y(t)=\sum_{r=1}^{N_r}a^Y_r\sin(2\pi f^Y_r t+\phi^Y_r) .
\end{equation}

\begin{figure}
	\includegraphics[width=0.8\textwidth]{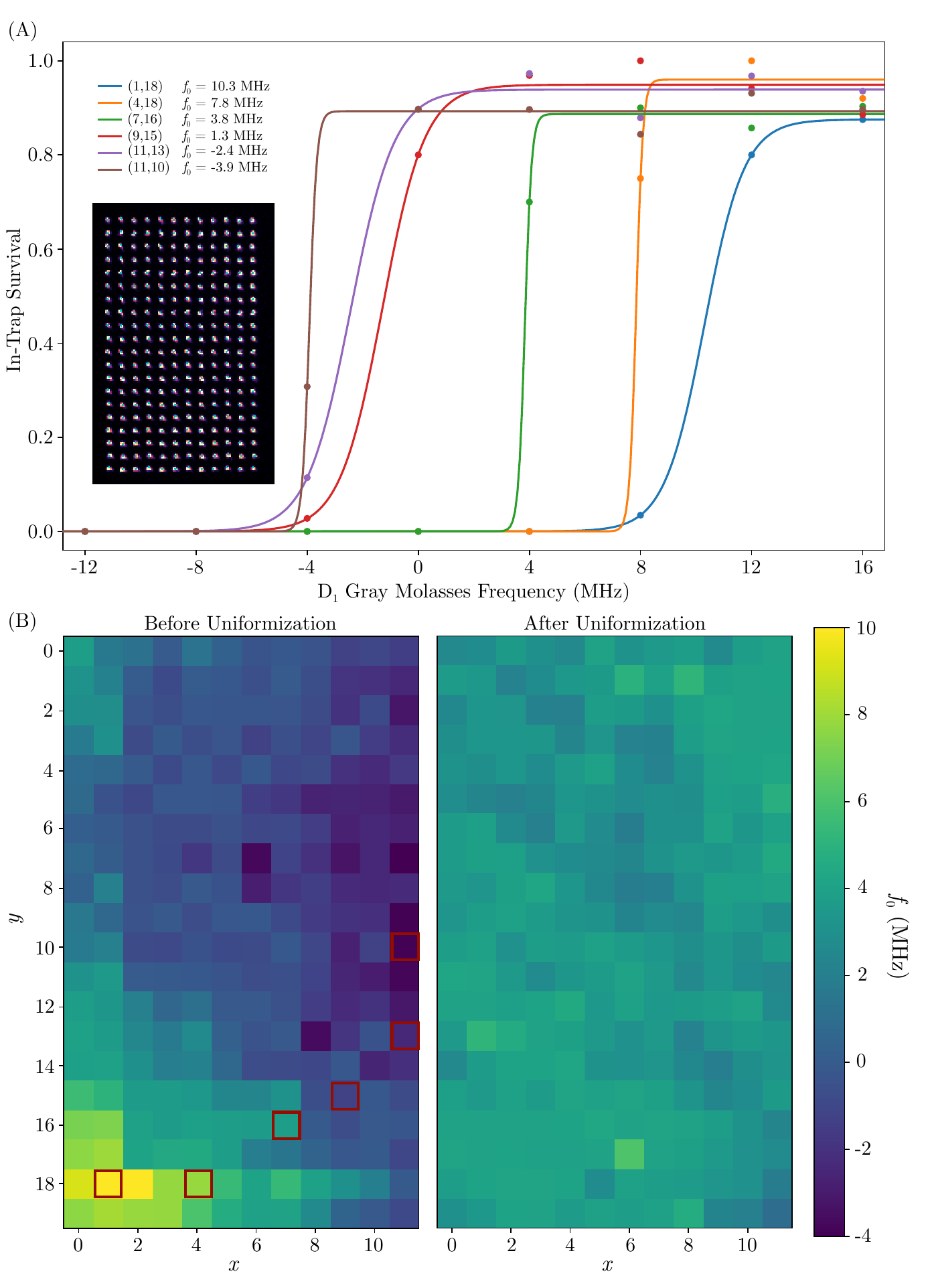}
\caption{\textbf{Tweezer array trap uniformization via $\rm{D}_{1}$ cooling frequency scan.} 
        \textbf{(A)}~The conditional in-trap survival for a selection of sites in the $20 \times 12$ array as a function of the frequency detuning of the $\Lambda$-GM cooling light. Sigmoid fits are used to extract survival turnover frequency $f_{0}$ for each individual trap. The inset depicts averaged fluorescence for atoms in the array.
        \textbf{(B)}~Heatmap plot of the turnover frequencies extracted for each individual atom before and after uniformization iterations. The red boxes in the ``before uniformization'' plot indicate which sites were selected in (A). The $\rm{D}_{1}$ turnover frequency becomes approximately the same for each atom after uniformization, indicating sufficiently uniform trap depth across the array.}
\label{FIG:figS2}
\end{figure}

Coarse uniformization steps are carried out by determining the fluorescence of each individual atom during a fixed illumination time. Atoms are imaged twice, and from the first fluorescence image it is determined whether a site in the atom array is occupied. Conditional on occupancy, mean $3 \times 3$ ROI-integrated fluorescence $F_{rc}$ totals the counts for an atom at row $r$ and column $c$. The array average of $F_{rc}$ is $\bar{F}$, and from this we can define an error $e_{rc}^{(F)}$ for an individual site as well as summed errors for $e_{r}^{(F)}$ for a row and $e_{c}^{(F)}$ for a column,
\begin{equation}
 e^{(F)}_{rc}=\frac{F_{rc}-\bar F}{\bar F},\qquad
 e^{(F)}_r=\frac{1}{N_c}\sum_c e^{(F)}_{rc},\qquad
 e^{(F)}_c=\frac{1}{N_r}\sum_r e^{(F)}_{rc} .
 \label{eq:errorfluorescence}
\end{equation}
The column $e_{c}^{(F)}$ and row $e_{r}^{(F)}$ errors are then used in feedback adjustments for the RF amplitudes $a_{c}^{X}$ and $a_{r}^{Y}$.

After coarse uniformization, a slightly more sophisticated feedback process is implemented to ensure traps are uniform for the atoms. Due to systematic differences in photon collection for each atom through our imaging system, we further implement an imaging-agnostic uniformization scheme. First, atoms are loaded stochastically into the array and imaged to identify the site occupancies. Following this first image, the entirety of the array is illuminated with a pulse of the $\rm{D}_{1}$ light that, depending on frequency, may fulfill a $\Lambda$-GM cooling condition (preserving atom-in-trap survival) or heat the atoms from their trap (destroying survival)~\cite{brown_gray-molasses_2019,JacksonPRR}. A second image then confirms the conditional survival of each atom in the array. The cooling or heating conditions realize a sharp step feature in each atom's survival as the $\rm{D}_{1}$ frequency detuning is scanned, as in Fig.~\pref{FIG:figS2}{A}. Because the $\rm{D}_{1}$ frequency coinciding with an individual atom's ``cliff'' in survival is directly dependent on the tweezer light shift of that atom (specifically on the differential shift between ground and excited states), each atom's conditional survival turnover frequency $f_{0}$ (extracted with a sigmoid fit) is used as a proxy of its tweezer trap depth. We use the $\rm{D}_{1}$ turnover frequency for each atom as feedback for the RF to uniformize trap depth across the array.

The $\rm{D}_{1}$ frequency for $\Lambda$-GM cooling is tuned via sample-and-hold control voltage $V$, and the turnover $V_{0,rc}$ for an individual trap serves as proxy for relative trap depth. Defining $\bar{V}_{0}$ as the array-averaged turnover voltage, we instead use the following error definitions in fine uniformization iterations:
\begin{equation}
 e^{(V)}_{rc}=\frac{V_{0,rc}-\bar V_0}{\bar V_0},\quad
 e^{(V)}_r=\frac1{N_c}\sum_c e^{(V)}_{rc},\quad
 e^{(V)}_c=\frac1{N_r}\sum_r e^{(V)}_{rc}.
 \label{eq:errord1cooling}
\end{equation}
Following an iteration, the process of image collection and amplitude adjustment is repeated until all turnover frequencies fall within a converged range, i.e. trap depths become sufficiently uniform across the array.

\subsection{Atom rearrangement}

Atoms are stochastically loaded into static optical tweezers with a typical loading probability of $0.6$ (higher probabilities, up to $0.85$, are achievable for short periods of time). To achieve dense arrays with near-unit occupation, we overlap a mobile optical tweezer array with the static array for atom rearrangement. The mobile tweezers serve to relocate atoms to sites in a smaller, targeted pattern with the following procedure, adapted from Tian et al.~\cite{tian_parallel_2023}. One fluorescence image is taken before sorting and analyzed to generate site occupations of the loaded atom arrangement. Two main steps comprise the rearrangement: first, atoms are moved row-by-row to ensure every column has sufficient atoms to reach the targeted number, then individual column-by-column sorting moves atoms into the desired pattern. All mobile tweezer movements are directed to move atoms between rows and columns of the static tweezer array following a minimum-jerk trajectory, and for each movement step, movements are calculated to minimize the total movement for all atoms. The intensities of the mobile tweezers are ramped linearly over 20 $\rm{ \mu s }$ to trap atoms at their initial static tweezer sites and release atoms at their destination tweezer sites. 

\begin{figure}[!b]
	\includegraphics[width=0.95\textwidth]{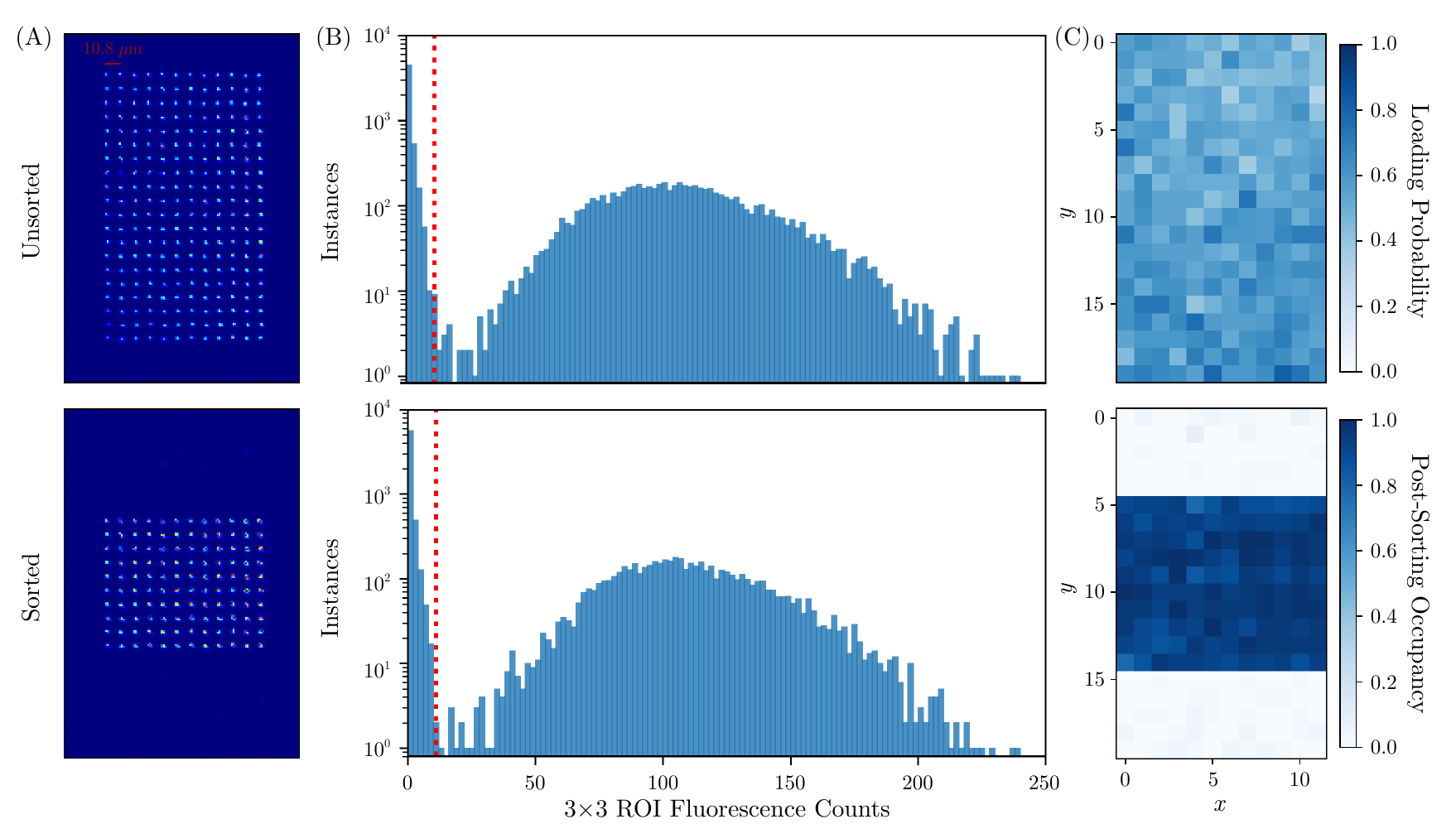}
\caption{\textbf{Atom sorting from initial to final array configuration.} 
        \textbf{(A)}~Averaged fluorescence images showing the entire $20 \times 12$ background atom array formed by the static tweezers (unsorted) and the target $10 \times 12$ array used for some of the main text data. 
        \textbf{(B)}~Histograms of counts per trap per shot with logarithmically scaled frequency axis for occurrences. The red dashed line serves as a detection threshold to distinguish presence or absence of an atom in trap.
        \textbf{(C)}~The loading probability for each site in the static array and occupancy of target sites following sorting, measured in check runs in which the second image is taken directly after sorting, with no science step.}
\label{FIG:figS3}
\end{figure}

Up to 10 atoms may be moved simultaneously. A single atom's move consists of a sequence of three steps: first, the atom is moved transverse to the relocation direction to a position midway between sites in the static array. Then, the atom moves the large distance to the target row/column of its final position. Finally, the atom is moved into the destination static tweezer. Each step follows a frequency trajectory that minimizes the time-integrated squared jerk:

\begin{equation}
 f(t) = f_{0} + \left( f_{T} - f_{0} \right) \cdot \left[ 10 \tau^{3} - 15 \tau^{4} + 30 \tau^{5} \right]
 \label{eq:minimumjerk}
\end{equation}

\noindent for initial frequency $f_{0}$ at $t=0$ and final frequency $f_{T}$ at $t=T$ and normalized time $\tau = t/T$. The waveforms are calculated to enforce mobile tweezer phase continuity. At a given time, the phase is given by

\begin{equation}
 \phi(t) = \phi_{0} + 2 \pi \left[ f_{0} t + \left( f_{T} - f_{0} \right) T \left( 2.5 \tau^{4} - 3 \tau^{5} + \tau^{6} \right) \right] \ .
 \label{eq:minimumjerkphase}
\end{equation}
We calculate the final phase after a given movement step to reference the initial phase in the next step. Sites where atoms are not desired in the final pattern have atoms removed and dropped by mobile tweezers outside of the static array. This removal is slightly imperfect due to inadvertent atom loading into empty static tweezers during cooling.

\subsection{Optical pumping and STIRAP excitation to Rydberg states}

After atom loading and an initial image (followed by sorting for some of the data), the atoms are again cooled by D$_1$ $\Lambda$-GM. The depth of the optical tweezer traps is then adiabatically lowered to $20\%$ of loading trap depth for optical pumping (OP). Near-resonant circularly polarized OP light on the $\ket{5S_{1/2}, F=2}$ to $\ket{5P_{1/2}, F'=2}$ D$_{1}$ transition and repump light on the $\ket{5S_{1/2}, F=1}$ to $\ket{5P_{1/2}, F'=2}$ D$_{1}$ transition illuminate the atoms, with the OP light co-propagating along the ``scattering light'' beam direction. A bias magnetic field of 10~G parallel to the plane of atoms is applied such that the OP light has $\sigma ^{+}$ polarization after passing through a Glan-Thompson polarizer and quarter-wave plate. Atoms are optically pumped to the $\ket{5S_{1/2}, F=2, m_{F'}=+2}$ ground state magnetic sublevel.

After OP, the magnetic field for OP is adiabatically lowered as a 75~G bias magnetic field is adiabatically ramped up perpendicular to the plane of tweezers. Excitation to the Rydberg states is implemented by a pair of co-propagating $420$~nm and $1013$~nm lasers that travel vertically, perpendicular to the main bias field, as shown in Fig.~\pref{FIG:figS1}{B}. The $420$~nm light originates from a Toptica TA-SHG Pro, and the $1013$~nm light consists of a Toptica DL Pro seed laser feeding an Azurlight Fiber Amplifier. Both the TA-SHG Pro and DL Pro are locked via the Pound-Drever-Hall (PDH) method to a common high-finesse optical cavity (Stable Laser Systems), using fiber-based electro-optic modulators for ease of laser frequency tuning. An overlapping two-pulse sequence of $1013$ nm then $420$ nm Blackman pulses with $\pi$ polarization is used to excite atoms via stimulated Raman adiabatic passage (STIRAP) from $\ket{5S_{1/2}, F=2, m_{F}=+2}$ ground state to $\ket{62S_{1/2}, m_{J}=+1/2}$ Rydberg state through the intermediate state $\ket{6P_{3/2}, F=2, m_{F}=+2}$ with intermediate state detuning of $+2$~MHz with state transfer fidelity 0.9. For some of the later measurements in Fig.~\ref{FIG:fig4}, the intermediate state for STIRAP was instead $\ket{6P_{3/2}, F=3, m_{F}=+3}$, addressed by $\sigma^{+}$ (420~nm) and $\sigma^{-}$ (1013~nm) components of light linearly polarized perpendicular to the bias field, with each transition selected by its Zeeman shift.

\begin{figure}[b]
	\includegraphics[width=0.85\textwidth]{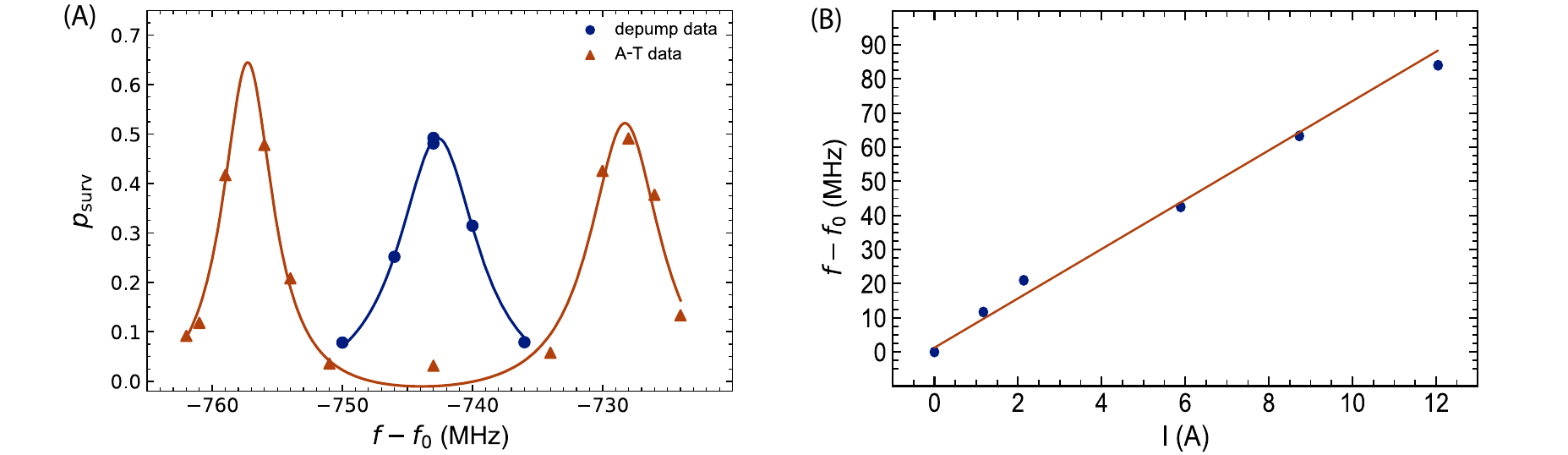}
\caption{\textbf{Frequency and field calibrations via depump spectroscopy of the $\ket{5 S _{1/2}, F=2, m_{F}=+2}$ state.}
    \textbf{(A)}~Resonant frequency determination for the 420~nm and 1013~nm STIRAP beams. Atoms optically pumped to $\ket{5 S _{1/2}, F=2, m_{F}=+2}$ are depumped via 420~nm excitation to $\ket{6P_{3/2}, F'=2, m_{F'}=+2}$; a resonant 1013~nm drive between $\ket{6P_{3/2}, F=2, m_{F}=+2}$ and $\ket{62 S _{1/2}, m_{J}=+1/2}$ splits the depump peak into an Autler-Townes doublet. 
    \textbf{(B)}~Shift of the 420~nm depump resonance through $\ket{6P_{3/2}, F'=3, m_{F'}=+3}$ versus current $I$ through the Helmholtz bias coils. The linear-fit slope gives the magnetic field $B$ from the Land\'e g-factors of the $5S_{1/2}$ and $6P_{3/2}$ states.}
\label{FIG:figS4}
\end{figure}

The resonant 420 nm and 1013 nm STIRAP beam frequencies are determined using a depump and Autler-Townes splitting scheme, respectively.
To first determine the resonant 420 nm frequency for the 5S$_{1/2}$ to 6P$_{3/2}$ transition, the atoms are optically pumped to the 5S$_{1/2}$ $\ket{F=2 , m_{F}=+2}$ state. The magnetic field along $\hat{z}$ is then ramped up to 75~G, and a 5~ms-long pulse of 420~nm light illuminates the atoms. During the 420~nm pulse, no repump light is applied to the atoms, such that atoms can be depumped to the $F=1$ ground state manifold. An $F=2$ selective resonant ``heating pulse'' is then used to verify that atoms are depumped into the $F=1$ state by the 420 nm light. By scanning the 420 nm beam frequency, the lower spectrum in Fig.~\ref{FIG:figS4} is collected, with the single peak corresponding to the resonant 420 nm frequency for the 5S$_{1/2}$ $\ket{F=2, m_{F}=+2}$ to 6P$_{3/2}$ $\ket{F'=2 , m_{F'}=+2}$ transition. We also verify the resonant frequency of the 1013~nm beam by simultaneously illuminating the atoms with 1013~nm and 420~nm light. By scanning the 420~nm laser frequency, a symmetric Autler-Townes doublet in the depump spectrum appears when the 1013~nm laser is on resonance, with a splitting set by the Rabi rate of the 1013~nm beam.

The $420$~nm depump light is also used to roughly calibrate the bias magnetic field. We illuminate $\sigma^{+}$ light resonant with the  $5S_{1/2}$ $\ket{F=2 , m_{F}=+2}$ to $6P_{3/2}$ $\ket{F'=3 , m_{F'}=+3}$ transition onto the optically pumped atoms to realize a magnetically sensitive depump scheme. By varying the amplitude of the main bias field coils' current during a depump step and scanning the $420$~nm frequency to recover the resonance, we determine the transition's shifted frequency and record the shift's dependence against current; see Fig.~\ref{FIG:figS4}. From Land\'e g-factors for the $5S_{1/2}$ and $6P_{3/2}$ states referenced in Alkali Rydberg Calculator (ARC)~\cite{Sibalic2017ARC,Robertson2021ARC3}, we extract $5.1$~G/A for the magnetic field versus coil current. Fields exceeding 200~G can be reached, providing large energy separations between Rydberg state magnetic sublevels. 

\subsection{Stray electric field cancellation}

To mitigate the effect of possible stray electric fields, we integrate eight external electrodes surrounding the cell with independent voltage control (referenced to a common ground).
The electrode potentials are individually set and  pulsed on in a square-pulse fashion for a brief 2~ms-long duration encompassing the STIRAP and science portions of our experimental sequence. Pulsing the electrodes for this brief a duration during each (approximately) second-long experimental cycle avoids a slow screening of the applied voltage, which we find does occur over several hours if the potentials are left on continuously.
Scanning the differential voltages applied to leads along the cardinal directions $\hat{x}$, $\hat{y}$, and $\hat{z}$ allows us to identify the stable extrema of the transition frequency shifts, seen in Fig.~\ref{FIG:figS5}. These extrema points directly determine the voltage values that we set for the ``canceling'' electrodes (zero potential along $\hat{x}$ and $\hat{y}$, and a differential voltage of roughly 24~V along $\hat{z}$).
Once optimized, we find that the applied potential values that cancel the stray fields remain optimal (shifting by less than 1~V) for over a year. We note that the quadratic dependence of the transition frequencies with a field applied parallel to $B_z$ agrees with theoretical predictions, but we do not have an understanding of the cusp-like dependence to fields along $\hat{x}$ and $\hat{y}$ that are perpendicular to $B_z$. However, as seen below, the resulting microwave spectra agree well with zero-electric-field theory predictions.

\begin{figure}[t]
\includegraphics[width=0.71\textwidth]{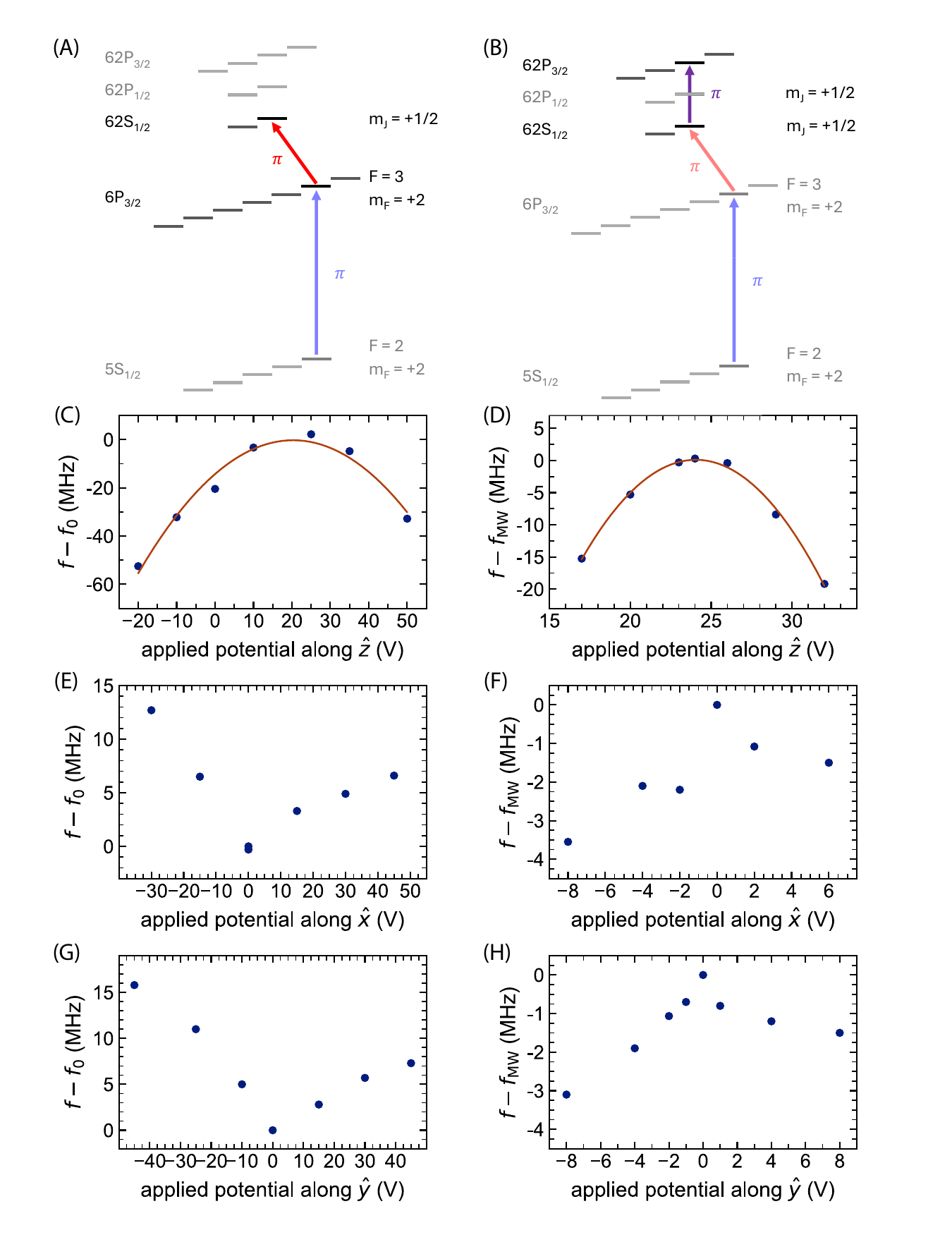}
    \vspace{-0.4cm}
\caption{\textbf{Transition resonance frequency shift via external pulsed electrode implementation.} 
         \textbf{(A)}~Depiction of the relevant near-infrared transition between the $\ket{6P_{3/2}}$ and $\ket{62S_{1/2}}$ states, used to measure state transition frequency variations with voltages applied to the pulsed electrodes. 
         \textbf{(B)}~Depiction of the relevant microwave transition ($\sim$ 15 GHz) for the $\ket{62S_{1/2}}$ and $\ket{62P_{3/2}}$ states, used to measure similar transition frequency variations with externally applied potentials. 
         \textbf{(C)}, \textbf{(E)}, and \textbf{(G)}~show the shift from two-photon resonance frequency $f_{0}$ of the STIRAP excitation from optically pumped ground state $\ket{5S_{1/2}, F=2, m_{F}=+2}$ to Rydberg state $\ket{62S_{1/2}, m_{J}=+1/2}$ for electrode potential difference applied along the primary laboratory frame axes $\hat{z}$, $\hat{x}$, and $\hat{y}$, respectively. 
         \textbf{(D)}, \textbf{(F)}, and \textbf{(H)}~show the shift from resonant microwave frequency $f_{\rm MW}$ between Rydberg states $\ket{62S_{1/2}, m_{J}=+1/2}$ and  $\ket{62P_{3/2}, m_{J}=+1/2}$ for the same external, pulsed potentials.}
\label{FIG:figS5}
\end{figure}

\subsection{Microwave system and Rydberg-to-Rydberg transitions}

Microwaves (MWs) drive atomic transitions between the Rydberg states included in our hybrid real-synthetic system. An IQ mixer (Marki MMIQ-0626L) mixes low frequencies (approximately DC to 4.5~GHz) from two channels of an arbitrary waveform generator (AWG, Tabor Electronics P9484M) with a higher frequency (typically 15~GHz) local oscillator (LO) signal (Vaunix Lab Brick LMS-183DX). The mixed MW tones are then amplified (Mini-Circuits ZVE-3W-183+) and applied to the Rydberg atoms via an external MW horn. The MW horn orientation permits all of $\pi$, $\sigma^{+}$, and $\sigma^{-}$ transitions, so states are spectroscopically resolved at an applied bias magnetic field $B=75$~G.

The effects of the external pulsed electrodes are readily seen with microwave spectroscopy of transitions in between 62S$_{1/2}$ and 62P$_{3/2}$ Rydberg states, depicted in Fig.~\ref{FIG:figS6}. The transitions in the absence of pulsed electrodes are collectively shifted down in frequency from their expected values at a 75~G magnetic field. By implementing the pulsed external electrodes the microwave transitions can be measured and are determined to align well with zero-electric-field calculations from ARC~\cite{Sibalic2017ARC,Robertson2021ARC3}. The external pulsed electrode system is used in all of the data collection.

\begin{figure}[h]
	\includegraphics[width=0.85\textwidth]{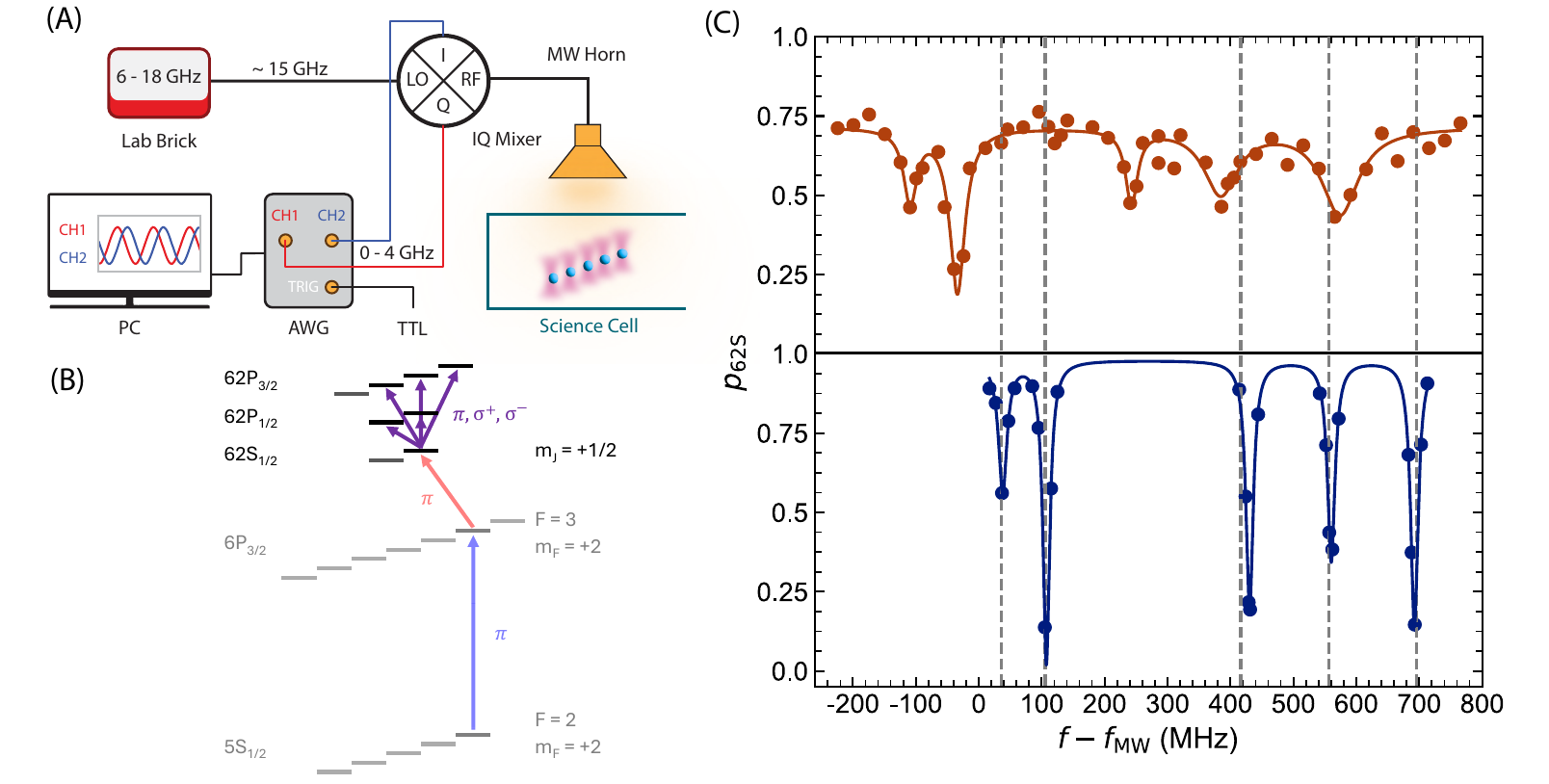}
\caption{\textbf{Microwave system and spectra with and without electric field cancellation.}
    \textbf{(A)}~Schematic representation of the microwave (MW) system. An IQ mixer (Marki MMIQ-0626L) mixes low frequencies (approximately DC to 4.5~GHz) from two channels of an arbitrary waveform generator (AWG, Tabor Electronics P9484M) with a higher frequency (typically 15~GHz) local oscillator (LO) signal (Vaunix Lab Brick LMS-183DX). The mixed MW tones are then amplified (Mini-Circuits ZVE-3W-183+) and applied to the Rydberg atoms via an external MW horn.
    \textbf{(B)}~Depiction of the relevant MW dipole-allowed transitions ($\sim$ 15 GHz) from the state $\ket{62S_{1/2,1/2}}$ to the $\ket{62P_{1/2}}$ and $\ket{62P_{3/2}}$ manifolds.
    \textbf{(C)}~MW transition spectrum measured without (above) and with (below) the implementation of external pulsed electrodes. The vertical, dashed lines correspond to expected MW transition frequencies calculated for $B=75$~G.}
\label{FIG:figS6}
\end{figure}

\subsection{State read-out}

Our state read-out scheme for many early calibrations used a strong $1013$~nm square pulse to de-excite atoms via the short-lived $\ket{6P_{3/2}}$ state. For the experimental data, we implement a reverse STIRAP pulse sequence to de-excite population from $\ket{62S_{1/2}, m_{J}=+1/2}$ to the $\ket{5S_{1/2}}$ state for the in-trap $D_{2}$ imaging described earlier. The optical tweezers are anti-trapping for Rydberg states, so an atom not transferred to the ground state appears dark during in-trap imaging. In order to measure the populations of the other Rydberg states, we use strong ($2J = \Omega \gg V$) microwave $\pi$-pulse sequences to quickly transfer population to the $\ket{62S_{1/2}, m_{J}=+1/2}$ state connected with our read-out reverse-STIRAP pulses. These transfer $\pi$ pulses use a Blackman envelope, for a narrower frequency spectrum, with peak amplitudes appropriately set for equal area to square pulses; the microwave drive during the evolution itself has constant amplitude. In all measurements, a strong 5.9~GHz microwave pulse applied after de-excitation ionizes any residual Rydberg atoms, so that they are detected as dark rather than decaying to the ground state and being recaptured. Repeated experimental runs with different transfer pulses are required to measure populations of all states of interest.

\subsection{Rydberg state Rabi oscillations and dipole-dipole interactions}

With successful excitation to the $\ket{62S_{1/2}, m_{J}=+1/2}$ Rydberg state we use microwave spectroscopy to locate transitions to neighboring Rydberg states $\ket{61P_{3/2}, m_{J}=+1/2}$, $\ket{62P_{3/2}, m_{J}=+1/2}$, $\ket{61S_{1/2}, m_{J}=+1/2}$, and $\ket{63S_{1/2}, m_{J}=+1/2}$. For transitions between pairs nearest in energy, we measure Rabi oscillations, as in Fig.~\ref{FIG:figS7}, to determine the required $\pi$-pulse time to transfer population from one state to another. 

\begin{figure}[!b]
	\includegraphics[width=0.85\textwidth]{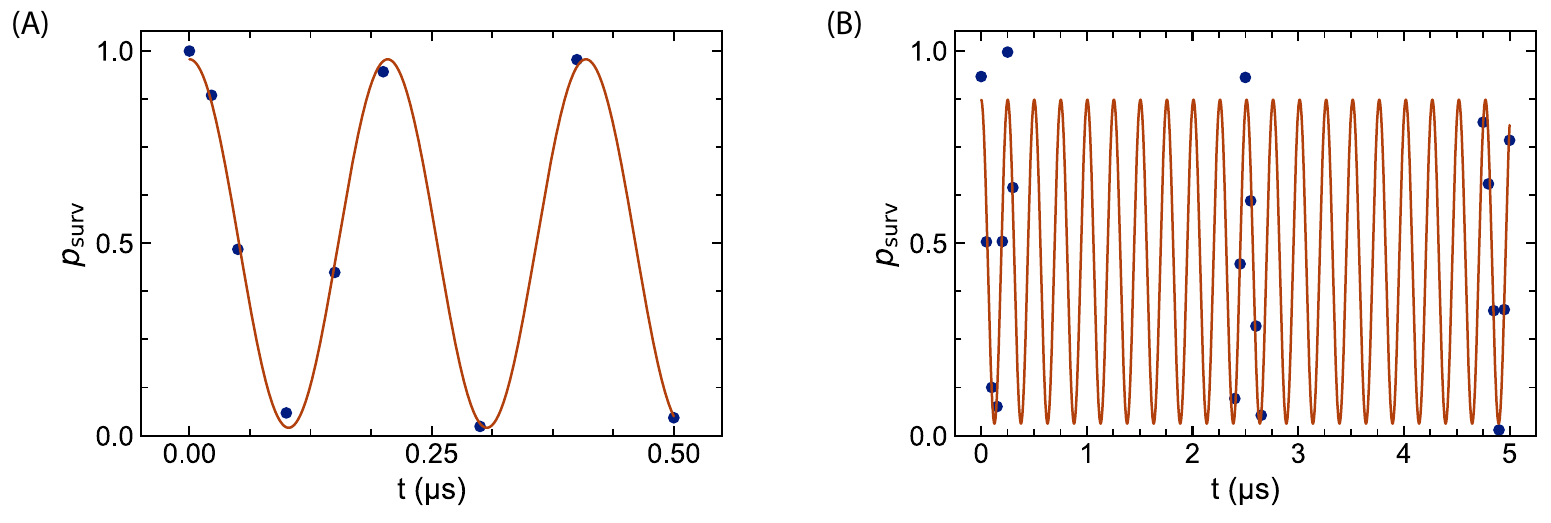}
\caption{\textbf{Microwave Rabi oscillations driven between Rydberg levels.} 
        \textbf{(A)}~Rabi oscillation between $\ket{62S_{1/2}, m_{J}=+1/2}$ and $\ket{62P_{3/2}, m_{J}=+1/2}$ measured over few oscillation periods. The $\pi$-pulse duration is determined by half of the fitted sinusoidal period. 
        \textbf{(B)}~Rabi oscillation between $\ket{62S_{1/2}, m_{J}=+1/2}$ and $\ket{62P_{3/2}, m_{J}=+1/2}$ measured sparsely over many oscillation periods, confirming the microwave coherence over many Rabi cycles. Data points are SPAM-corrected state populations (labeled $P_{\rm surv}$ for the initialized state), averaged over approximately 50--100 shots; no error bars are shown.}
\label{FIG:figS7}
\end{figure}

To calibrate the interaction terms of the Hamiltonian, we measure the resonant dipole-dipole interaction strength between pairs of Rydberg atoms as shown in Fig.~\ref{FIG:figS8}, using coherence oscillation measurements~\cite{Yan2013}. That is, we measure the population oscillation frequency of a Ramsey spin echo pulse sequence. As a function of the common pulse separation, the interaction-free case would exhibit no dynamics, whereas interactions lead to so-called coherence oscillations. We show calibration data for isolated atom pairs with microwaves coupling the Rydberg states $\ket{62S_{1/2}, m_{J}=+1/2}$ and $\ket{62P_{1/2}, m_{J}=+1/2}$. The resulting dynamics shows an oscillation frequency of $V/h=1.89(3)$~MHz, extracted from a damped-sinusoid fit that is used only to determine the frequency. This extracted $V$ is used to calibrate our inter-atomic spacing based on dipole-dipole interaction rates calculated using PairInteraction~\cite{Weber2017PairInteraction}.

The exchange interactions between all adjacent synthetic levels, calculated with PairInteraction for $m_J=+1/2$ states at $B=75$~G and an interatomic axis perpendicular to the field, are listed in Table~\ref{tab:Vm} for both state ladders used. For the $S$--$P_{3/2}$ ladder, the values of $V_0$ quoted in the main text are the averages over the four adjacent level pairs, from which the individual $V^{m,m+1}$ deviate by less than $7\%$. For the $S$--$P_{1/2}$ ladder, $V_0/h = 1.89(3)$~MHz is the directly measured $62S_{1/2}$--$62P_{1/2}$ exchange (Fig.~\ref{FIG:figS8}), which agrees within $2\%$ with the calculated four-pair average of $1.85$~MHz; the individual $V^{m,m+1}$ deviate from this average by less than $9\%$.

\begin{table}[h]
\caption{\label{tab:Vm} Calculated dipolar exchange interactions $V^{m,m+1} = C_3^{m,m+1}/(2r^3)$ between adjacent synthetic levels ($m_J=+1/2$, $B=75$~G, interatomic axis perpendicular to the field). The $S$--$P_{3/2}$ ladder is used at $r=10.8~\mu$m (Figs.~\ref{FIG:fig2} and \ref{FIG:fig3}, arrays), $15~\mu$m (Fig.~\pref{FIG:fig4}{B}, lower, and Fig.~\pref{FIG:fig4}{C to E}; the two-level data use only $3\leftrightarrow4$), and $21.2~\mu$m (Fig.~\pref{FIG:fig4}{B}, upper); the $S$--$P_{1/2}$ ladder is used at $r=8.5~\mu$m (Fig.~\ref{FIG:fig3}, pairs and trimers).}
\begin{ruledtabular}
\begin{tabular}{cccccc}
 & & $C_3/h$ & \multicolumn{3}{c}{$V^{m,m+1}/h$ (MHz)} \\
$m \leftrightarrow m{+}1$ & States & (GHz\,$\mu$m$^3$) & $10.8~\mu$m & $15~\mu$m & $21.2~\mu$m \\
\hline
$1\leftrightarrow2$ & $61S_{1/2} \leftrightarrow 61P_{3/2}$ & 7.20 & 2.86 & 1.07 & 0.378 \\
$2\leftrightarrow3$ & $61P_{3/2} \leftrightarrow 62S_{1/2}$ & 6.81 & 2.70 & 1.01 & 0.358 \\
$3\leftrightarrow4$ & $62S_{1/2} \leftrightarrow 62P_{3/2}$ & 7.75 & 3.08 & 1.15 & 0.407 \\
$4\leftrightarrow5$ & $62P_{3/2} \leftrightarrow 63S_{1/2}$ & 7.33 & 2.91 & 1.09 & 0.385 \\
Mean & & 7.27 & 2.89 & 1.08 & 0.382 \\
\hline
 & & & $8.5~\mu$m & & \\
$1\leftrightarrow2$ & $61S_{1/2} \leftrightarrow 61P_{1/2}$ & 2.36 & 1.92 & & \\
$2\leftrightarrow3$ & $61P_{1/2} \leftrightarrow 62S_{1/2}$ & 2.07 & 1.68 & & \\
$3\leftrightarrow4$ & $62S_{1/2} \leftrightarrow 62P_{1/2}$ & 2.48 & 2.02 & & \\
$4\leftrightarrow5$ & $62P_{1/2} \leftrightarrow 63S_{1/2}$ & 2.17 & 1.77 & & \\
Mean & & 2.27 & 1.85 & & \\
\end{tabular}
\end{ruledtabular}
\end{table}

The coherence oscillation in Fig.~\ref{FIG:figS8} shows decoherence evidenced by decay in the oscillation contrast. The atoms in our tweezers are not cooled to the vibrational ground state of the trap, so after release their thermal motion leads to random variations of the interatomic separation and therefore $V$. To capture the variation in atom position due to finite temperature, we employ a simple classical Monte Carlo simulation to model the coherence oscillation dynamics.

\begin{figure}[!b]
	\includegraphics[width=0.95\textwidth]{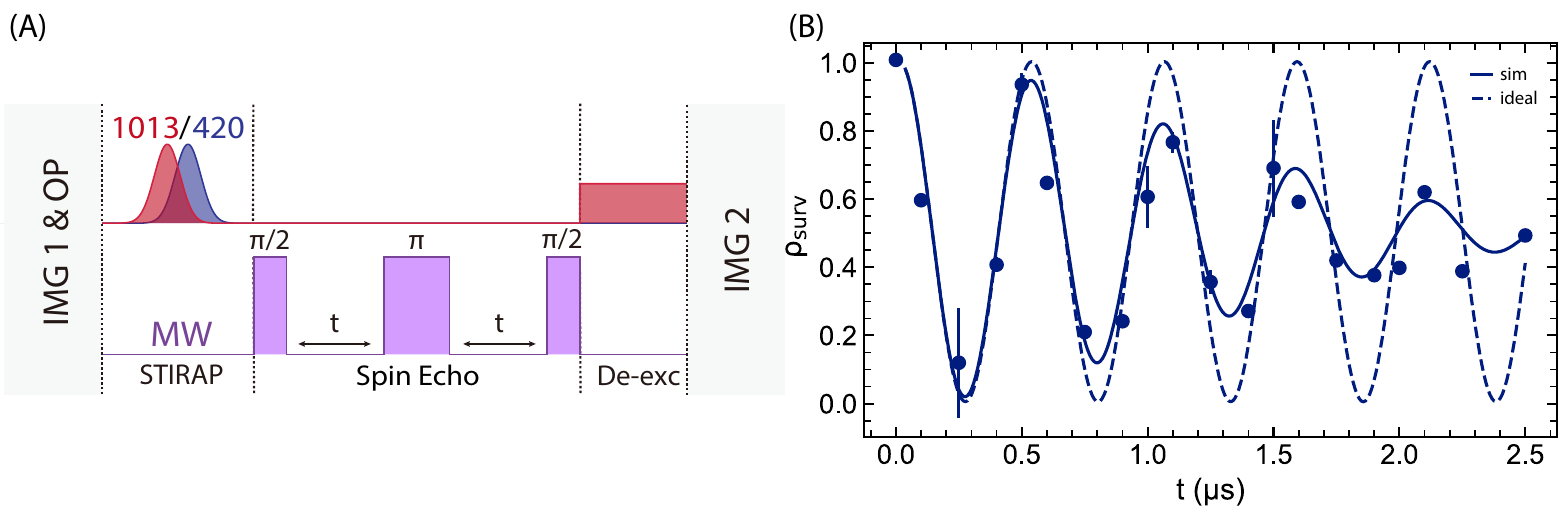}
    \vspace{-0.3cm}
\caption{\textbf{Dipole-dipole interaction measured by interaction-driven coherence oscillations.} 
        \textbf{(A)}~Schematic depiction of Ramsey spin echo measurement sequence. The first image (IMG 1) confirms the presence of two atoms before optical pumping (OP) and STIRAP. The second image (IMG 2) measures the probability that the
        atoms are
        in the $\ket{5S_{1/2}}$ ground state following dynamics and de-excitation of the $62S_{1/2}$ Rydberg state via the $\ket{6P_{3/2}}$ state. 
        \textbf{(B)}~Spin echo oscillation measuring the population exchange between neighboring atoms as a result of the dipole-dipole interaction. The de-excitation light is only resonant with the $\ket{6P_{3/2}}$ to $\ket{62S_{1/2}, m_{J}=+1/2}$ transition, so any population in the $\ket{62P_{1/2}, m_{J}=+1/2}$ appears as loss (lack of survival) in the measurement. 
        The fitted oscillation frequency determines the dipole-dipole interaction $V/h = 1.89(3)$~MHz for this measurement's interatomic spacing of approximately $8.5$~$\rm{\mu}$m. The decoherence of the oscillation signal originates from the thermal motion of the atoms, resulting in random variations of the interatomic spacing during the interaction period. The solid line is the mean of a classical Monte Carlo simulation that samples the positional and velocity fluctuations due to thermal motion ($T = 5~\mu$K, $t_{\rm f} = 5~\mu$s). The dashed line is the same echo without any variation in spacing at the extracted frequency.}
\label{FIG:figS8}
\end{figure}

We incorporate variations in atom release position and atom release velocity. These positions are then used to calculate the interatomic distance $r$ in computing the interaction $V=C_{3}/(2 r^{3})$. As a simplifying approximation, we use a single atom position for a given release time as representative of the atom's position during total time of flight (thus considering the atoms as frozen spins during the dynamics), and we believe this approximation allows us to capture the decoherence from random variations in $V$. 

With knowledge of the trap laser wavelength $\lambda$, the measured trap waist $w_{0}$, and the measured trap depth $U$, we calculate the Rayleigh range $z_{\rm{R}}=\pi w_{0}^{2}/\lambda$ and determine trap radial and axial frequencies:

\begin{equation}
 \omega_{r} = \sqrt{\frac{4 U}{m w_{0}^{2}}}, \qquad
 \omega_{z} = \sqrt{\frac{2 U}{m z_{\rm{R}}^{2}}} \ .
 \label{eq:trapfreq}
\end{equation}

Given these frequencies and the atom's temperature $T$ upon release, we have standard deviations for the normal distributions that describe the atom's initial position and velocity. The radial and axial position standard deviations as well as the velocity component standard deviations are:

\begin{equation}
 \sigma_{r} = \sqrt{\frac{k_{\rm{B}} T}{m w_{r}^{2}}}, \qquad
 \sigma_{z} = \sqrt{\frac{k_{\rm{B}} T}{m w_{z}^{2}}}, \qquad
 \sigma_{v} = \sqrt{\frac{k_{\rm{B}} T}{m}}
 \label{eq:thermalnormaldist}
\end{equation}

The spin echo is simulated for a pair of atoms released from the tweezers, with trap centers separated by $r_{0} = 8.5~\mu$m along $\hat{x}$. For each of $N = 20000$ pairs, the position and velocity of each atom are drawn independently from the normal distributions of Eq.~\eqref{eq:thermalnormaldist} with $T = 5~\mu$K, and the separation after a release time $t_{\rm f} = 5~\mu$s is $\mathbf{r} = r_{0}\hat{x} + \Delta\mathbf{x} + \Delta\mathbf{v}\,t_{\rm f}$, where $\Delta\mathbf{x}$ and $\Delta\mathbf{v}$ are the differences between the two atoms' sampled position and velocity vectors. This separation is held fixed during the simulated echo pulse sequence, so $V = C_{3}(1 - 3\cos^{2}\theta)/(2 r^{3})$, with $\theta$ the angle between $\mathbf{r}$ and the magnetic field and $C_{3}/h = 2.479$~GHz~$\mu$m$^{3}$. The mean interaction is determined to be $V/h = 1.89(3)$~MHz.

For each pair, two atoms starting in $\ket{62S_{1/2}, m_{J}=+1/2}$ are evolved exactly through the echo sequence - a $\pi/2$ pulse, free evolution, a $\pi$ pulse, free evolution and a final $\pi/2$ pulse - with Rabi frequency $2\pi \times 20$~MHz and $V$ present throughout, including during the pulses. The population of $\ket{62S_{1/2}, m_{J}=+1/2}$ is averaged over the pairs for echo times up to $2.5~\mu$s. The ideal curve has no thermal motion and is drawn at $V/h = 1.90$~MHz, so that it oscillates at the same frequency as the Monte Carlo. The experimental populations are rescaled according to Eq.~\eqref{eqn:poprescale} with $P_{\rm floor} = 0.2$ and $P_{\rm ceiling} = 0.8$.

Given the suitable agreement between our spin echo data and a model that incorporates only thermal motion into the variation of pair dynamics, we conclude that atoms' thermal fluctuations dominate the uncertainty in our dipolar interaction strength $V$. We calibrated the AOD tone frequency separation (MHz) to atom position separation ($\mu$m) as $5$~$\mu$m/MHz using spin echo data, and from this calibration we can use the uncertainty in atom position to estimate the uncertainty in interaction $V$ through error propagation. 

We start by assuming that thermal motion is responsible for the uncertainty $\delta_{V}$ in interaction $V$, manifested as an uncertainty $\delta_{r}$ in the atom separation $r$ for a given release temperature $T$. Single-variable error propagation yields:

\begin{equation}
 V = \frac{C_{3}}{2 r^{3}} \implies \frac{\delta_{V}}{V} = 3 \frac{\delta_{r}}{r} \ .
 \label{eq:thermalerrorprop}
\end{equation}

From this relationship we can use the thermal variations $\delta_{r_{1}}$ for position $r_{1}$ and interaction $V_{1}$ with measured uncertainty $\delta_{V_{1}}$ to estimate the uncertainty $\delta_{V_{2}}$ for $V_{2}$ at position $r_{2}$.

The uncertainties $\delta_{V}$ in interaction strength $V$ are also used to calculate the uncertainty in parameter ratio $V_{0}/w$ for data in the main text. From our Rabi oscillation calibrations, we extract $\Omega$ and $\delta_{\Omega}$ from the oscillation fits. Given synthetic hopping $w/h = \Omega/2$, we can then determine $\delta_{w}$ and find:

\begin{equation}
 \frac{\delta_{V_{0}/w}}{V_{0}/w} = \sqrt{\left( \frac{\delta_{V_{0}}}{V_{0}} \right)^{2} + \left( \frac{\delta_{w}}{w} \right)^{2}} \ .
 \label{eq:ratioerrorprop}
\end{equation}
All Hamiltonian parameters and uncertainties are reported in the main text according to either fits extracted from direct measurement or calibrated errors through the above methods.

\section{Data details and analysis}

\subsection{Main text figure data details}

\noindent \textbf{Figure 2. (A)} depicts the array-averaged internal state (synthetic dimension) population dynamics for different real-space array configurations. For all arrangements, $P_{1}$, $P_{2}$, and $P_{3}$ were measured of the states $\{\ket{1},\ket{2},\ket{3},\ket{4},\ket{5}\}\equiv\{\ket{61S_{1/2}},\ket{61P_{3/2}},\ket{62S_{1/2}},\ket{62P_{3/2}},\ket{63S_{1/2}}\}$ (with magnetic sublevel $m_{J}=+1/2$). These states are pairwise connected by resonant microwave drives for hopping $w/h=0.48(1)$~MHz. Due to the symmetry of the Hamiltonian (if we make the approximation that all inter-state transition dipole-dipole interactions have the same strength) and initial excitation $P_{3}$, evolution of $P_{4}$ and $P_{5}$ were inferred. A background static $20 \times 12$ tweezer square lattice pattern with nearest-neighbor separation $10.8$~$\mu$m was common for all measurements. For each spatial arrangement atoms were rearranged with the mobile tweezers into target sites: for single atoms, atoms were relocated to sites with $4 \times 10.8$~$\mu$m spatial separation in a sparse $3\times5$ arrangement; for atom pairs,  two atoms with nearest distance $10.8$~$\mu$m were spatially separated from other pairs by  $4 \times 10.8$~$\mu$m in a pattern of sparse $3\times4$ pair units; for the square lattice, atoms were rearranged into a unit filled $10 \times 12$ square lattice with $10.8$~$\mu$m nearest-neighbor separation. At $10.8$~$\mu$m, the average (averaged over sets of states) dipole-dipole exchange interaction is $V_{0}/h=2.89(4)$~MHz, and the interactions between single and pair units with other far-separated units is $4^{3}=64$ times weaker. The simulated single dynamics in (A) are based on a TDVP calculation that includes the actual 3$\times$5 arrangement of atoms, and incorporates interactions between atoms scaled by distances and assuming $V_{0}/h=2.53$~MHz for a $10.8$~$\mu$m distance. 
The pair dynamics are instead calculated using exact diagonalization (ED) time propagation of an isolated atom pair with $V_{0}/h=2.89$~MHz; the mixing of pair and single-atom dynamics that accounts for failed Rydberg excitation is described in the section on pair population dynamics. The simulated lattice dynamics are calculated using TDVP for a $4 \times 6$ atom arrangement with interaction  $V_{0}/h=2.53$~MHz. To minimize finite-size effects of the smaller system simulated, we measure the population of level $3$ at the middle $2\times2$ array of atoms \cite{Zhiyuan_finite_size}. For both TDVP simulations we report suitable convergence for TDVP bond dimension $\chi=128$. We note that both the ``single array'' and lattice TDVP calculations were performed with $V_{0}/h=2.53$~MHz, before properly accounting for magnetic field-induced mixing of $P_{3/2}$ and $P_{1/2}$ states and use of the directly calibrated $V_0$ value, which yielded the value $V_{0}/h=2.89$~MHz. Because the interactions had a minimal impact on the dynamics of the singles array and the exact value of the interactions did not influence the ``frozen'' behavior of the array, the simulations were not repeated for the updated values.

\noindent \textbf{(B)} reports the array-averaged populations in (A) of state $\ket{3}$: solid lines are the same $\ket{3}$ simulations from (A) and the dashed line is an ideal pair simulation for an isolated pair with $V_{0}/h=2.89$~MHz.

\noindent \textbf{(C)} re-plots the population data for singles and pairs, rescaling the time axis for pairs by their effective hopping rate. 

\noindent \textbf{(D)} reports the connected correlator $C^{33}$ calculated for the same pairs in (A)-(C), with the experimental error determined by bootstrap. The dashed line is $C^{33}$ for an ideal pair (no thermal motion and no errors). The solid line is the mean of a Monte Carlo resampling (described in a later section), for $T = 10~\mu$K, $t_{\rm f} = 7~\mu$s, STIRAP excitation failure $\epsilon = 0.10$, de-excitation success $p_{\rm de} = 0.90$ and survival $p_{\rm surv} = 0.96$.

\bigskip

\noindent \textbf{Figure 3. (A)} shows the single-atom data reproduced from Figure 2(B) to illustrate $t_{0}=h/(3 \sqrt{3}w)$. 

\noindent \textbf{(B)} shows $P_{3}$ measured at time $t_{0}$ for varying $V_{0}/w$ to probe the transition from free to immobilized dynamics. The experimental data for pairs and triples instead used internal states $\{\ket{1},\ket{2},\ket{3},\ket{4},\ket{5}\}\equiv\{\ket{61S_{1/2}},\ket{61P_{1/2}},\ket{62S_{1/2}},\ket{62P_{1/2}},\ket{63S_{1/2}}\}$ (with magnetic sublevel $m_{J}=+1/2$), with intra-unit atom distances fixed to $8.5$~$\mu$m such that $V_{0}/h=1.89(3)$~MHz. A $2 \times 3$ arrangement of pair units and $2 \times 2$ arrangement of triple units was configured such that units were separated by distances of $86$~$\mu$m. The pair and triple data was post-selected from initial loading confirmation images. For the square lattice data, we sorted the $10 \times 12$ unit filled lattice from the background $20 \times 12$ array used for the data in Figure 2. For the lattice, the states connected were $\{\ket{1},\ket{2},\ket{3},\ket{4},\ket{5}\}\equiv\{\ket{61S_{1/2}},\ket{61P_{3/2}},\ket{62S_{1/2}},\ket{62P_{3/2}},\ket{63S_{1/2}}\}$ (with magnetic sublevel $m_{J}=+1/2$), so atom nearest-neighbor separation of $10.8$~$\mu$m realized interaction $V_{0}/h=2.89(4)$~MHz. All data in (B) was taken for fixed atom positions, and $V_{0}/w$ was tuned by varying $w$ by controlling the microwave transition Rabi rate $\Omega=2 w/h$ and evolving to the appropriately scaled $t_{0}$. The simulations for pairs and triples are ED-calculated for ideal arrangements evolved to $t_{0}$. The lattice simulation solid line is a $5 \times 7$ array TDVP calculation with full $1/r^{3}$ distance-dependent interactions between all atoms in the square lattice, and the dashed line is a $5 \times 7$ array TDVP calculation with only nearest-neighbor interactions between adjacent sites. For both TDVP simulations we report suitable convergence for TDVP bond dimension $\chi=128$. To minimize finite-size effects, we calculate $P_{3}$ from the central atom of the $5\times 7$ array \cite{Zhiyuan_finite_size}.

\noindent \textbf{(C)} rescales the horizontal axis in (B) to $E_{\rm{int}}/E_{\rm{kin}}=(zV_{0})/(2 \sqrt{3} w)$ to show alignment of large-interaction behavior.

\noindent \textbf{(D)} rescales the horizontal axis in (B) to $\sqrt{z}V_{0}/w$ to show alignment of small-interaction behavior.

\noindent \textbf{(E)} shows the two-body connected correlator $C^{33}$ for pairs and triples and the three-body correlator $C^{333}$ for triples, with the experimental errors determined by bootstrap. The dashed lines are the ideal pair and trimer calculations (no thermal motion and no errors). The solid lines are means of Monte Carlo resampling: for both $t_{\rm f} = 5~\mu$s, $\epsilon = 0.05$, and  $p_{\rm de} = 1-\epsilon$; for pairs $T = 20~\mu$K; and for triples $T = 10~\mu$K and loss $q = 0.08$ before the evolution. 

\noindent \textbf{(F)} gives the distance-summed connected correlators $\Sigma C^{33}/N$, over all pairs with $r \le 7d$, and the variances $\mathrm{var}/N$ of bright $\ket{3}$ detections for the $N = 120$ atoms, determined experimentally with bootstrap methods after removal of failed runs (see ``Failed runs''), and calculated numerically with a $5 \times 7$ array TDVP method with full $1/r^{3}$ distance-dependent interactions between all atoms in the square lattice. The TDVP calculation converged sufficiently for bond dimension $\chi=256$. We use $\chi=256$ and $\delta t=0.005$ for the data in the figure. The inset, an example correlation matrix for $V_{0}/w=0.87(1)$, illustrates the spatial distribution of correlators, with the important caveat that no freezing pulses were used between evolution and readout to isolate the target state from interactions. 

\bigskip

\noindent \textbf{Figure 4. (B)} (upper) shows the post-quench $P_{1}$, $P_{2}$, and $P_{3}$ measured at the time of second single-particle revival $t_{2}=2 t_{r} = 2 h / (\sqrt{3} w)$ for internal states $\{\ket{1},\ket{2},\ket{3},\ket{4},\ket{5}\}\equiv \{\ket{61S_{1/2}},\ket{61P_{3/2}}, \ket{62S_{1/2}},\ket{62P_{3/2}},\ket{63S_{1/2}}\}$ (with magnetic sublevel $m_{J}=+1/2$). For these measurements, atoms were sorted into a 63-atom checkerboard pattern of the underlying static tweezer grid, comprising a square lattice with unit spacing along the diagonal with interatomic separation $\sqrt{2}\times15$~$\mu$m~$=$~$21.2$~$\mu$m, yielding average interaction $V_{0}/h=0.382(2)$~MHz. The ratio $V_{0}/w$ is varied by fixing the array spacing and tuning tunneling $w$ and measurement time $t_{2}$. Theory simulations determine a Lindblad equation evolution with dephasing calculated as a function of array connectivity $\bar{z}$ and interaction $V_{0}$ (see later section for Lindblad evolution details). 
(B) (lower) shows the post-quench $P_{3}$ for a wider range of $V_{0}/w$ values, attainable with the $8 \times 9$ square lattice array with interatomic separation $15$~$\mu$m and interaction $V_{0}/h=1.08(1)$~MHz. The extent of the flat region illustrates a wide range of intermediate interaction strength where internal populations thermalize/relax. Similarly, the ratio $V_{0}/w$ is varied by fixing the array spacing and tuning tunneling $w$ and measurement time $t_{2}$. Solid line simulation is from a Lindblad equation evolution with dephasing calculated as a function of array connectivity $\bar{z}$ and interaction $V_{0}$. The dashed line simulation is from a small $4 \times 5$ TDVP calculation with $V_{0}/h=1.08$~MHz. All theory evolutions in (B) capture the population $P_{3}$ qualitatively but have the $P_{3}$ theory vertical axis rescaled by $0.8$ ($P_{1}$ and $P_{2}$ are unchanged). Since we are showing qualitative agreement, the simulations measure the population of level-$3$ at $t_2$ averaging over all sites in the $4\times 5$ array, which cannot quantitatively capture the behavior of the larger experimental arrays. The TDVP calculation converged sufficiently for bond dimension $\chi=128$.

\noindent \textbf{(C)} (upper) depicts the dynamics of average population $P_{3}$ from internal states $\{\ket{1},\ket{2},\ket{3},\ket{4},\ket{5}\}\equiv\{\ket{61S_{1/2}},\ket{61P_{3/2}},\ket{62S_{1/2}},\ket{62P_{3/2}},\ket{63S_{1/2}}\}$. The single atom measurements were taken on a sparse $3 \times 4$ array of $4\times15$~$\mu$m interatomic spacing sorted from an underlying $15$~$\mu$m square lattice grid, for which the interaction is $4^{3}=64$ times weaker than the nearest-neighbor interaction $V_{0}/h=1.08(1)$~MHz at $15$~$\mu$m, with $w/h=1.86(1)$~MHz. The lattice measurements were taken on a sorted $8 \times 9$ square lattice array with nearest-neighbor separation $15$~$\mu$m for nearest-neighbor dipolar interaction $V_{0}/h=1.08(1)$~MHz and $w/h=0.900(5)$~MHz, giving $V_{0}/w=1.20(1)$. The single atom theory line is a simple ED simulation of a single atom's internal state dynamics. The lattice theory line is a $5 \times 7$ TDVP model converged for bond dimension $\chi=512$ that sets interaction to tunneling ratio $V_{0}/w=1.08$.
(C) (lower) shows the dynamics of the array-averaged connected correlator $C^{33}$, totaled across the array to quantity $\Sigma C^{33}/N$, between far-separated atoms in the single arrangement and over all atom separations in the $8 \times 9$ square lattice, calculated from the same data yielding the population measurements in the upper panel. The variance of state $\ket{3}$ bright detections across the entire arrangement is also reported for the $8 \times 9$ array. The summed correlator and variance theory lines are also determined from the same TDVP calculations as in the upper panel. 

\noindent \textbf{(D)} (upper) shows the population $P_{3}$ evolution only coupling the internal state subset $\{\ket{3},\ket{4}\}\equiv\{\ket{62S_{1/2}},\ket{62P_{3/2}}\}$. The single atom data was taken in a sparse $3 \times 5$ single array with $4 \times 10.8$~$\mu$m spacing as in Figure 2(A) with $w/h=0.500(3)$~MHz connecting states $\ket{3}$ and $\ket{4}$. The lattice data is from an $8 \times 9$ square lattice array with nearest-neighbor separation $15$~$\mu$m for $V_{0}/h=1.15(1)$~MHz and $w/h=0.960(6)$~MHz, giving $V_{0}/w=1.20(1)$. The single atom theory is a simple ED simulation of a 2-state Rabi oscillation. The lattice theory line was calculated with an $8 \times 9$ system TDVP with interaction ratio $V_{0}/w=0.98$ converged for the population $P_{3}$ observable for bond dimension $\chi=128$; to be consistent with the condition for sufficient convergence in the lower panel we report the theory line calculated for $\chi=1024$. 
(D) (lower) reports the dynamics of the array-averaged total connected correlator $\Sigma C^{33}/N$ for the singles and lattice and variance of bright $\ket{3}$ detections for the lattice in the upper panel. The theory lines are from the TDVP calculation of the upper panel. 

\noindent \textbf{(E)} (upper) depicts the population $P_{3}$ evolution only coupling the internal state subset $\{\ket{3},\ket{4}\}\equiv\{\ket{62S_{1/2}},\ket{62P_{3/2}}\}$. The single atom data was taken in a sparse $3 \times 4$ array of $4\times15$~$\mu$m interatomic spacing (same as (C)) with $w/h=0.375(2)$~MHz. The array data was taken on a sorted arrangement of two, parallel $1 \times 14$ atom chains with intra-chain separation $15$~$\mu$m for $V_{0}/h=1.15(1)$~MHz and inter-chain separation (at nearest distance) $4\times15$~$\mu$m, for interaction ratio $V_{0}/w=2.88(3)$. The single atom theory is a simple ED simulation of a 2-state Rabi oscillation. The chain theory is a $1 \times 14$ TDVP simulation with interaction ratio $V_{0}/w=1.75$ converged for $\chi=128$. (E) (lower) shows the dynamics of the array-averaged total connected correlator $\Sigma C^{33}/N$ for the singles and 1D array and variance of bright $\ket{3}$ detections for the 1D array in the upper panel, both evaluated per 14-atom chain ($N = 14$), with the two chains of each run treated as independent samples. The theory lines are from the TDVP calculation of the upper panel. In (C) to (E) TDVP calculations, we compute $P_{3}$ and $\text{Var.}/N$ over the entire array and the summed correlators for all pairs with $r\leq7d$.

\subsection{Main text population data}

For the FG-QM data of Fig.~3 in the main text, the atom pairs and atom triples (trimers) were measured using post-selected data. For this pair data, the tweezers were arranged into far-separated sets of two: each such pair of tweezers had some likelihood to load two atoms, and the ``pair data'' relates to such events, as verified by an initial image (followed by re-cooling) prior to optical pumping, STIRAP excitation, microwave-driven Rydberg dynamics, and de-excitation. 

For the triples sets, far-separated $2\times3$ tweezer sub-arrays were used to load atoms into two rows of three. Prior to the ``confirmation image'' used for post-selection, we increased the likelihood of finding exactly three atoms, in a specific triangular arrangement, by using a second set of tweezers to induce selective loss by parametric heating at three of the positions (corresponding to the inverted triangular trimer arrangement). Specifically, at each of the three locations where we did not want atoms to reside, we applied a pair of tweezers (at 852~nm) that were partially overlapping with each other (each offset, to opposite sides, by roughly 0.5~$\mu$m from the central trap position) and with a relative frequency offset of 200~kHz. The interference between these pairs of tweezers led to parametric heating, which we found to remove atoms from those locations (likely by a combination of disrupting loading during $\Lambda$-GM and also by removing atoms after this period). These ``heating tweezer pairs'' were applied in a stroboscopic manner to cover the locations of desired loss.
This somewhat clunky process helped to increase the probability to load three atoms into a triangular arrangement, which was then confirmed (and post-selected upon) by a pre-image, as described above for atom pairs.

The corresponding FG-QM data for the full square array was based on atom sorting, as previously described. Similarly, all data for Fig.~2 and Fig.~4 of the main text were based upon sorting atoms into the desired final arrangements, with a sorting fidelity exceeding 0.97 per target site. For these cases, no ``confirmation'' image was taken after sorting (but before the science) for post-selection.

All Rydberg state population measurements presented in the text have been rescaled to account for infidelity in our readout scheme. All population data measurements are limited above and below by ceiling and floor values due to systematic errors in state readout. We understand the origins of such limits as consistent with our previous work, Refs.~\cite{Chen2024,Chen2025-cage}.
The ``floor'' of the population measurements originates primarily from two issues: atoms that fail to be excited by STIRAP and atoms that decay back to the ground state from Rydberg states that are not intentionally de-excited. Such decay can only occur before the microwave ionization pulse (see ``State read-out''), within a window of 5--7~$\mu$s, and is likely not a dominant contribution. Both of these situations lead to false positive assignments.
The ``ceiling'' of the population measurements originates from imperfect sorting and loss (either before the science or before imaging) as well as the inefficiency of our (reverse-STIRAP) de-excitation procedure.

The ceiling and floor calibration measurements were performed for excitation and de-excitation pulse sequences separated by a fixed duration consistent with the time allotted for all microwave-driven dynamics. For the measurements in the main text, the floor probability ranged from 0.085 to 0.12 for different measurement sets, as measurements were completed on different dates. Similarly, the ceiling of the measurements ranged from 0.815 to 0.835. The data for the quantum walk dynamics for the square lattice array of atoms included incomplete transfer between Rydberg states. Specifically, the $\pi$ pulses used to shuttle population between states (such as  $\ket{61P}$ to $\ket{62S}$) resulted in an incomplete transfer-out of the trapped $\ket{62S}$ population, and an alternate floor of 0.225 was measured and used for the $\ket{61S}$ and $\ket{61P}$ populations. Given a floor $P_{\rm{floor}}$, ceiling $P_{\rm{ceiling}}$, and bare population measurement $P_{i}^{\rm{bare}}$, the corresponding experimental data was rescaled as
\begin{equation}\label{eqn:poprescale}
\begin{split}
    P_{i} = \frac{P_{i}^{\rm{bare}} - P_{\rm{floor}}}{P_{\rm{ceiling}} - P_{\rm{floor}}} \ .
\end{split}
\end{equation}
State population data rescaled in this way is referred to as SPAM-corrected data in the main text. We note that only the averaged population data are presented with SPAM correction, and correlation data (described below) are based on uncorrected measurements.

\subsection{Main text density-density correlations}

We define an occupation operator that corresponds to ``occupied'' for population in a particular Rydberg state of interest and ``unoccupied'' for population in any other Rydberg state. For a single atom and state $\ket{k}$, this operator is

\begin{equation}\label{eqn:densitydef}
n_{k} = \ket{k} \bra{k} ,
\end{equation}

\noindent where $\ket{k}$ is one of the Rydberg states connected by resonant microwave tones. The experiments and simulations connect at most five states, and all atoms are initialized in $\ket{3} \equiv \ket{62S_{1/2}, m_{J}=+1/2}$, the center of the synthetic lattice. For the measure of $n_3$, we thus choose a measurement relating to state $\ket{3}$ as corresponding to ``occupied.'' In the basis $\{\ket{1},\ldots,\ket{5}\}$, the $n_3$ operator has the matrix representation

\begin{equation}\label{eqn:densitymat}
n_{3} =
\begin{pmatrix}
0 & 0 & 0 & 0 & 0\\
0 & 0 & 0 & 0 & 0\\
0 & 0 & 1 & 0 & 0\\
0 & 0 & 0 & 0 & 0\\
0 & 0 & 0 & 0 & 0
\end{pmatrix} .
\end{equation}

For systems of multiple atoms, $n_{k,i}$ denotes the tensor product of $n_{k}$ acting on the $i$-th atom with identity operators $I$ on all other atoms; e.g., for two atoms, $n_{k,1} = n_{k} \otimes I$ and $n_{k,2} = I \otimes n_{k}$, and for three atoms, $n_{k,1} = n_{k} \otimes I \otimes I$, $n_{k,2} = I \otimes n_{k} \otimes I$, and $n_{k,3} = I \otimes I \otimes n_{k}$. The connected density-density correlator of state $\ket{3}$ for atoms $i$ and $j$ is

\begin{equation}\label{eqn:densitycorr}
C^{33}_{ij} = \Braket{n_{3,i} n_{3,j}} - \Braket{n_{3,i}} \Braket{n_{3,j}} ,
\end{equation}

\noindent and the connected three-body correlator for a trimer of atoms $1$, $2$, and $3$ is

\begin{equation}\label{eqn:densitycorr3}
\begin{split}
C^{333}_{123} = {} & \Braket{n_{3,1} n_{3,2} n_{3,3}} - \Braket{n_{3,1} n_{3,2}} \Braket{n_{3,3}} - \Braket{n_{3,2} n_{3,3}} \Braket{n_{3,1}} \\
& - \Braket{n_{3,3} n_{3,1}} \Braket{n_{3,2}} + 2 \Braket{n_{3,1}} \Braket{n_{3,2}} \Braket{n_{3,3}} .
\end{split}
\end{equation}

Experimentally, each snapshot $s$ yields a binary outcome $n^{(s)}_{3,i} \in \{0,1\}$ for every atom $i$ from the thresholded fluorescence image taken after state-selective de-excitation: $1$ (bright) corresponds to an atom being detected in $\ket{3}$ and $0$ (dark) corresponds to other events (an atom being in another state or lost). SPAM errors and loss therefore limit the bare measured densities, but we choose to present the bare correlator and variance data in the main text, applying no corrections for SPAM.

The expectation values in Eqs.~\eqref{eqn:densitycorr} and \eqref{eqn:densitycorr3} are estimated from pooled measurement outcomes. For two-body correlators, we choose a class $\mathcal{P}$ of ordered site pairs $(i,j)$ that are equivalent for the quantity of interest, and we collect the joint outcomes $(n^{(s)}_{3,i}, n^{(s)}_{3,j})$ for all pairs in $\mathcal{P}$ and all $N_{\rm shot}$ snapshots taken at the same parameter value (e.g., evolution time and/or $V_0/w$ ratio) into a single pool of $K = |\mathcal{P}|\, N_{\rm shot}$ entries. 
With $\Braket{\cdot}_{\mathcal{P}}$ denoting the average over this pool, the experimental correlator for the class $\mathcal{P}$ is

\begin{equation}\label{eqn:densitycorrexp}
C^{33}(\mathcal{P}) = \Braket{n_{3,i}\, n_{3,j}}_{\mathcal{P}} - \Braket{n_{3,i}}_{\mathcal{P}} \Braket{n_{3,j}}_{\mathcal{P}} .
\end{equation}
The classes $\mathcal{P}$ used for the main text data are as follows.

\noindent \textit{Pairs} [Figs.~\pref{FIG:fig2}{D} and \pref{FIG:fig3}{E}]: $\mathcal{P}$ contains the two atoms of every pair unit, so that the pool runs over pair units and snapshots.

\vspace{5 pt}

\noindent \textit{Trimers} [Fig.~\pref{FIG:fig3}{E}]: for the two-body correlator, $\mathcal{P}$ contains the three atom pairs $(1,2)$, $(1,3)$, and $(2,3)$ of every trimer unit. For the three-body correlator, the pool consists of the joint outcomes $(n^{(s)}_{3,1}, n^{(s)}_{3,2}, n^{(s)}_{3,3})$ of all trimer units and snapshots, and each expectation value in Eq.~\eqref{eqn:densitycorr3} is replaced by the corresponding average over this pool.

\vspace{5 pt}

\noindent \textit{Arrays} [Figs.~\pref{FIG:fig3}{F} and \ref{FIG:fig4}]: all atoms of the array are included, with no restrictions (e.g., to central sites). For displacement-resolved correlators, as in the inset of Fig.~\pref{FIG:fig3}{F}, $\mathcal{P}_{\boldsymbol{\delta}}$ contains all ordered pairs with $\mathbf{r}_{j} - \mathbf{r}_{i} = \boldsymbol{\delta}$, where $\mathbf{r}_{i}$ is the position of atom $i$. For distance-resolved correlators $C^{33}(r)$, $\mathcal{P}_{r}$ contains all pairs with $|\mathbf{r}_{j} - \mathbf{r}_{i}| = r$, i.e., the union of all $\mathcal{P}_{\boldsymbol{\delta}}$ with $|\boldsymbol{\delta}| = r$; $d$ denotes the nearest-neighbor spacing. For the two-dimensional arrays, each unordered pair $\{i,j\}$ enters $\mathcal{P}_{r}$ in both orderings, $(i,j)$ and $(j,i)$, so that the pool contains $2K_{r}$ entries of which $K_{r}$ are distinct, and the two pool-averaged densities in Eq.~\eqref{eqn:densitycorrexp} are identical. The value of $C^{33}(r)$ is unaffected by this duplication, since the correlator is symmetric under exchange of the two atoms. In the summed correlators, each unordered pair is counted once, through the number $M(r)$ of distinct pairs at each separation (see ``Summed correlators''), so the duplication does not enter the sum.

\vspace{5 pt}

\noindent \textit{Chains} [Fig.~\pref{FIG:fig4}{E}]: two identical 14-atom chains are prepared at large separation in each run. Only pairs within the same chain are correlated, and $\mathcal{P}_{r}$ contains the pairs $(i, i+r/d)$ of both chains, each pair entering once.

\subsection{Bootstrap estimation of populations, correlators, and variances}

All experimental values and error bars for populations, connected correlators, and variances in the main text are obtained by nonparametric bootstrap resampling of the binary occupancy data. In every case the procedure is the same: (i) the measurement outcomes for one parameter value are collected into a pool of $K$ entries; (ii) $N_{\rm b}$ bootstrap replicates of the pool are generated, each by drawing $K$ entries from the pool uniformly at random with replacement; (iii) the statistic of interest $\theta$ is evaluated on each replicate, giving values $\theta^{*}_{b}$ for $b = 1, \ldots, N_{\rm b}$. The plotted value and its uncertainty are the mean and the standard deviation of the bootstrap distribution,

\begin{equation}\label{eqn:bootstrap}
\theta = \frac{1}{N_{\rm b}} \sum_{b=1}^{N_{\rm b}} \theta^{*}_{b} , \qquad
\sigma_{\theta} = \sqrt{ \frac{1}{N_{\rm b}-1} \sum_{b=1}^{N_{\rm b}} \big( \theta^{*}_{b} - \theta \big)^{2} } .
\end{equation}

The standard deviation $\sigma_{\theta}$ of the bootstrap distribution is the bootstrap estimate of the standard error of the statistic~\cite{Efron1979Bootstrap,Efron1993Bootstrap}, which for a population is the standard error of the mean (SEM); this is the quantity shown as error bars throughout. We use $N_{\rm b} = 2000$ replicates, except for the distance-resolved correlators of the $10 \times 12$ array in Fig.~\pref{FIG:fig3}{F}, for which $N_{\rm b} = 1500$. The pools and statistics for each observable are specified below.

\subsubsection{Occupancy data and post-selection}

Each experimental run produces two binarized occupancy matrices over the tweezer grid (see ``Atom imaging''): one from the image taken after loading, before any rearrangement, and one from the image taken after Rydberg excitation, microwave-driven dynamics, state transfer, and de-excitation. A binary mask selects the target sites of the array, and the masked entries of the second matrix are the outcomes $n^{(s)}_{3,i}$ defined above (or the analogous outcomes for other read-out states). Runs taken at the same parameter value, possibly in
separate blocks, are pooled. For the (post-selected) pair and trimer data of Fig.~\ref{FIG:fig3}, a unit in a given run is retained only if the first image shows all of its sites occupied. No post-selection is applied to data taken with rearranged arrays, apart from the removal of failed runs from the data of Fig.~\pref{FIG:fig3}{F} and Fig.~\pref{FIG:fig4}{C-E} described below.

\subsubsection{Failed runs}

For the array data of Fig.~\pref{FIG:fig3}{F} and Fig.~\pref{FIG:fig4}{C to E}, runs in which the experiment failed as a whole are removed before any statistic is computed. A run can fail at loading, when too few atoms are loaded to fill the target array, or at readout, when no fluorescence is collected from an otherwise normal array. In both cases all target sites are read as dark, and a single such run adds a large spurious contribution to the variance and, through the common-mode term discussed under ``Summed correlators'', to $\Sigma C^{33}/N$. Rejecting runs whose outcome is merely unusual would also remove genuine fluctuations of the correlated state, which are what these quantities measure. Instead, we ask for each run whether its outcome is better described by a failed, dark array or by a normal run. Both possibilities are described by explicit probability distributions for the number $k$ of bright detections over the $N = 120$ target sites, and each run is classified by the ratio of their likelihoods. The test is applied separately to the runs at each value of $V_0/w$, and the image taken after loading is inspected afterwards to identify the cause of each failure.

\textit{Dark array.} If no target atom is detected, the only bright detections are false positives, from background light and camera noise or from stray atoms. These occur independently and rarely at each site, so their number in a run follows a Poisson distribution,
\begin{equation}\label{eqn:poissondark}
P(k\,|\,H_1) = \frac{\lambda^{k} e^{-\lambda}}{k!} .
\end{equation}
We measure the false-positive rate in the rows of the final image outside the target region, which are empty after rearrangement and contain the same number of sites, and find $0.24$ bright detections per $120$ sites. This is an upper bound on the false-positive rate, since stray atoms are included. We use $\lambda = 1$, four times larger, which makes the dark-array hypothesis tolerant of a few residual bright detections and is therefore conservative.

\textit{Normal run.} If the target sites were independent and each had the same probability $p$ of a bright detection, $k$ would follow a binomial distribution. The measured distributions are broader than binomial, because the atoms are correlated, which is what Fig.~\pref{FIG:fig3}{F} measures, and because the detection probability varies slightly from run to run. We describe this with the beta-binomial distribution, a binomial distribution whose success probability is itself drawn from a Beta$(\alpha,\beta)$ distribution in each run,
\begin{equation}\label{eqn:betabinom}
P(k\,|\,H_0) = \binom{N}{k} \frac{B(k+\alpha,\, N-k+\beta)}{B(\alpha,\beta)} ,
\end{equation}
with $B$ the beta function. Its mean is $N\bar{p}$, with $\bar{p} = \alpha/(\alpha+\beta)$, and its variance is $N\bar{p}(1-\bar{p})\,[1+(N-1)\rho]$, i.e., the binomial variance increased by a factor set by the effective pair correlation $\rho = 1/(\alpha+\beta+1)$. With its two parameters, this distribution reproduces the measured mean and width of $k$ at each $V_0/w$, as well as the skewness of the distribution at small $V_0/w$, where only about $20$ of the $120$ atoms are bright and a Gaussian description would fail.

\textit{Fitting the normal-run distribution.} The parameters $\alpha$ and $\beta$ are fitted by maximum likelihood to all runs at each $V_0/w$, with no runs excluded. A failed run included in the fit broadens the fitted distribution and thereby lowers its own likelihood ratio: for example, the single failed run at $V_0/w = 11.56$ increases the fitted standard deviation of $k$ from $4.3$ to $7.7$. Fitting to all runs therefore makes the test conservative, since it can only make a failed run harder to reject, and no data are removed before the fit.

\textit{Decision.} A run is discarded if the likelihood ratio, i.e., how many times more probable its count $k$ is for a dark array than for a normal run, satisfies
\begin{equation}\label{eqn:lrtest}
\Lambda = \frac{P(k\,|\,H_1)}{P(k\,|\,H_0)} \geq 10^{6} .
\end{equation}
A likelihood ratio of $100$ is conventionally taken as decisive evidence~\cite{Jeffreys1961}; we require $10^{4}$ times more, so that only runs with overwhelming evidence of failure are removed. As discussed below, any threshold between $10^{-5}$ and $10^{6}$ selects the same 5 runs for Fig.~\pref{FIG:fig3}{F}.

The likelihood ratio $\Lambda$ decreases monotonically with $k$, so for each value of $V_0/w$ the criterion of Eq.~\eqref{eqn:lrtest} is equivalent to a cut on the bright count: a run is discarded if $k \le k_{\rm cut}$, where $k_{\rm cut}$ is the largest count for which $\Lambda \geq 10^{6}$. This cutoff depends on the fitted normal-run distribution and therefore on $V_0/w$, ranging from $k_{\rm cut} = 0$ at the smallest $V_0/w$, where only about $20$ of the $120$ atoms are bright in a normal run, to between $9$ and $32$ in the immobilized regime, where about $100$ are. A normal run falls below the cutoff with probability $P(k \le k_{\rm cut}\,|\,H_0)$, so the expected number of normal runs discarded in error is this probability multiplied by the number of runs at each $V_0/w$ and summed over all values of $V_0/w$, which gives $6 \times 10^{-5}$ for the full data set. The test removes 5 of the 2400 runs. For these, $\Lambda$ lies between $10^{6}$ and $10^{29}$, while the largest $\Lambda$ among the retained runs is $10^{-5}$, so any threshold between these values selects the same 5 runs. The images taken after loading attribute two of the removed runs to failed loading (6 and 8 atoms loaded, compared with a median of 146) and three to failed readout (normal loading but no bright detections).

\textit{Failed evolution.} In the time-resolved data of Fig.~\pref{FIG:fig4}{C,D}, a run can also fail between loading and readout, for example when the STIRAP transfer or the microwave drive does not act on the array. The atoms then do not evolve, and the final image resembles the sorted array before any dynamics, with nearly all atoms bright as at $t = 0$. We describe this outcome by a second failure hypothesis $H_2$: the distribution of $k$ measured at $t = 0$ in the same data set, modeled by the beta-binomial distribution of Eq.~\eqref{eqn:betabinom} with parameters fitted to the $t = 0$ runs. A run is discarded if $P(k\,|\,H_2)/P(k\,|\,H_0) \geq 10^{6}$, the same threshold as in Eq.~\eqref{eqn:lrtest}, with $H_0$ fitted to all runs at the same evolution time. This test can identify a failed run only when normal runs at that time have $k$ well below the $t = 0$ value. We therefore apply it only to the two-dimensional time series of Fig.~\pref{FIG:fig4}{C,D}. It is not applied to the $V_0/w$ series of Fig.~\pref{FIG:fig3}{F}, where immobilized states at large $V_0/w$ legitimately remain close to the $t = 0$ value, nor to the chains of Fig.~\pref{FIG:fig4}{E}, where the $28$ detected sites per run give the two distributions too much overlap.

\textit{Fig.~\ref{FIG:fig4} data.} For the $8 \times 9$ arrays of Fig.~\pref{FIG:fig4}{C}, the two tests remove $4$ of $7920$ runs (one dark array, $\Lambda = 10^{6.1}$, and three failed evolutions, $10^{7.9}$ to $10^{9.0}$), while the largest ratio among the retained runs is $10^{3.3}$. For Fig.~\pref{FIG:fig4}{D}, they remove one of $4652$ runs (a failed evolution, $10^{10.9}$; largest retained $10^{3.9}$), and for the chains of Fig.~\pref{FIG:fig4}{E} none of $6665$ runs (largest $10^{2.1}$). The expected number of normal runs removed in error is below $10^{-3}$ for each data set. Runs with likelihood ratios below the threshold are retained even where they appear anomalous. We attribute several runs in Fig.~\pref{FIG:fig4}{C} to excitation errors from the STIRAP laser falling out of cavity lock, but we exclude only those that also exceed our conservative threshold, so that one suspected failed run, with only $69\%$ of target sites bright ($\Lambda = 10^{2.5}$), is retained. A removed run is excluded from every quantity computed from its data set, including the populations $P_3$ in Fig.~\pref{FIG:fig4}{C} and Fig.~\pref{FIG:fig4}{D} (upper). All runs, with the removed ones flagged, are included in the data repository.

\subsubsection{Populations}

For a population, the pool consists of the $K$ single-site outcomes $n^{(s)}_{3,i}$ of all target sites $i$ and all retained snapshots $s$, and the statistic is the mean of the resampled pool,

\begin{equation}\label{eqn:bootpop}
P^{*}_{3,b} = \frac{1}{K} \sum_{m=1}^{K} x^{*}_{b,m} ,
\end{equation}

\noindent where $x^{*}_{b,m}$ is the $m$-th entry of replicate $b$. Equation~\eqref{eqn:bootstrap} then gives the bare population $P^{\rm bare}_{3}$ and its uncertainty $\sigma^{\rm bare}_{P_3}$. The SPAM-corrected populations follow from Eq.~\eqref{eqn:poprescale}, and the uncertainty is rescaled by the same linear factor,

\begin{equation}\label{eqn:poperrrescale}
\sigma_{P_3} = \frac{\sigma^{\rm bare}_{P_3}}{P_{\rm ceiling} - P_{\rm floor}} .
\end{equation}
Populations of the other states are treated identically.

\subsubsection{Connected correlators}

For a two-body correlator, the pool is the set of $K$ joint outcomes of the class $\mathcal{P}$ defined in the previous section. Each replicate resamples $K$ joint outcomes with replacement, keeping the two members of each outcome together, and the statistic is Eq.~\eqref{eqn:densitycorrexp} evaluated on the replicate,

\begin{equation}\label{eqn:bootcorr}
C^{33\,*}_{b} = \frac{1}{K} \sum_{m=1}^{K} a^{*}_{b,m}\, b^{*}_{b,m} - \Big( \frac{1}{K} \sum_{m=1}^{K} a^{*}_{b,m} \Big) \Big( \frac{1}{K} \sum_{m=1}^{K} b^{*}_{b,m} \Big) ,
\end{equation}

\noindent with $(a^{*}_{b,m}, b^{*}_{b,m})$ the $m$-th resampled joint outcome $(n_{3,i}, n_{3,j})$ of replicate $b$. For pairs, the resampled entries are the outcomes of individual pair units in individual snapshots. For trimers, whole trimer outcomes are resampled; the two-body statistic is evaluated on the list of all three atom pairs of every resampled trimer, and the three-body statistic is Eq.~\eqref{eqn:densitycorr3} with pool averages evaluated on the resampled trimers. For arrays and chains, the resampled entries are the individual joint outcomes of the pool $\mathcal{P}_{\boldsymbol{\delta}}$ or $\mathcal{P}_{r}$, i.e., individual site pairs in individual snapshots; joint outcomes that share an atom or a snapshot are thus resampled independently.

For the distance-resolved correlators of the two-dimensional arrays, the pool that is resampled contains every joint outcome twice (once in each ordering, see above), so that the standard deviation of the bootstrap distribution underestimates the uncertainty of a pool of $K_{r}$ distinct entries by a factor $\sqrt{2}$. The reported uncertainties are corrected for this duplication,

\begin{equation}\label{eqn:sqrt2}
\sigma_{C}(r) = \sqrt{2}\ \sigma^{\rm boot}_{C}(r) ,
\end{equation}
where $\sigma^{\rm boot}_{C}(r)$ is the standard deviation of Eq.~\eqref{eqn:bootstrap}. The error bars in Figs.~\pref{FIG:fig3}{F} and \pref{FIG:fig4}{C,D} (lower) include this factor. No such factor applies to the pair, trimer, chain, or single-atom data, where every entry appears once.

\subsubsection{Summed correlators}

The summed correlators of Figs.~\pref{FIG:fig3}{F} and \ref{FIG:fig4} are obtained from the distance-resolved correlators $C^{33}(r)$ and their bootstrap uncertainties $\sigma_{C}(r)$ as

\begin{equation}\label{eqn:sumcorr}
\frac{\Sigma C^{33}}{N} = \frac{1}{N} \sum_{0 < r \leq r_{\rm max}} M(r)\, C^{33}(r) ,
\qquad
\sigma_{\Sigma C/N} = \frac{1}{N} \sqrt{ \sum_{0 < r \leq r_{\rm max}} \big[ M(r)\, \sigma_{C}(r) \big]^{2} } ,
\end{equation}

\noindent where $N$ is the number of atoms, $M(r)$ is the number of distinct unordered atom pairs at separation $r$, and $r_{\rm max} = 7d$. For the $10 \times 12$ array of Fig.~\pref{FIG:fig3}{F} $N = 120$, for the $8 \times 9$ arrays $N = 72$, and in both cases $\sigma_{C}(r)$ is the corrected uncertainty of Eq.~\eqref{eqn:sqrt2}. For the chain data, $N = 14$ and $M(r) = 14 - r/d$ refer to a single chain, with the joint outcomes of both chains pooled in $C^{33}(r)$. Each unordered pair is thus counted once, and on-site terms ($r = 0$) are excluded. The uncertainty of the sum is propagated in quadrature from the uncertainties of the individual distance classes; it is not obtained from a separate bootstrap of the sum.

For the reference arrays of non-interacting single atoms in Fig.~4, $N=12$ [Fig.~4(C,E)] or $N=15$ [Fig.~4(D)] atoms are held at separations of four lattice spacings, and each evolution time consists of 25 snapshots. Whole snapshots are resampled. For each replicate, $C^{33}_{ij}$ of Eq.~\eqref{eqn:densitycorr} is evaluated for every atom pair, with expectation values replaced by averages over the resampled snapshots, and averaged over all pairs at a given separation to give $C^{33}(r)$. The sum over $r$ and its uncertainty are then formed as in Eq.~\eqref{eqn:sumcorr}, including all separations present in the array, so that every pair of atoms enters the sum once. The time axis of each reference data set is scaled with its own hopping rate, $w/h = 1.86(1)$, $0.500(3)$ and $0.375(2)$~MHz for Fig.~4(C), (D) and (E), respectively.

Atoms that do not interact have no connected correlations, and the reference $\Sigma C^{33}/N$ is consistent with zero within its uncertainty at most evolution times. The largest deviations, of two to three standard errors, occur at a few times and are positive. They originate from individual snapshots in which the bright detections of all atoms change together, for example a snapshot with nearly all atoms dark. A fluctuation $\delta p$ of the bright-detection probability common to all atoms in a snapshot adds $\langle \delta p^2 \rangle$ to every $C^{33}_{ij}$, and hence $(N-1)\langle \delta p^2\rangle/2$ to $\Sigma C^{33}/N$, independent of any interaction. With 25 snapshots per time, one such snapshot accounts for the observed deviations. This contribution is also present in the interacting arrays, whose $\Sigma C^{33}/N$ lies well above the largest single-atom deviation.

\subsubsection{Variances}

For the variance data of Figs.~\pref{FIG:fig3}{F} and \ref{FIG:fig4}, the pool consists of one number per snapshot,

\begin{equation}\label{eqn:n3tot}
N^{(s)}_{3} = \sum_{i=1}^{N} n^{(s)}_{3,i} .
\end{equation}
Each replicate draws $N_{\rm shot}$ of these totals with replacement, i.e., whole snapshots are resampled, and the statistic is the unbiased sample variance of the resampled totals divided by the number of atoms,

\begin{equation}\label{eqn:bootvar}
\Big( \frac{\mathrm{Var}}{N} \Big)^{*}_{b} = \frac{1}{N} \, \frac{1}{N_{\rm shot} - 1} \sum_{m=1}^{N_{\rm shot}} \Big( N^{*}_{3,b,m} - \overline{N^{*}_{3,b}} \Big)^{2} ,
\qquad
\overline{N^{*}_{3,b}} = \frac{1}{N_{\rm shot}} \sum_{m=1}^{N_{\rm shot}} N^{*}_{3,b,m} .
\end{equation}

Here $N = 120$ for the $10 \times 12$ array of Fig.~\pref{FIG:fig3}{F}, $N = 72$ for the $8 \times 9$ arrays, and $N = 12$ or $15$ for the arrays of single atoms. For the chain data, the two 14-atom chains of each snapshot are independent samples: each chain in each snapshot contributes one total of bright detections over its $N = 14$ sites, and the $2N_{\rm shot}$ chain totals at each evolution time form the pool that is resampled. The variance is related to the connected correlators by the identity

\begin{equation}\label{eqn:varidentity}
\frac{\mathrm{Var}(N_{3})}{N} = \frac{1}{N} \sum_{i} \Braket{n_{3,i}} \big( 1 - \Braket{n_{3,i}} \big) + \frac{2}{N} \sum_{i<j} C^{33}_{ij} ,
\end{equation}

\noindent so that the variance contains an on-site term in addition to twice the sum over all unordered pairs; for the interacting arrays, Eq.~\eqref{eqn:sumcorr} includes only the pairs with $r \le 7d$.

For the single atoms, the variance of bright detections carries the same information as the summed correlator. By Eq.~\eqref{eqn:varidentity}, $\mathrm{Var}(N_3)/N - N^{-1}\sum_i \langle n_{3,i}\rangle(1-\langle n_{3,i}\rangle) = 2\,\Sigma C^{33}/N$ when the sum runs over all pairs, as it does for the reference arrays. The measured single-atom variance follows the on-site term $N^{-1}\sum_i \langle n_{3,i}\rangle(1-\langle n_{3,i}\rangle)$ evaluated from the same snapshots, which oscillates with the single-atom population and is therefore not constant in time; the difference between the two is the reference $\Sigma C^{33}/N$ shown in Fig.~4.

\subsubsection{Note on mean values}

The plotted central values are the means of the bootstrap distributions, not the statistics evaluated once on the original pools. For populations the two agree up to the resampling noise $\sigma_{\theta}/\sqrt{N_{\rm b}}$. For correlators and variances the bootstrap mean additionally differs from the direct estimate by a relative amount of order $1/K$ and $1/N_{\rm shot}$, respectively, which is small compared to the reported uncertainties for all data shown.

\subsection{Incorporating Errors into Theory Calculations}

\subsubsection{Ideal correlators}

The simulated correlators for pairs and trimers are calculated from the time-evolved state vector $\ket{\psi(t)}$ of two or three five-level atoms. The Hamiltonian of Eq.~\ref{eqn:ham} is diagonalized exactly for evolution. The microwave hopping amplitude is $w$ between each pair of adjacent levels, and all four adjacent level pairs have the same interaction strength $V_{0}$ at the nominal atom separation. For ideal trimers, all atoms comprising the equilateral triangle share the same pairwise $V_{0}$. With the operators $n_{3,i}$ defined above,

\begin{equation}\label{eqn:densitycorrsim}
C^{33}_{ij}(t) = \Braket{\psi(t)| n_{3,i} n_{3,j}|\psi(t)} - \Braket{\psi(t)|n_{3,i}|\psi(t)} \Braket{\psi(t)|n_{3,j}|\psi(t)} ,
\end{equation}

\noindent and the three-body correlator $C^{333}_{123}(t)$ follows in the same way from Eq.~\eqref{eqn:densitycorr3}. We call a curve \emph{ideal} when nothing is applied to it: no thermal motion, no preparation error, no loss, and no detection error. The ideal curves are the dashed lines of Figs.~\pref{FIG:fig2}{D} and \pref{FIG:fig3}{E}.

\subsubsection{State preparation and detection errors}

Each atom of a pair or trimer ends up in one of three states before the microwave-driven evolution starts.

\begin{itemize}
\item \emph{Excited.} With probability $(1-q)(1-\epsilon)$ the atom is transferred by STIRAP to the Rydberg state $\ket{3} \equiv \ket{62S_{1/2}, m_{J}=+1/2}$. It takes part in the microwave-driven dynamics and in the dipolar interactions with the other excited atoms.
\item \emph{Failed excitation.} With probability $(1-q)\,\epsilon$ the STIRAP transfer fails and the atom stays in the electronic ground state. Such an atom does not hop and does not interact. It is static, and it is read out as bright if it survives the release and recapture. In the simulations it is represented by an atom that stays in $\ket{3}$ with all of its hopping and interaction matrix elements set to zero.
\item \emph{Lost before the evolution.} With probability $q$ the atom is absent when the evolution starts and is read out as dark. We use $q \neq 0$ only for the trimer data (see below), and $q = 0$ for pairs.
\end{itemize}

\noindent The number of excited atoms in a pair or trimer therefore follows a binomial distribution in $(1-\epsilon)$ after the loss branch has been removed, as illustrated by the error trees of Fig.~\pref{FIG:figS9}{A,B}. Every one of the $3^{2}=9$ branch combinations of a pair, or $3^{3}=27$ of a trimer, is evaluated: the Hamiltonian for the excited atoms of that combination is propagated, and the weighted sum of the branches is taken at the level of the expectation values.

The read-out of an atom is described by two further parameters. An excited atom that is found in $\ket{3}$, with probability $\Braket{n_{3}}$, is detected as bright if it is de-excited to the ground state with probability $p_{\rm de}$ and survives release and recapture with probability $p_{\rm surv}$. An atom with a failed excitation is in the ground state and is detected as bright with probability $p_{\rm surv}$. A lost atom is detected as dark. The de-excitation uses the same STIRAP transfer as the excitation, run in reverse, so we take its failure probability to be the excitation failure probability, $p_{\rm de} = 1 - \epsilon$. Writing $g_{i}$ for the bright-detection probability of atom $i$, with $g_{i} = p_{\rm de}\,p_{\rm surv}$ for an excited atom (multiplying its $n_{3,i}$), $g_{i} = p_{\rm surv}$ for a failed-excitation atom, and $g_{i} = 0$ for a lost atom, the measured one-, two- and three-atom expectation values for a given branch combination are

\begin{equation}\label{eqn:branchexp}
\Braket{n_{i}} = g_{i}\,\Braket{n_{3,i}}, \qquad
\Braket{n_{i} n_{j}} = g_{i} g_{j}\,\Braket{n_{3,i} n_{3,j}}, \qquad
\Braket{n_{1} n_{2} n_{3}} = g_{1} g_{2} g_{3}\,\Braket{n_{3,1} n_{3,2} n_{3,3}} ,
\end{equation}

\noindent where $\Braket{n_{3,i}}$, $\Braket{n_{3,i}n_{3,j}}$ and $\Braket{n_{3,1}n_{3,2}n_{3,3}}$ are the ideal expectation values of that branch combination, and for a static atom $n_{3,i} = 1$ by construction. The measured quantities are the sums of Eq.~\eqref{eqn:branchexp} over the branch combinations weighted by their probabilities. For pairs, $C^{33} = \Braket{n_{1} n_{2}} - \Braket{n_{1}}\Braket{n_{2}}$ is built from these averages. The corresponding trimer two-body correlator uses the average of $\Braket{n_{i} n_{j}}$ over the three bonds minus the square of the average of $\Braket{n_{i}}$ over the three atoms, and $C^{333}$ is built from the same averages with Eq.~\eqref{eqn:densitycorr3}. All averages are taken over the whole ensemble of branches and thermal geometries before the correlator is formed, as in the pooled experimental estimator of Eq.~\eqref{eqn:densitycorrexp}.

\subsubsection{Pair population dynamics}

The solid pair curves for the population dynamics in Fig.~\ref{FIG:fig2} are a weighted mixture of two exact calculations with $w/h = 0.475$~MHz: an interacting pair with $V_{0}/h = 2.89$~MHz, giving state populations $P^{\rm pair}_{k}(t)$, and a non-interacting atom, giving $P^{\rm single}_{k}(t)$. For $\epsilon = 0.1$, both atoms are excited with probability $(1-\epsilon)^{2} = 0.81$, exactly one atom is excited with probability $2\epsilon(1-\epsilon) = 0.18$, and neither atom is excited with probability $\epsilon^{2} = 0.01$. In the second case the pair-averaged signal is the mean of a single-atom evolution and a static atom, which remains in the ground state and is detected as bright, and in the third case both atoms are static and bright. The bare signal is therefore

\begin{equation}\label{eqn:covcorrectionpair}
P^{\rm bare}_{k}(t) = 0.81\, P^{\rm pair}_{k}(t) + 0.18 \cdot \tfrac{1}{2} \big[ P^{\rm single}_{k}(t) + 1 \big] + 0.01
= 0.81\, P^{\rm pair}_{k}(t) + 0.09\, P^{\rm single}_{k}(t) + 0.10 .
\end{equation}

The constant $0.10$ is the contribution of static atoms, which are detected as bright whichever state is measured. Because such atoms are also detected in the floor calibration, the floor-to-ceiling rescaling of Eq.~(\ref{eqn:poprescale}) applied to the experimental data removes this contribution. To compare with the SPAM-corrected data, the same removal is applied to the theory: the static term is subtracted and the remainder is divided by the ceiling $1-\epsilon=0.9$ of the remainder for an ideal readout,

\begin{equation}\label{eqn:pairmixcorrected}
P_{k}(t) = \frac{P^{\rm bare}_{k}(t) - 0.10}{0.90} = \frac{0.81\, P^{\rm pair}_{k}(t) + 0.09\, P^{\rm single}_{k}(t)}{0.9} = 0.9\, P^{\rm pair}_{k}(t) + 0.1\, P^{\rm single}_{k}(t) .
\end{equation}

The solid pair curves thus consist of $90\%$ interacting pairs and $10\%$ single-atom dynamics, the ratio $81:9$ of the two excited cases. The single-atom component is not removed by the rescaling. When one atom of a pair fails excitation, the rescaling removes the bright signal of that static atom, but its excited partner has no atom to interact with and evolves as a single atom rather than as part of a bound pair. The $10\%$ single-atom term in Eq.~\eqref{eqn:pairmixcorrected} accounts for these unpaired excited atoms.

\begin{figure}
    \includegraphics[width=0.72\textwidth]{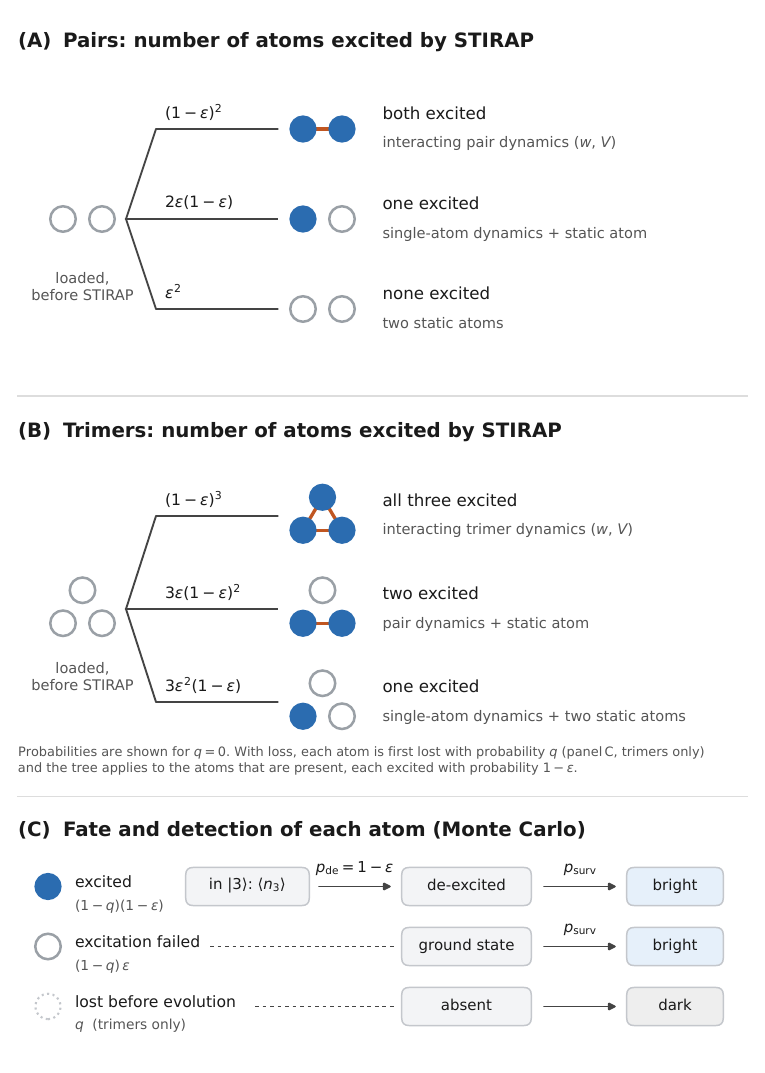}
\caption{\label{FIG:figS9}
        \textbf{State preparation and detection errors included in the pair and trimer simulations.}
        Filled (open) circles denote atoms that are (are not) excited to the Rydberg state $\ket{3} \equiv \ket{62S_{1/2}, m_{J}=+1/2}$ by STIRAP, and lines connecting filled circles denote dipolar exchange interactions.
        \textbf{(A)}~Error tree for pairs. For an excitation error $\epsilon$ per atom, both atoms are excited with probability $(1-\epsilon)^{2}$ and undergo interacting pair dynamics, one with probability $2\epsilon(1-\epsilon)$ and undergoes single-atom dynamics, and neither with probability $\epsilon^{2}$. An atom that is not excited stays in the ground state, is static, and is read out as bright.
        \textbf{(B)}~Error tree for trimers. Each atom is first lost before the evolution with probability $q$ (read out as dark). Of the remaining atoms, all three are excited with probability $(1-\epsilon)^{3}$ and undergo interacting trimer dynamics, two with probability $3\epsilon(1-\epsilon)^{2}$ and undergo pair dynamics, and one with probability $3\epsilon^{2}(1-\epsilon)$ and undergoes single-atom dynamics.
        \textbf{(C)}~Detection of each atom. An excited atom found in $\ket{3}$, with probability $\Braket{n_{3}}$, is detected as bright if it is de-excited (probability $p_{\rm de} = 1-\epsilon$) and survives release and recapture (probability $p_{\rm surv}$). An atom whose excitation failed is detected as bright if it survives release and recapture. A lost atom is detected as dark.}
\end{figure}

\subsubsection{Monte Carlo simulations of correlators}

The solid lines of Figs.~\pref{FIG:fig2}{D} and \pref{FIG:fig3}{E} are the mean over a Monte Carlo ensemble of thermal atom positions, preparation branches and detection outcomes, with a full evolution for every geometry. 

\vspace{5 pt}

\noindent \textit{1. Independent thermal motion of every atom.} For each of $N$ geometries the position of each atom at the start of the evolution is $\mathbf{r}_{k} = \mathbf{r}_{k}^{(0)} + \mathbf{x}_{k} + \mathbf{v}_{k} t_{\rm f}$. Here $\mathbf{r}_{k}^{(0)}$ is the trap center, and $\mathbf{x}_{k}$ and $\mathbf{v}_{k}$ are drawn independently for each atom from the normal distributions of Eq.~\eqref{eq:thermalnormaldist}, with temperature $T$, trap waist $w_{0} = 1.1~\mu$m, trap depth $U/k_{\rm B} = 0.22$~mK and wavelength $845$~nm. The $z$ axis is the direction of the magnetic field. Two atoms have trap centers separated by $r_{0}$ along $\hat{x}$. The three atoms of a trimer sit at the corners of an equilateral triangle of side $r_{0}$ in the $xy$ plane, perpendicular to the field.

\vspace{5 pt}

\noindent \textit{2. Interaction of each bond.} Every bond $b = (k,l)$ has its own separation vector, with length $r_{b}$ and polar angle $\theta_{b}$ from $\hat{z}$, and therefore its own interaction between adjacent synthetic levels $m$ and $m+1$,

\begin{equation}\label{eqn:vddmc}
V^{m,m+1}_{b} = \frac{C_{3}}{2 r_{b}^{3}} \left( 1 - 3 \cos^{2}\theta_{b} \right) = V_{0}\, s_{b}, \qquad s_{b} = \left(\frac{r_{0}}{r_{b}}\right)^{3}\left(1 - 3\cos^{2}\theta_{b}\right),
\end{equation}
with the same $V_{0}$ for all four adjacent level pairs. Because the atoms move independently, the three bonds of a trimer have three different values of $s_{b}$ in the same geometry. 

\vspace{5 pt}

\noindent \textit{3. Evolution.} For each geometry and each branch combination of the preceding section, the Hamiltonian of the excited atoms (hopping $w$ and the bond interactions $V_{0}s_{b}$ between excited atoms only) is diagonalized exactly, and the initial state with every atom in $\ket{3}$ is evolved. For the $V_{0}/w$ scans, the evolution time is $t_{0}$ and the observable is evaluated at each value of $V_{0}/w$. For the pair dynamics, $V_{0}/w = 2.89/0.475$ is fixed and the observables are evaluated as functions of $t$.  

\vspace{5 pt}

\noindent \textit{4. Preparation branches and detection.} The expectation values are weighted with the branch probabilities of the previous section and the bright-detection probabilities $g_{i}$ of Eq.~\eqref{eqn:branchexp}, and averaged over the $N$ geometries. The correlators $C^{33}$ and $C^{333}$ are then formed from these averages as described above. 

\vspace{5 pt}

\noindent \textit{5. Physical origin of the parameters.} The three data sets are separate experimental runs, with different arrays, interaction manifolds and separations, and each has its own parameters, given in the descriptions of Figs.~\pref{FIG:fig2}{D} and \pref{FIG:fig3}{E}. \emph{Temperature and release time.} The atoms are not in the motional ground state, and their temperature at release depends on the cooling and on the rearrangement sequence that precedes the run, since moving the tweezers heats the atoms. Release-recapture gives about $10~\mu$K, and the runs differ in the temperature and release time that set the spread of separations $r$ and angles $\theta$ in Eq.~\eqref{eqn:vddmc}. \emph{Excitation and de-excitation.} $\epsilon$ is the infidelity of the STIRAP transfer to $\ket{3}$. De-excitation before the read-out is the same transfer in reverse, so an excited atom is returned to the ground state with probability $p_{\rm de} = 1-\epsilon$. \emph{Survival.} $p_{\rm surv}$ is the probability that an atom survives the release-and-recapture window. In some runs atoms were lost in this window. \emph{Loss before the evolution.} Atom triples are prepared by selectively heating out three of the six sites in each cluster, an additional step that pairs do not need. In addition, the far-separated six-site clusters, with different horizontal and vertical spacings, were harder to uniformize with the AOD feedback on the fluorescence signals than the pair arrays, and an atom in a poorly uniformized trap could scatter enough photons during verification imaging to be detected above the EMCCD noise and still be lost, so that post-selection accepted a cluster with a missing atom. We model this with a probability $q$ that each atom is lost before the evolution, so that it is absent and reads dark. The loss $q$ is distinct from $p_\mathrm{surv}$, which describes loss during the release-and-recapture window. For pairs, we assume $q=0$. For the trimers, we assume a phenomenological probability $q=0.08$: this value is not measured independently, but was chosen to give reasonable agreement with the measured triple populations (the triple $V_0/w$ scan and separate triple time dynamics), computed as means from occupancies without rescaling. This value, chosen based on the agreement with mean trimer populations, is used in the SPAM-included simulations of trimer correlations.

\section{Description of theory analysis}

The rest of this supplement presents details of the theoretical analysis. First, we present our understanding via simplified analytic models of the membrane dynamics in the $V_0/w \gg 1$ and $V_0/w \ll 1$ limits. Second, we present details of the numerical methods used to simulate the dynamics and their convergence.

\subsection{Simplified analytical models of the dynamics in the  $V_0/w \gg 1$ and $V_0/w \ll 1$ limits}

We consider dynamics under the Hamiltonian in Eq.~\ref{eqn:ham} in the main text, starting from an initial membrane state of the form $|\psi(0)\rangle = \bigotimes_i |3\rangle_i$. The state at time $t$ is $|\psi(t)\rangle = e^{-i H t}|\psi(0)\rangle$. We write the model Hamiltonian here as $\hat H = \hat w + \hat V$ where
\begin{equation}
    \hat w =w \sum_i \sum_m |m+1\rangle_i \langle m|_i + \text{h.c.}
\end{equation}
and
\begin{equation}
    \hat V = V_0 \sum_{i < j} \sum_m \frac{|m+1\rangle_i |m\rangle_j \langle m|_i \langle m+1|_j}{|i-j|^3} + \text{h.c.}
\end{equation}

Our first observable of interest is the probability of occupying synthetic level $m=3$ at time $t_0 = h/(3\sqrt{3}w)$,
\begin{equation}
    p_3(t_0) = \frac{1}{N}\sum_i \langle \psi(t_0)|O_i|\psi(t_0)\rangle
\end{equation}
where
\begin{equation}
    O_i = |3\rangle_i \langle3|_i \bigotimes_{j \neq i} \mathcal{I}_j.
\end{equation}
Here $N$ is the total number of sites and $i$ is a site index. Note that the time $t_0$ is the time when the probability of occupying the synthetic level $m=3$ is zero in the non-interacting ($V=0$) limit.

\subsubsection{Membrane dissociation in the large $V_0/w$ limit}

When $V_0/w \to \infty$ ($w = 0$), our initial membrane state $|\psi(0)\rangle$ is an exact eigenstate of the model Hamiltonian with energy $0$. This is a high-energy state somewhere in the middle of the spectrum. It would remain frozen forever if $w=0$. 
However, finite values of $w$ eventually cause dissociation of this membrane by coupling the initial state to other zero-energy eigenstates of the interaction term. We can analyze this dissociation perturbatively in $w/V_0$. 
To calculate the effective Hamiltonian, we perform second-order perturbation theory in $w$ to find the coupling between the membrane state $|\psi(0)\rangle$ and the other (unperturbed) zero-energy states where a single particle has escaped the membrane. We note that our analysis assumes a synthetic dimension of $5$ on each site. 

We first diagonalize the interaction part of the model Hamiltonian in Eq.~\ref{eqn:ham} in the subspace where a single particle is excited out of the initial membrane state $|\psi(0)\rangle$. This subspace includes zero energy states of the form
\begin{equation}
    |\psi_{n,p}\rangle = |p\rangle_n \bigotimes_{j \neq n} |3\rangle_j
\end{equation}
where the $n^{\text{th}}$ particle (at position $\vec{n} = \{n_x,n_y\}$ on a 2D lattice) has escaped the membrane with $|p-3| > 1$. Additionally, there are states with non-zero energy with a single particle excitation in the membrane that are labeled by spatial momentum $\vec{k}$. Assuming periodic boundary conditions, these are of the form
\begin{equation}
    |\phi_{k,q}\rangle = \frac{1}{\sqrt{N}} \sum_{n} e^{i\vec{n}\cdot\vec{k}} |q\rangle_{n} \bigotimes_{j \neq n} |3\rangle_j
\end{equation}
where $|q-3| = 1$. The eigenenergies of these states are
\begin{equation}\label{speq:spect}
    \epsilon_k = \frac{1}{N}\sum_{m \neq n} V_{mn} e^{i\vec{k}\cdot(\vec{m}-\vec{n})}
\end{equation}
where $\vec{m}$ and $\vec{n}$ label positions on the 2D lattice and $V_{mn} = V_0/|\vec{m}-\vec{n}|^3$. 

The membrane disassociates via the second-order-in-$w$ process of $\ket{\psi(0)}$ coupling to $\ket{\psi_{n,p}}$. The intermediate states in this second-order process are exactly the finite energy eigenstates $|\phi_{k,q}\rangle$. In second-order perturbation theory, the matrix element connecting $|\psi(0)\rangle$ to $|\psi_{n,p}\rangle$ through the set of intermediate states $|\phi_{k,q}\rangle$ is given by
\begin{equation}
    t_n = \sum_k \frac{\langle \psi_{n,p}|\hat w|\phi_{k,q}\rangle\langle\phi_{k,q}|\hat w|\psi(0)\rangle}{-\epsilon_k} = -\frac{w^2}{N} \sum_k \frac{e^{i\vec{n}\cdot\vec{k}}}{\epsilon_k} \sum_{n'} e^{-i\vec{n}'\cdot\vec{k}}
\end{equation}

Here $\hat w$ is the synthetic space tunneling Hamiltonian and $n'$ labels position on a 2D lattice. We can carry out the sum over $n'$ in the expression of $t_n$ to get
\begin{equation}
    t_n = -w^2 \sum_k \frac{e^{i\vec{n}\cdot\vec{k}}}{\epsilon_k} \delta_{k,0} = -\frac{w^2}{\epsilon_0}.
\end{equation}
Note that $\epsilon_0 = \bar z V_0$ where $\bar z$ as defined in the main text denotes the average connectivity of the 2D dipolar interacting system. Thus the matrix element controlling the single-particle decay of the membrane is $-w^2/(\bar z V_0)$. 
Using this matrix element, we can perform short-time dynamics to analytically estimate the membrane's survival probability at the time $t_0$. We evolve $|\psi(0)\rangle$ under an effective Hamiltonian $H_{\text{eff}} = -w^2/(\bar z V_0) \sum_n (|\psi_{n,p}\rangle \langle \psi(0)| + \text{h.c.})$ where we approximate $e^{-i H_{\text{eff}}t_0} \sim 1 - i H_{\text{eff}}t_0$. Our wavefunction at time $t_0$ becomes
\begin{equation}
    |\psi(t_0)\rangle = e^{-i H_{\text{eff}}t_0} \sim |\psi(0)\rangle - i\frac{w^2 t_0}{\bar z V_0} \sum_n |\psi_{n,p}\rangle.
\end{equation}

The wavefunction amplitude of the non-membrane states $|\psi_n\rangle$ is given by $w^2 t_0/(\bar z V_0) =  2\pi w/(3\sqrt{3}\bar z V_0) \approx 1.2\, w/(\bar z V_0)$. Consequently,  the probability of occupying the synthetic level 3 on a given site deviates from 1 and becomes $\sim (1 - (2\pi w/(3\sqrt{3}\bar z V_0))^2)$. Thus we expect the reduction in the $m=3$ level's population at this time to scale as $(\bar zV_0/w)^{-2}$ for $V_0/w \gg 1$. The time $t_0$ population as a function of $V_0/w$ is shown in Fig.~\pref{FIG:fig3}{B} for pairs, triples and many particles. In the large $V_0/w$ limit, the data collapses onto a single curve when the x-axis is rescaled by $\bar z V_0/w$ ($\propto E_\textrm{int}/E_\textrm{kin}$) as can be seen in Fig.~\pref{FIG:fig3}{C}.

\subsubsection{Collective motion of membranes vs. decay in the large $V_0/w$ limit}

Earlier we showed that the zero-energy membrane dynamics involves a decay process that eventually dissolves it. However, additionally, a membrane can also exhibit collective motion in the synthetic dimension as a composite object. A membrane of $N$ particles initialized in $|\psi_0\rangle$ can collectively move to the state $|\psi''\rangle = \prod_{i=1}^{N} \otimes |2\rangle_i$. This is an $N^{\text{th}}$ order hopping process. In the perturbative limit where $w/V_0 \ll 1$, the matrix element for such a process scales as $w (w/\bar zV_0)^{N-1}$, controlling the rate of collective motion.
In the limit of $V_0/w \gg 1$, the collective membrane motion rate decays exponentially with the membrane size $N$.
Recall that the membrane decay rate was set by $w^2/(\bar z V_0)$. Clearly for membranes made of more than two particles ($N>2$), the decay rate is much faster than the rate of collective motion.  Therefore, only membranes of two particles are expected to show significant collective motion in the synthetic dimension before completely dissolving. For two atoms, the rate of this collective motion is derived explicitly in the section ``Effective hopping of bound pairs'' below.

\subsubsection{Membrane dynamics in the small $V_0/w$ limit}

Now we consider the opposite limit where $V_0/w \to 0$. Note that when $V_0 = 0$, our initial state is not an eigenstate of the Hamiltonian. In this limit, each site is independent as there are no interactions. Thus the tunneling term $w$ causes independent quantum walks along the synthetic dimension on each site. Starting from the level $m=3$, each site would delocalize into other synthetic levels  with the $m=3$ level population reaching exactly zero at a time, $t_0 = h/(3\sqrt{3}w)$. A small but finite $V_0$ ruins this ideal quantum walk due to dephasing. Essentially, the interaction $V_0$ adds a phase whenever there is a wavefunction amplitude of two sites occupying neighboring synthetic levels. We first treat the problem using second order time-dependent perturbation theory for small $V_0$ in the interaction picture with $H_0 = w \sum_{i} \sum_{m} c^{\dagger}_{m+1,i} c^{\phantom \dagger}_{m,i} + \rm{h.c.}$ We take the full Hamiltonian to be $H=H_0+\hat{V}_{ij}$ where $\hat{V}_{ij} = g_{ij}\hat{W}_{ij}$ is the full pair operator with $g_{ij}=V_0(d/r_{ij})^{1/\alpha}$ as its coefficient and $\hat{W}_{ij}$ exchanges adjacent synthetic levels. We compute the population of level-$3$ for an atom at site $i$ giving the Dyson's equation in dimensionless time units $s=tw/\hbar$

\begin{equation}
    P_{3,i}(s) = \langle \hat{P}_{3,i}^I(s)\rangle +\frac{i}{w}\sum_{j\neq i}\int_0^sds_1 \langle [\hat{V}_{ij}^I(s_1),\hat{P}_{3,i}^I(s)]\rangle - \frac{1}{w^2}\sum_{j\neq i}\sum_{a<b}\int_0^s ds_1 \int_0^{s_1}ds_2\langle [\hat{V}_{ab}^I(s_2),[\hat{V}_{ij}^I(s_1),\hat{P}_{3,i}^I(s)]]\rangle + \order{V^3}.
    \label{eq:dyson}
\end{equation}
Here $i,j,a,b$ are real-space site indices; $I$ signifies operators in the interaction picture. The expectation values are taken with respect to the initial state $\ket{\Phi}=\ket{3}^{\otimes N}$. Therefore, the first two terms vanish at time $s_0=t_0w/h$ and the third term contributes
\begin{align}
    P^{(2)}_{3,i}(s_0) &= \frac{1}{w^2}\sum_{j,j'\neq i} \int_0^{s_0} ds_1 \int_0^{s_1}ds_2 \Big[\langle \hat{V}_{ij'}^I(s_2) \hat{P}_{3,i}^I(s_0) \hat{V}^I_{ij}(s_1) \rangle + \langle \hat{V}_{ij}^I(s_1) \hat{P}_{3,i}^I(s_0) \hat{V}^I_{ij'}(s_2) \rangle \Big] \nonumber \\
    & = \frac{1}{w^2}\sum_{j,j'\neq i} \int_0^{s_0} ds_1 \int_0^{s_0}ds_2 \langle \hat{V}_{ij'}^I(s_2) \hat{P}_{3,i}^I(s_0) \hat{V}^I_{ij}(s_1) \rangle, 
    \label{eq:P_3_second_order}
\end{align}
noting that only the terms where $P_{3,i}^I(t_0)$ are in the middle of the interactions are non-zero. Additionally, only those terms from the real-space sum over $a$, and $b$ survive such that one of the site indices is always $i$. The second equality in Eq.~\ref{eq:P_3_second_order} comes after interchanging dummy variables $j\leftrightarrow j'$ and $s_1 \leftrightarrow s_2$ in the second integral. We can split Eq.~\ref{eq:P_3_second_order} into cases (a) $j=j'$ and (b) $j\neq j'$ and use dimensionless time $s=tw/\hbar$ giving
\begin{align}
    P^{(2)}_{3,i}(s_0) &= \frac{1}{w^2}\sum_{j\neq i} g_{ij}^2 \underbrace{\int_0^{s_0} ds_1 \int_0^{s_0}ds_2 \langle \hat{W}_{ij}^I(s_2) \hat{P}_{3,i}^I(s_0) \hat{W}^I_{ij}(s_1) \rangle}_{D+C \hspace{3mm} (j=j')} \nonumber\\
    & + \frac{1}{w^2}\sum_{j,j'\neq i;j\neq j'} g_{ij}g_{ij'} \underbrace{\int_0^{s_0} ds_1 \int_0^{s_0}ds_2 \langle \hat{W}_{ij'}^I(s_2) \hat{P}_{3,i}^I(s_0) \hat{W}^I_{ij}(s_1) \rangle}_{C \hspace{3mm} (j\neq j')}.
    \label{eq:integrals_A_B}
\end{align}
We can write $\hat{P}_{3,i}^I(s_0)$ as $\ket{3(s_0)_i}\bra{3(s_0)_i}$ which is the interaction picture time-evolved projection operator onto level $3$ of site $i$. We can then reduce the integrand in the second term of Eq.~\ref{eq:integrals_A_B} to
\begin{equation}
    \bra{\Phi}\hat{W}^I_{ij'}(s_2)\ket{3(s_0)_i}\bra{3(s_0)_i}\hat{W}^I_{ij}(s_1)\ket{\Phi} = \bra{3_i,3_{j'}}\hat{W}^I_{ij'}(s_2)\ket{3(s_0)_i,3_{j'}}\bra{3(s_0)_i,3_j}\hat{W}^I_{ij}(s_1)\ket{3_i,3_j},\nonumber
\end{equation}
letting us separate the integrals in the second term in Eq.~\ref{eq:integrals_A_B} to get
\begin{equation}
    P^{(2)}_{3,i}(s_0)\Bigg|_{j\neq j'} = \frac{1}{w^2}\sum_{j'\neq i, j'\neq j}g_{ij'}\Big[\int_0^{s_0}ds_2 \bra{3_i,3_{j'}}\hat{W}^I_{ij'}(s_2)\ket{3(s_0)_i,3_{j'}}\Big] \times \sum_{j\neq i}g_{ij}\Big[\int_0^{s_0}ds_1\bra{3(s_0)_i,3_j}\hat{W}^I_{ij}(s_1)\ket{3_i,3_j}\Big].
\end{equation}
The second integrand is the complex conjugate of the first and the two integrals multiplied give the number $C$. Similarly, we can write  $\hat{P}_{3,i}^I(s_0)\otimes\mathbb{1}_j=\sum_{\nu=1}^5\ket{3(s_0)_i,\nu_j}\bra{3(s_0)_i,\nu_j}$ where $\nu_j$ is the synthetic level index of site $j$. Using this, the first integral reduces to
\begin{align}
    &\int_0^{s_0}ds_1 \int_0^{s_0}ds_2 \sum_{\nu=1}^5\bra{3_i,3_j}\hat{W}^I_{ij}(s_2)\ket{3(s_0)_i,\nu_j}\bra{3(s_0)_i,\nu_j}\hat{W}^I_{ij}(s_1)\ket{3_i,3_j}\nonumber\\
    &=\sum_{\nu=1}^5 \int_0^{s_0}ds_2 \bra{3_i,3_j}\hat{W}^I_{ij}(s_2)\ket{3(s_0)_i,\nu_j}\int_0^{s_0}ds_1 \bra{3(s_0)_i,\nu_j}\hat{W}^I_{ij}(s_1)\ket{3_i,3_j}.
\end{align}
The $\nu=3$ term of the sum is just $C$ while we call the sum of the rest of the terms $D$. We numerically computed the integrals in Eq.~\ref{eq:integrals_A_B} to get $C\sim0.001$ and $D\sim 0.074$. Eq.~\ref{eq:integrals_A_B} can then be simplified to
\begin{equation}
    P^{(2)}_{3,i}(t_0) = \frac{1}{w^2}\Bigg[(C+D)\sum_{j\neq i}g_{ij}^2 + C\sum_{j,j'\neq i,j\neq j'}g_{ij}g_{ij'}\Bigg] =  \frac{1}{w^2}\Bigg[C\Big(\sum_{j\neq i}g_{ij}\Big)^2+D\sum_{j\neq i}g_{ij}^2\Bigg].
\end{equation}
Here, $C$ is the coherent contribution and $D$ is the incoherent contribution. We can see that the single-particle dynamics is dominated by the $D$ term. This can be interpreted as the interactions from different sites adding incoherently, akin to dissipative dynamics due to interaction with a bath. 

The perturbation theory arguments above only work when $V_0/w \ll 1$. Motivated by the result that the incoherent contribution dominates the perturbative dynamics, we now present a phenomenological model based on a Lindblad equation that captures the single particle synthetic level populations for regimes that extend to $V_0/w \lesssim 1.6$ (as shown by experimental data in Fig.~\ref{FIG:fig4}). In this model, we interpret the single particle dynamics as one-site system that interacts dissipatively with a bath composed of all the other sites. Seen from the perspective of the system site, the interaction amounts to synthetic level jumps during the quantum walk, causing dephasing and preventing a perfect population reduction of level $m=3$ at time $t_0$. We find that the Lindblad equation serves as an effective rate equation that successfully models the post-quench population in level $m=3$ observed in the experiment as shown in Fig.~\pref{FIG:fig4}{B} in the main text.

Formally, we focus on a given site $S$ (system) and treat all the other sites as bath $B$. At time $t_0$, one can see this from Eq.~\ref{eq:integrals_A_B} since $C$ is small. The total density matrix $\rho_{SB}(t)$ unitarily evolves under the model Hamiltonian in Eq.~\ref{eqn:ham}. To isolate the effects of the interaction term $\hat V$, we first go into the interaction frame of the synthetic site tunneling term $\hat w$ such that $\rho(t) = e^{i \hat w t} \rho_{SB}(t) e^{-i \hat w t}$ and $\hat V'(t) = e^{i \hat w t} \hat V(t) e^{-i \hat w t}$. Additionally, the initial membrane state in this picture can be written as $|\tilde \psi(0) \rangle = e^{-i \hat w t} |\psi(0)\rangle = \prod_i \otimes |\tilde 3 \rangle_i$. 

We are interested in the dynamics of the system $S$ and thus we focus on the density matrix $\rho_S(t)$ obtained after tracing out the bath sites such that $\rho_S(t) = \text{Tr}_B \{\rho(t)\}$. The dynamics of $\rho_S(t)$ thus becomes non-unitary and is modeled by the Lindblad equation under certain approximations. These are the Born and Markov approximations. The Born approximation states that the dynamics can be modeled as if the system and bath do not develop much correlations allowing us to write $\rho(t) = \rho_S(t) \otimes \rho_B$ where $\rho_B =  \bigotimes_{i \in B} |\tilde 3\rangle_i \langle \tilde 3|_i$. The Markov approximation states that the bath correlations decay much faster than the system dynamics. In our case, the Markov approximation is not strictly valid as the timescales for both system-bath and bath-bath interactions are controlled by the same interaction strength $V_0$. Despite this, we ignore any backaction of the bath onto the site and continue to derive a Lindblad master equation assuming these approximations to be valid. Our goal is to obtain an effective model that acts like a simple rate equation and captures the single particle synthetic level populations. 

Following the standard master equation derivation in~\cite{lindblad1,lindblad2}, we can write
\begin{equation}\label{speq;lindblad}
    \frac{d \rho_S(t)}{dt} = -\int_{0}^{\infty} dt' \text{Tr}_B \{[\hat V'(t),[\hat V'(t'),\rho_S(t')\otimes \rho_B]]\}.
\end{equation}
Only the terms in $\hat V(t)$ that include the site $S$ contribute in Eq.~\ref{speq;lindblad}. These terms are of the form $\hat V'_{Sj}$ for site $j$ within the bath where
\begin{equation}
    \hat V'_{Sj} (t') = V_0 \sum_{\tilde m} \frac{|\tilde m+1\rangle_S |\tilde m\rangle_j \langle \tilde m|_S \langle \tilde m+1|_j}{|S-j|^3} + \text{h.c.} = \sum_{\tilde m} V_{Sj}( S^+_{\tilde m} B^-_{j,\tilde m+1} + \text{h.c.}).
\end{equation}
Here $S^+_{\tilde m}$ ($B^+_{j,\tilde m}$) and $S^-_{\tilde m}$ ($B^-_{j,\tilde m}$) raise and lower a level along the synthetic dimension starting from level $\tilde m$ on site S (bath site $j$) and $V_{Sj} = V_0/|S-j|^3$. There are two powers of $\hat V'$ in Eq.~\ref{speq;lindblad} with an independent sum over the bath sites. For the bath part of the equation, this creates terms of the form
\begin{equation}
    \text{Tr}_B \{\sum_{j} B^\alpha_{j,\tilde m} \sum_{j'} B^\beta_{j',\tilde n} \rho_B \} .
\end{equation}
Here $\alpha,\beta \in \{+,-\}$. Since $\rho_B$ is still a product state in the interaction picture,
these terms are non-vanishing only when $\alpha \neq \beta$, $j = j'$ and $|\tilde m - \tilde n|=1$. Thus we only get one independent sum over the bath sites and the coefficient of the right hand side of Eq.~\ref{speq;lindblad} is proportional to
\begin{equation}\label{speq:sum1}
    \gamma = V_0^2 \sum_j \frac{1}{|S-j|^6}.
\end{equation}

The sum in Eq.~\ref{speq:sum1} can be analytically evaluated by approximating it as an integral in 2D in the limit of an infinite continuum system where $|S-j| = r$ and it ranges from $r=1$ to $r=\infty$ continuously. Doing this integral in polar coordinates, we get
\begin{equation}
    \gamma = V_0^2 \int_{0}^{2\pi} d\theta \int_{1}^{\infty}  \frac{r dr}{r^6} = \frac{V_0^2 \pi}{2}.  
\end{equation}
We need to relate this $\gamma$ to the average connectivity $\bar z$ to estimate how the quantum walk dephasing scales with $\bar z$. We can do this by evaluating the average connectivity $\bar z$ in this same continuum limit. We get
\begin{equation}
    \bar z = \int_{0}^{2\pi} d\theta \int_{1}^{\infty}  \frac{r dr}{r^3} = 2\pi.
\end{equation}
From this, we can write $\gamma = V_0^2 \bar z/4$ {and following Refs.~\cite{lindblad1,lindblad2}, the Lindblad master equation for the system site density matrix $\rho_S$ in the interaction frame becomes
\begin{equation}
    \label{eq:lindbladfinal}
    \frac{d\rho_S(t)}{dt} =  \frac{\gamma}{2 \pi w}\sum_{m,i} L_{m,i} \rho_S(t) L_{m,i}^\dagger - \frac{1}{2} \{L^\dagger_{m,i} L_{m,i}, \rho_S(t)\}
\end{equation}
where $m$ labels the synthetic index and $i \in \{1,2\}$. The operators $L_{m,i}$ are jump operators with $L_{m,1} = |m\rangle\langle m+1|$ and $L_{m,2} = L_{m,1}^\dagger$.}
One crucial point is that the {jump operator} coefficient $\gamma$ is proportional to $\bar z V_0^2$ as opposed to $(\bar z V_0)^2$.  This coefficient $\gamma$ controls the dephasing of the quantum walk on system site $S$ due to interactions with the bath. Thus we have extracted the dependence of this dephasing on the average connectivity $\bar z$. Consequently, we expect the $m=3$ level's population deviation at time $t_0$ to be proportional to $\bar z (V_0/w)^2$ in the $V_0/w \ll 1$ limit.  Fig.~\pref{FIG:fig3}{B} shows this population as a function of  $V_0/w$. In the small $V_0/w$ limit, the data for different particle numbers collapses when the x-axis is rescaled by $\sqrt{\bar z} V_0/w$ as shown in Fig.~\pref{FIG:fig3}{D}. {Additionally, Eq.~\ref{eq:lindbladfinal} can be used to model the post-quench populations in level $m=3$ as a function of $V_0/w$ in the free gas limit as shown by the solid lines in Fig.~\pref{FIG:fig4}{B} in the main text}.

\subsubsection{Role of synthetic dimension length in the small $V_0/w$ limit}

The plots in Fig.~\ref{FIG:fig4} denote the population of synthetic level $m=3$ at the second revival time, $t_2 = 2.3 \hbar \pi/w$. In the noninteracting limit, this represents the second time when the population perfectly returns to the $m=3$ level after time $t=0$. The time $t_2$ scales up as we increase the synthetic dimension size $p$. This would allow for more dephasing in the quantum walk, controlled by $t_2 V_0$. For $p=5$, $t_2 = 2.3 \hbar \pi/w$ while when $p=2$, $t_2 = 2 \hbar \pi/w$. Thus we expect enhanced dephasing in the $p=5$ case for the same value of $V_0/w$ due to a larger value of $t_2$. This is confirmed by the observation in Fig.~\ref{FIG:fig4} that population at second revival time thermalizes for lower values of $V_0/w$ when $p=5$ as compared to $p=2$.

\subsection{Effective hopping of bound pairs}

The main text describes isolated atom pairs at $V_0 \gg w$ as bound pairs that hop collectively along the synthetic dimension with rate $w_{\rm eff} = 2w^2/V_0$, the rescaling used in Fig.~\pref{FIG:fig2}{C}. For two atoms, the collective motion discussed above is a second-order process in $w/V_0$, and its rate can be found explicitly. The same order of perturbation theory also breaks pairs apart, as we show below.

We write $\ket{m,n}$ for the state with the first atom in synthetic level $m$ and the second in level $n$. The interaction $\hat V$ acts only when the two atoms occupy adjacent levels, where it exchanges $\ket{m+1,m}$ and $\ket{m,m+1}$, and it does not couple different doublets. Considering $\hat V$ alone, each doublet is therefore diagonalized by the symmetric and antisymmetric combinations
\begin{equation}\label{speq:symantisym}
\ket{S_{m}} = \frac{\ket{m+1,m} + \ket{m,m+1}}{\sqrt{2}} , \qquad
\ket{A_{m}} = \frac{\ket{m+1,m} - \ket{m,m+1}}{\sqrt{2}} ,
\end{equation}
with interaction energies $+V_0$ and $-V_0$, respectively. The pair states $\ket{m,m}$ and the separated states, those with $|m-n| \geq 2$, have zero interaction energy. All of these are eigenstates of $\hat V$, not of the full Hamiltonian, since the hopping $\hat w$ couples them to one another, as described below.

A single hop out of a pair state can be made by either atom, so $\hat w$ takes a pair state to the symmetric combinations only,
\begin{equation}\label{speq:pairhop}
\hat w \ket{m,m} = \sqrt{2}\,w \left( \ket{S_{m}} + \ket{S_{m-1}} \right) ,
\end{equation}
for $2 \le m \le 4$; for other $m$, the expression is similar, simply omitting terms that would cause the system to leave the five-level ladder. The pair states are never coupled to the antisymmetric states $\ket{A_m}$, since both $\hat w$ and $\hat V$ are symmetric under exchange of the two atoms. Each symmetric state $\ket{S_m}$ couples to the two neighboring pair states $\ket{m,m}$ and $\ket{m+1,m+1}$, so that the pair states and the symmetric states connecting them form a chain in which pair states at energy $0$ alternate with symmetric states at energy $V_0$, with every link having the coupling $\sqrt{2}\,w$:
\begin{equation}\label{speq:chain}
\ket{1,1} \leftrightarrow \ket{S_{1}} \leftrightarrow \ket{2,2} \leftrightarrow \ket{S_{2}} \leftrightarrow \ket{3,3} \leftrightarrow \ket{S_{3}} \leftrightarrow \ket{4,4} \leftrightarrow \ket{S_{4}} \leftrightarrow \ket{5,5} .
\end{equation}
Each symmetric state $\ket{S_m}$ is also coupled, with amplitude $w/\sqrt{2}$, to four separated states in which the atoms are two levels apart: $\ket{m+2,m}$, $\ket{m,m+2}$, $\ket{m+1,m-1}$, and $\ket{m-1,m+1}$.

For $V_0 \gg w$, the symmetric states are only virtually populated, and second-order perturbation theory gives the effective couplings among the degenerate zero-energy states. A coupling through an intermediate state has a magnitude given by the product of the two couplings divided by the intermediate-state energy $V_0$. Each segment $\ket{m,m} \leftrightarrow \ket{S_m} \leftrightarrow \ket{m+1,m+1}$ is a three-level $\Lambda$ system with coupling $\sqrt{2}\,w$ and intermediate-state energy $V_0$, so neighboring pair states are coupled with magnitude
\begin{equation}\label{speq:weff}
w_{\rm eff} = \frac{(\sqrt{2}\,w)^{2}}{V_0} = \frac{2w^{2}}{V_0} ,
\end{equation}
the pair hopping rate used in the main text. At the same order, each pair state is shifted down in energy by $2w^{2}/V_0$ for every symmetric state it couples to (two for $2 \le m \le 4$ and one for $m = 1, 5$), and it is coupled to the separated states $\ket{m\pm2,m}$ and $\ket{m,m\pm2}$ with magnitude $(\sqrt{2}\,w)(w/\sqrt{2})/V_0 = w^{2}/V_0$, which is the decay process considered above for $\bar z = 1$. A pair state is also coupled to $\ket{m+1,m-1}$ and $\ket{m-1,m+1}$, each of which is reached through two paths, via $\ket{S_m}$ and via $\ket{S_{m-1}}$. Both intermediate states lie at the same energy $V_0$, so the two contributions add, giving a coupling of magnitude $2w^{2}/V_0$.

All second-order couplings and energy shifts among the zero-energy states are therefore integer multiples of $w^{2}/V_0 = w_{\rm eff}/2$. A pair thus moves and dissolves on the same timescale, $\hbar/w_{\rm eff}$, and is bound only in the kinetic sense that moving it and breaking it each require a second-order process. Because the separated states are degenerate with the pair states and coupled to them at the same order, they cannot be eliminated, and the pair does not undergo a simple quantum walk on the five pair states alone. The common scale $w_{\rm eff}$ nonetheless sets the timescale of the pair dynamics, which motivates the rescaling of time used in Fig.~\pref{FIG:fig2}{C}.

Exact evolution of the two-atom Hamiltonian confirms this scaling. For a single atom initialized in $\ket{3}$, $P_3$ first vanishes at $t_{0} = h/(3\sqrt{3}w)$, i.e., $w t_{0}/\hbar \approx 1.21$, and first revives at $t_{r} = 3t_{0}$. For a pair initialized in $\ket{3,3}$, the first deep minimum of $P_3$ occurs at $w_{\rm eff} t/\hbar$ of order one, decreasing slowly from about $1.3$ at $V_0/w = 6$ to about $0.9$ at $V_0/w = 20$, and about $30\%$ of the population resides in separated states at this minimum over the same range. For the parameters of Fig.~\ref{FIG:fig2}, $V_0/w \approx 6$, the stretch factor $w/w_{\rm eff} = V_0/2w$ is close to $3$, so that $P_3$ of the pair reaches its first minimum ($P_3 \approx 0.03$ at $wt/\hbar \approx 3.8$) near $t_{r}$, when a single atom has completed its first revival. This coincidence with $t_r$ is specific to $V_0/w \approx 6$.

Finally, each pair state acquires a small first-order admixture of its neighboring symmetric states, with amplitude $\sqrt{2}\,w/V_0$ each, giving a population of about $4w^{2}/V_0^{2}$ in adjacent-level states. This appears as a fast, small-amplitude modulation at frequency $V_0/h$, as seen in the pair dynamics of Fig.~\ref{FIG:fig2}.

\subsection{Numerical simulations using TDVP}

For the numerical simulations, we use time-dependent variational principle (TDVP)~\cite{Haegeman_TDVP,PhysRevB.94.165116,PhysRevLett.131.150401}, a tensor network method that evolves matrix product states (MPS) by projecting the time-dependent Schrödinger equation onto the tangent space of the MPS manifold of fixed bond dimension, implemented using ITensors.jl library~\cite{SciPostPhysCodeb.4}. We use the two-site variant (2-site TDVP) to evolve the dipolar Hamiltonian (Eq.~\ref{eqn:ham}) using a truncation cutoff of $10^{-9}$ and set a maximum TDVP bond dimension of $\chi$ that leads to converged observables. The TDVP time step is $\delta t$, and we take $\delta t = 0.01 \hbar/w$ for all the simulations except for the simulations in Fig.~\ref{FIG:fig3} where we take $\delta t = 0.005 \hbar/w$.

\begin{figure}[h]
    \centering
    \includegraphics[width=0.98\linewidth]{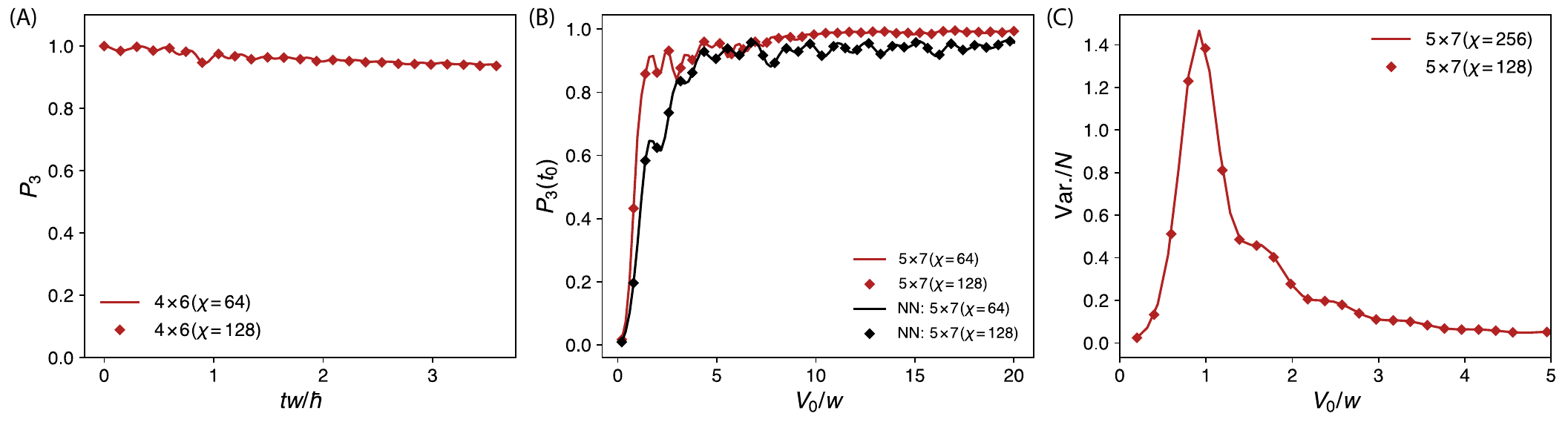}
\caption{\textbf{(A)}~TDVP convergence with bond dimension $\chi$ for Fig.~\pref{FIG:fig2}{B}'s $4 \times 6$ array dynamics of $P_3$. \textbf{(B)}~TDVP convergence with bond dimension $\chi$ for $P_3(t_0)$ vs $V_0/w$ as shown in Fig.~\pref{FIG:fig3}{B-D}. We show here that $P_3(t_0)$ at the first zero is converged with $\chi$. \textbf{(C)}~Same as (B) for Fig.~\pref{FIG:fig3}{F}. For the data in main text, we use $\chi=128$ for cases (A) and (B) and $\chi=256$ for case (C).}
\label{FIG:Fig2_TDVP_convergence}
\end{figure}

\begin{figure}[h]
    \centering
    \includegraphics[width=0.98\linewidth]{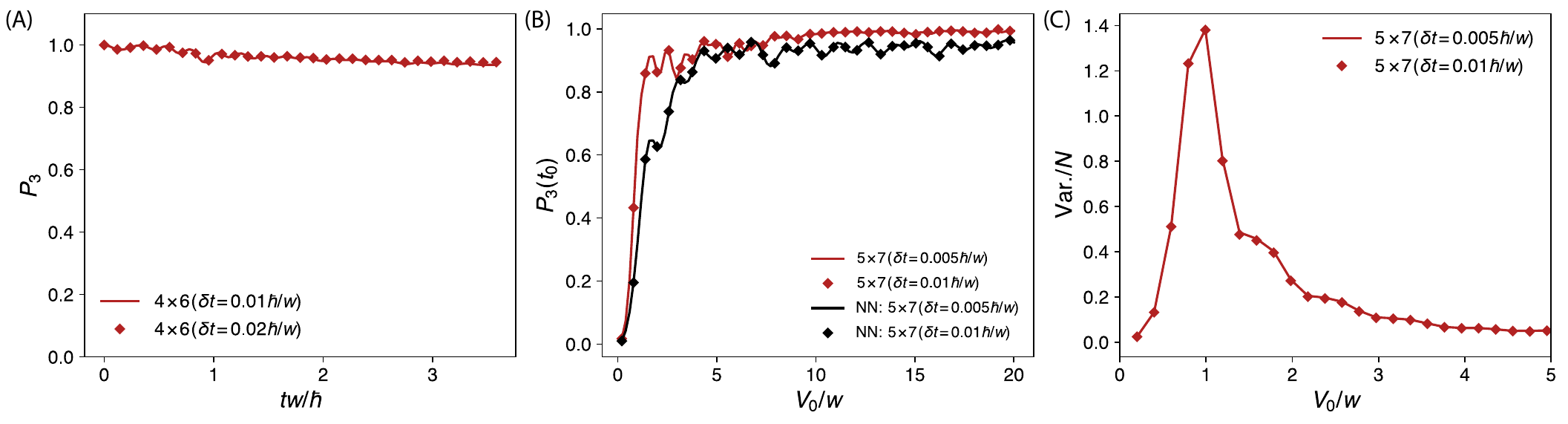}
\caption{Same as Fig.~\ref{FIG:Fig2_TDVP_convergence} showing convergence with the time step $\delta t$, setting $\chi=128$. We use $\delta t = 0.01 \hbar/w$ for Fig.~\ref{FIG:fig2}'s $4 \times 6$ array simulation and $\delta t=0.005\hbar/w$ for the Fig.~\ref{FIG:fig3}'s $5 \times 7$ array simulations.}
\label{FIG:Fig2_TDVP_dt_convergence}
\end{figure}

\begin{figure}
    \centering
    \includegraphics[width=1\linewidth]{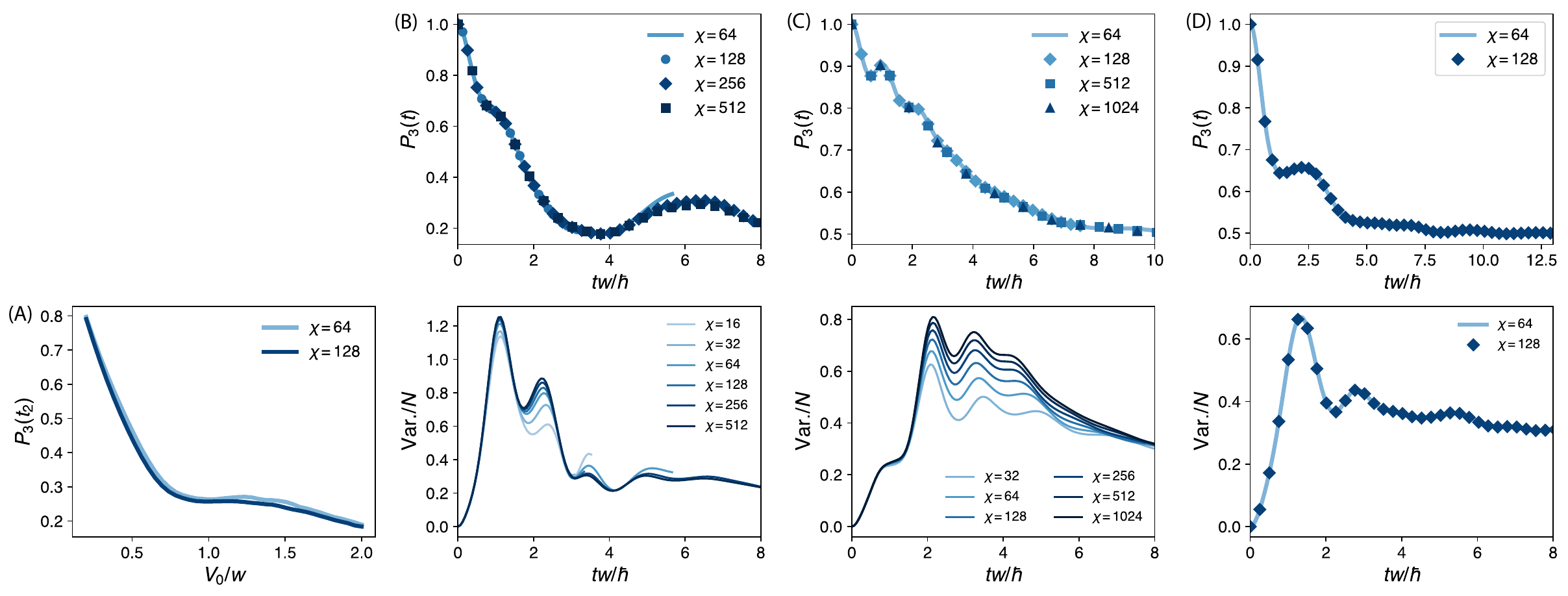}
\caption{\textbf{(A)}~TDVP convergence with bond dimension $\chi$ for Fig.~\pref{FIG:fig4}{B} of main text, where we use $\chi=128$. \textbf{(B)}~Same for Fig.~\pref{FIG:fig4}{C} of main text, where we use $\chi=512$. \textbf{(C)}~Same for Fig.~\pref{FIG:fig4}{D} of main text, where we use $\chi=1024$. \textbf{(D)}~Same for Fig.~\pref{FIG:fig4}{E} of main text, where we use $\chi=128$. In (B) to (D), upper panels show $P_3$ and lower panels $\text{Var.}/N$.}
\label{FIG:Fig4_TDVP_convergence}
\end{figure}

\begin{figure}
    \centering
    \includegraphics[width=1\linewidth]{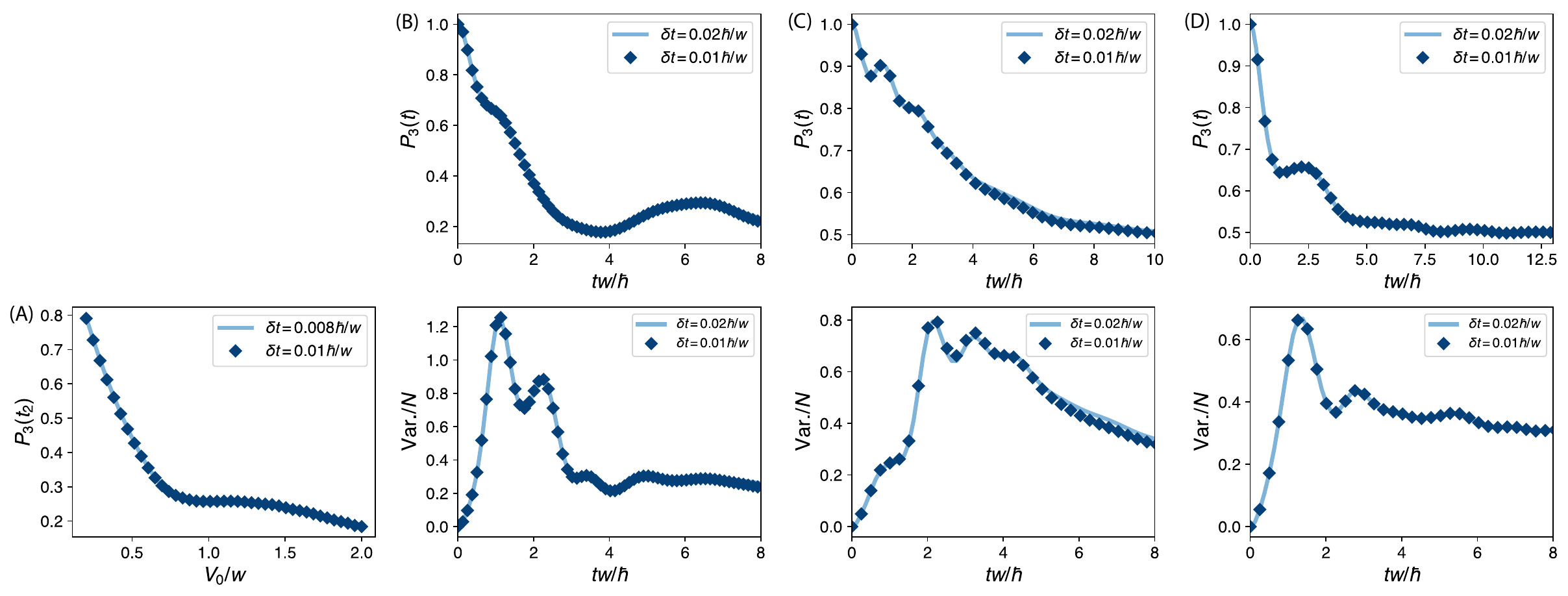}
\caption{Same as FIG.~\ref{FIG:Fig4_TDVP_convergence} showing convergence with the time step $\delta t$. We fix $\chi=128$ in (A), $\chi=512$ in (B), $\chi=1024$ in (C) and $\chi=128$ in (D). We use $\delta t=0.01\hbar/w$ for all the corresponding plots in the main text (Fig.~\ref{FIG:fig4}).}
\label{FIG:Fig4_TDVP_dt_convergence}
\end{figure}

TDVP simulation of the full $10 \times 12$ $5$-level system as realized by the experiment in Figs.~\ref{FIG:fig2} and \ref{FIG:fig3} is difficult computationally. We therefore perform our simulations on a $4 \times 6$ square lattice (for Fig.~\ref{FIG:fig2}) and on a $5 \times 7$ square lattice (for Fig.~\ref{FIG:fig3}) to approximate the experimental 5-level setup. To minimize boundary effects, we measure the population of the synthetic level $3$ at the central $2\times2$ atom array for the $4 \times 6$ simulation in Fig.~\ref{FIG:fig2} and at the central atom for the $5 \times 7$ array simulation in Fig.~\ref{FIG:fig3} \cite{Zhiyuan_finite_size}. The $\Sigma C^{33}/N$ and $\text{Var.}/N$ are measured considering all the atoms in the $5\times7$ array for Fig.~\pref{FIG:fig3}{F}.

The $5$-level system simulation studying the population of level $3$ vs $V_0/w$ at the second revival ($t_2$) in Fig.~\pref{FIG:fig4}{B} is done on a $4 \times 5$ square lattice measuring the average population over all sites. We report a qualitative agreement between the theory on a $4 \times 5$ array and experiment on a $8 \times 9$ array. The 5-level simulations studying the population and correlation dynamics at the thermalization regime in Fig.~\pref{FIG:fig4}{C} are done on a $5 \times 7$ square lattice approximating the experimental $8 \times 9$ setup. Since we compute the sum over connected correlations and variance in Fig.~\pref{FIG:fig4}{C} (lower), we measure the average population over all sites in Fig.~\pref{FIG:fig4}{C} (upper), instead of measuring at the central sites. The $2$-level dynamics simulations in Fig.~\pref{FIG:fig4}{D} and Fig.~\pref{FIG:fig4}{E} are done on an $8 \times 9$ square lattice and a $14$ site chain respectively. 

In Figs.~\ref{FIG:Fig2_TDVP_convergence} and \ref{FIG:Fig4_TDVP_convergence}, we show the convergence $\chi$ for all the TDVP data in the main text. All cases are highly converged with the exception of the 2D 2-level variance (Fig.~\pref{FIG:Fig4_TDVP_convergence}{C}, lower). Even here, errors for chi=1024 appear to be at most $\sim 4 \%$ level. Similarly, Figs.~\ref{FIG:Fig2_TDVP_dt_convergence} and \ref{FIG:Fig4_TDVP_dt_convergence} show convergence with $\delta t$ for all the TDVP simulations in the main text. In Fig.~\pref{FIG:Fig2_TDVP_convergence}{A}, we see that $\chi = 64$ and $128$ are well converged for the population of level 3 ($P_3(t)$) for Fig.~\pref{FIG:fig2}{B}'s $4 \times 6$ array dynamics. Fig.~\pref{FIG:Fig2_TDVP_dt_convergence}{A} shows that $P_3$ is also converged for $\delta t=0.01\hbar/w$ and $0.02\hbar/w$. In the main text, we present the simulation using $\chi=128$ and $\delta t=0.01\hbar/w$ with Hamiltonian parameters $w/h=0.475$~MHz and $V_0/h=2.53$~MHz. Since the dynamics only depend on the ratio $V_0/w$, for the remaining simulations, we take $w/h=1$~MHz.

In Figs.~\pref{FIG:Fig2_TDVP_convergence}{B} and \pref{FIG:Fig2_TDVP_dt_convergence}{B} we show $P_3(t_0)$ vs $V_0/w$ for $\chi=64$ and $128$ and $\delta t=0.01\hbar/w$ and $0.005\hbar/w$ ($\chi=128$) respectively. Instead of showing the time series at different $V_0/w$, these plots show that the population at the first-zero ($P_3(t_0)$) stays converged. We use $\chi=128$ and $\delta t = 0.005\hbar/w$ simulations for the data in the main text (Fig.~\pref{FIG:fig3}{B-D}). In Figs.~\pref{FIG:Fig2_TDVP_convergence}{C} and \pref{FIG:Fig2_TDVP_dt_convergence}{C} we show $\chi=256$ and $128$ and $\delta t = 0.01\hbar/w$ and $0.005\hbar/w$ ($\chi=128$) for $\text{Var.}/N$ at the first-zero vs $V_0/w$. We use $\chi=256$ and $\delta t=0.005\hbar/w$ for the data in the main text (Fig.~\pref{FIG:fig3}{F}).

We would like to note that the $V_0/w \ll 1$ (quantum-walk regime) and the $V_0/w \gg 1$ (bound membrane regime) are easy regimes for tensor network due to minimal entanglement growth. The hardest regime is the intermediate thermalization regime where we require larger bond dimensions to capture the dynamics faithfully. In Fig.~\pref{FIG:Fig4_TDVP_convergence}{B} (lower), we show the plot of $\text{Var.}/N$ vs $wt/\hbar$ in the intermediate regime for the 5-level $5 \times 7$ system using $\chi = 16, 32, 64, 128, 256$, and $512$. Since $\text{Var.}/N$ contains two-body correlators, it requires larger $\chi$ to get converged results. We see that $\chi=512$ is well converged for $\text{Var.}/N$. On the other hand, the population of level 3 ($P_3$) in Fig.~\pref{FIG:Fig4_TDVP_convergence}{B} (upper) stays well converged for $\chi=128$ even in this intermediate regime. In Fig. ~\pref{FIG:Fig4_TDVP_dt_convergence}{B}, we note that $\delta t = 0.01\hbar/w$ and $\delta t = 0.02\hbar/w$ simulations using $\chi=512$ are well converged. Hence, in the main text Fig.~\pref{FIG:fig4}{C}, we use $\chi=512$ and $\delta t=0.01\hbar/w$ with $V_0/w = 1.08$. In this intermediate regime, using a truncation cutoff of $10^{-9}$, the discarded weight per step grows up to $\order{10^{-3}}$ at the first-zero ($t_0$). Even though the discarded weight is not extremely small, $P_3(t)$, which is a single-site observable and $\text{Var.}/N$, which contains two-site observables remain very well converged even in this intermediate regime. 

\begin{figure}
    \centering
    \includegraphics[width=0.9\linewidth]{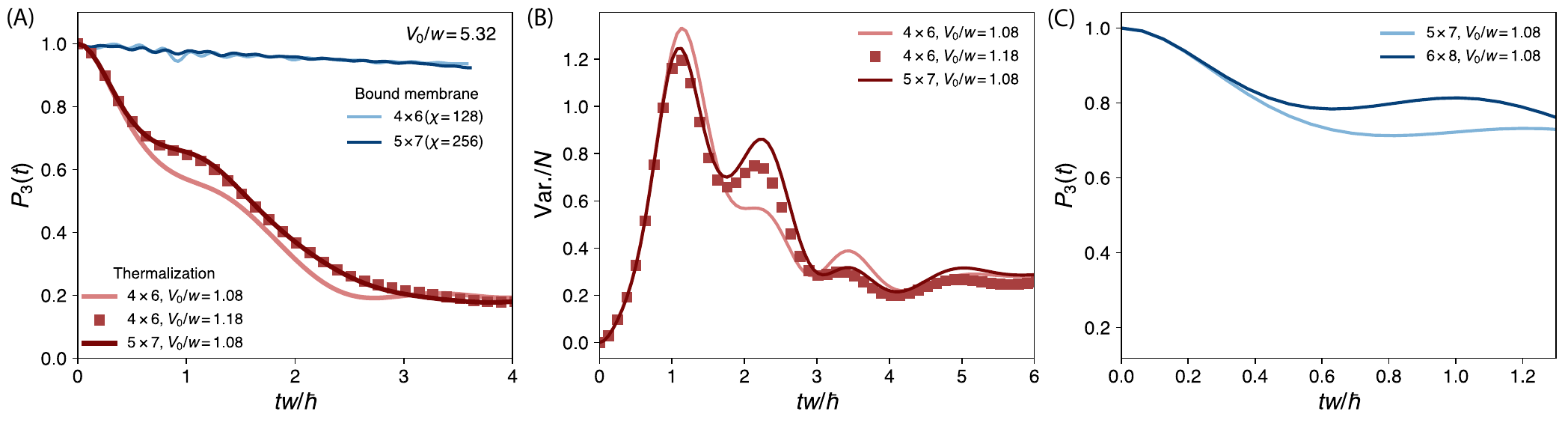}
\caption{\textbf{(A)}~Blue data: $P_3(t)$ at central $2\times2$ for $4 \times 6$ array simulation ($\chi=128$) and $P_3(t)$ at the central $3\times 3$ for $5 \times 7$ array simulation ($\chi=256$) showing minimal finite-size effects. Red data: $P_3(t)$ averaged over the entire array for $4 \times 6$ array at $V_0/w = 1.08$ and $1.18$ and $5 \times 7$ at $V_0/w=1.08$. $V_0/w=1.18$ has better agreement with experimental data for the $4 \times 6$ simulation. Finite-size effects are minimal when comparing $4 \times 6$ $V_0/w=1.18$ data with $5 \times 7$ $V_0/w=1.08$ data. \textbf{(B)}~Finite-size effects are minimal when plotting $\text{Var.}/N$ when comparing $4 \times 6$ $V_0/w=1.18$ data with $5 \times 7$ $V_0/w=1.08$ data. \textbf{(C)}~In the intermediate $V_0/w\sim1$ regime, the difference between $P_3(t_0)$ measured at the central $4 \times 4$ of a $6 \times 8$ simulation and $P_3(t_0)$ measured at the central atom of a $5 \times 7$ simulation is $\sim 0.04$ (where $t_0$ is the first-zero time). Hence, simulations in Fig.~\ref{FIG:fig3} have minimal finite-size effects.}
\label{FIG:Finite_size}
\end{figure}

For the 2-level 2D square lattice studies shown in Fig.~\pref{FIG:fig4}{D}, we simulate the full $8\times 9$ lattice using TDVP for $V_0/w = 0.98$. 
In Fig.~\pref{FIG:Fig4_TDVP_convergence}{C} (lower) we see a faithful $\chi$-convergence as we increase $\chi$ from $32$ to $1024$ for $\text{Var.}/N$, although small quantitative errors remain apparent for $\chi=1024$. The population data in Fig.~\pref{FIG:Fig4_TDVP_convergence}{C} (upper), on the other hand shows convergence even for $\chi=64$. Figure~\pref{FIG:Fig4_TDVP_dt_convergence}{C} shows the time step convergence. We use $\chi=1024$ and $\delta t=0.01\hbar/w$ with $V_0/w=0.98$ for the simulation in the main text (Fig.~\pref{FIG:fig4}{D}). The 2-level 1D simulations on a 14-site chain are easy for TDVP and in Figs.~\pref{FIG:Fig4_TDVP_convergence}{D} and \pref{FIG:Fig4_TDVP_dt_convergence}{D}, we show the $\chi$ and $\delta t$ convergence. We use $\chi=128$ and $\delta t = 0.01\hbar/w$ in the main text Fig.~\pref{FIG:fig4}{E}. The value of $V_0/w$ for the TDVP simulations of Fig.~\pref{FIG:fig4}{C to E} differ from the experimental $V_0/w$ and were chosen to reproduce the experimentally measured $P_3(t)$; the summed correlators (computed for all the pairs within $r\leq7d$) and variances were then computed with no further adjustments for all the three cases. We only show convergence of $\text{Var.}/N$, since that of the summed correlators follows.

In Fig.~\pref{FIG:fig4}{B} of the main text, we simulate a smaller $4 \times 5$ system using TDVP to plot the population at the second revival ($P_3(t_2)$) vs $V_0/w$ and show qualitative agreement with the experiment done on an $8\times 9$ system. In Figs.~\pref{FIG:Fig4_TDVP_convergence}{A} and \pref{FIG:Fig4_TDVP_dt_convergence}{A}, we show the $\chi$ and $\delta t$ convergence. Since we are showing qualitative agreement, we measure population of level-$3$ averaged over all the sites in the $4\times 5$ array. We use $\chi=128$ and $\delta t = 0.01\hbar/w$ for the data in the main text.

Throughout the main text, we simulate a smaller $4 \times 6$ or $5 \times 7$ system using TDVP to approximate a larger experimental setup for the 5-level studies. In Fig.~\ref{FIG:Finite_size}, we present a finite size analysis showing the bound membrane ($V_0/w\sim5$) regime and the intermediate thermalization ($V_0/w\sim 1$) regime. In Fig.~\pref{FIG:Finite_size}{A}, we see that $P_3(t)$ for a $4 \times 6$ array ($P_3$ measured at the central $2 \times 2$ atoms) and for a $5 \times 7$ ($P_3$ measured at the central $3 \times 3$) array are identical in the bound membrane regime. In Fig.~\pref{FIG:Finite_size}{C}, we see that $P_3$ at the first zero ($t_0$) differs by $\sim 0.04$ between simulations done on $5 \times 7$ (measured at the center) and $6 \times 8$ (measured at central $ 4\times 4$). Hence, finite-size effects are small for the simulations in Figs.~\ref{FIG:fig2} and \ref{FIG:fig3} of main text. In Fig.~\pref{FIG:Finite_size}{A,B}, we plot $P_3(t)$ (averaged over the entire lattice) and $\text{Var.}/N$ in the intermediate regime and show the comparison between simulations on a $4 \times 6$ and $5 \times 7$. $V_0/w=1.18$ best matches the experimental population data for the $4 \times 6$ simulation. We see that the $4 \times 6$ simulation using $V_0/w = 1.18$ has a good agreement with $5 \times 7$ simulation using $V_0/w=1.08$ for the variance.

We would like to note that we present simulations using only the 2-site TDVP (TDVP2). It is known that 2-site TDVP can have projection error when simulating long-range interacting systems. Global subspace expansions (GSE) \cite{PhysRevB.102.094315} methods followed by 1-site TDVP (GSE-TDVP1) have been used to mitigate projection errors in such systems; in particular, applying GSE-TDVP1 for the early steps (say $n_{\text{GSE}}$ steps) of the simulation followed by TDVP2 for the remainder of the simulation has been used in 2D dipolar interacting systems \cite{PhysRevLett.131.150401}. We have considered simulations using GSE-TDVP1 + TDVP2 with different $n_{\text{GSE}}$ steps (with $n_{\text{GSE}}=0$ corresponding to TDVP2) for both the 2-level and 5-level 2D simulations in the regime $V_0/w \sim 1$ and have observed no substantial differences. As a result, we have used TDVP2 for all our simulations.

\section{Additional data and analysis}

\subsection{Relationship to mean-field picture}

Within the experimental evolution, the full Hilbert space of the square lattice atom system is $5^{120} > 10^{83}$ and intractable computationally. Even accounting for symmetries of the problem, the full dimensionality is still unwieldy even for much smaller system sizes (i.e., a few dozen atoms). Thus, direct comparisons to exact diagonalization are largely impossible. As we present in the main text, numerical methods such as TDVP can be used to treat the dynamics of smaller systems at sufficiently short times. Alternatively, we can also make more heuristic comparisons, motivated by the apparent collapse of the dynamics (within certain regimes) of the data based on the real-space atom connectivity $z$ in Fig.~3 of the main text, and related recent studies~\cite{bensch2026observationfarfromequilibriumscalingtransient}. Specifically, for atom arrangements with a characteristic connectivity $z$, we can attempt to compare their behavior (dynamics, etc.) to an equivalent few-body system of $z+1$ (or its nearest integer value) atoms with all-to-all interactions.

Repeating from the main text, for our 2D 120-atom array, we can define the average array connectivity as
$\bar{z} = \frac{1}{N_\text{real}}\sum_j \sum_{i\neq j} (a/r_{ij})^3 \approx 6.5$ 
and also account for the Rydberg excitation fidelity ($\sim 90\%$) to find $\bar{z}_{2D}\approx 5.86$.
We can thus hope that the behavior of some observables may be captured by comparison to a seven-atom all-to-all-connected cluster with $z=6$.
Figure~\ref{FIG:figS10} provides a comparison between the experimental FG-QM data (measurements of $P_3$ at the short time $t_0$ as a function of $V_0/w$; same SPAM-corrected data as in Fig.~\pref{FIG:fig3}{B}) and theory, comparing to ED simulations for the pair and triple data sets and comparing to both TDVP simulations ($5 \times 7$ arrays, dashed burgundy line) and the fictitious all-to-all-connected 7-atom cluster (solid burgundy line). Somewhat amazingly, the all-to-all model does a very good job at capturing the behavior of this particular observable. We do note, however, that the all-to-all cluster does much worse for other observables, such as reproducing correlator behavior or capturing population relaxation at longer times.

\begin{figure}[h]
	\includegraphics[width=0.95\textwidth]{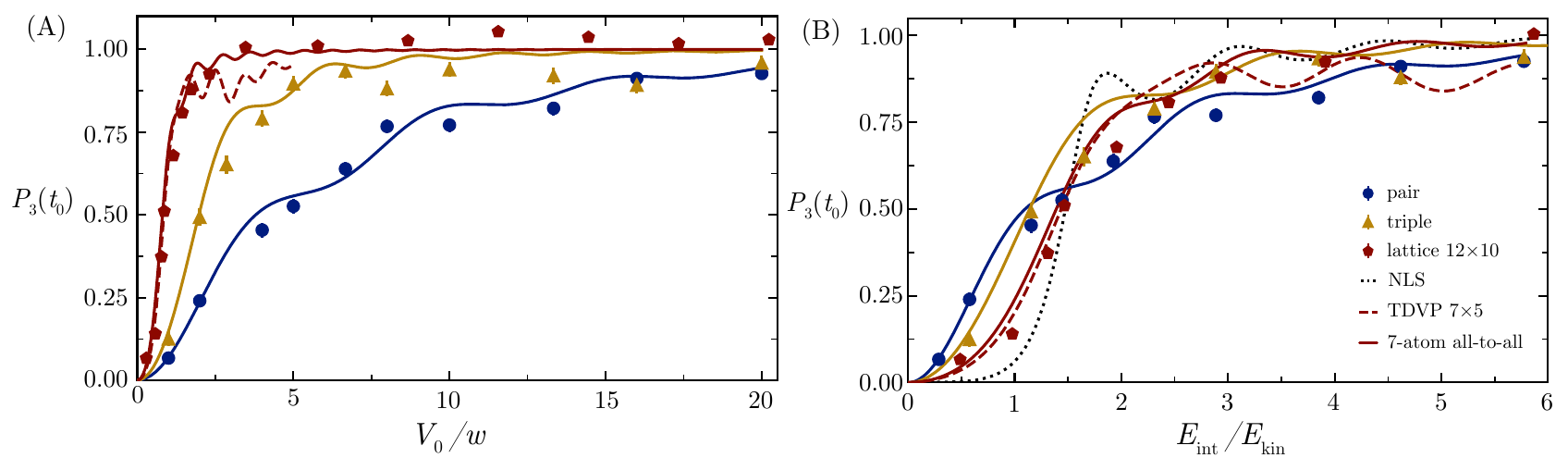}
\caption{\textbf{Synthetic dimension dynamics freezing for few- and many-atom real-space Rydberg arrays.} 
        \textbf{(A)}~The population of the $\ket{3} \equiv \ket{62S_{1/2}, m_{J}=+1/2}$ state measured at time $t_{0}$ following initialization and start of synthetic tunneling-driven dynamics. \textbf{(B)}~The data in (A) rescaled according to real-space nearest-neighbor number $z$ plotted alongside the solution to NLS-type equation (\ref{eqn:nls}). All data is identical to that presented in Fig.~\pref{FIG:fig3}{B,C}.}
\label{FIG:figS10}
\end{figure}

The (partial) success of the simple all-to-all cluster simulation further motivates an even simpler theory comparison: if one considers the limit of having $N \gg 1$ atoms with infinite-range (all-to-all) coupling, characterized by a finite collective interaction $U$, then in the $N \rightarrow \infty$ limit the model will be well-described by an
effective classical nonlinear 
Schr\"odinger (NLS) equation 
\begin{equation}\label{eqn:nls}
i \frac{d}{dt} \psi_{k} = w ( \psi_{k-1} + \psi_{k+1} ) + U ( \left| \psi_{k+1} \right| ^{2} + \left| \psi_{k-1} \right| ^{2}) \psi_{k} \ .
\end{equation}
Here, the modes $\psi_{k}$ correspond to the five internal Rydberg states, and one would set $U = z V_0$ to make a comparison between some given array with connectivity $z$ and the behavior of its
NLS or mean-field equivalent model. 
This treatment thus ignores all details of the real-space geometry, except for the connectivity $z$ (through its determination of $U$), which may be somewhat reasonable when considering collective dynamics of spins, in particular with long-ranged interactions in space (and when looking at first-moment observables).

In Fig.~\pref{FIG:figS10}{B}, we make such a comparison between the NLS-limit (black dotted line) dynamics and those of the data and other theory models. In comparing to the data trends, the theory curves with microscopic connections to the experiment (ED, TDVP, seven-atom all-to-all) certainly provide a more faithful description. However, in comparing the various all-to-all curves (2 atoms, 3 atoms, 7 atoms, and the $N \rightarrow \infty$ NLS curve), one clearly sees how the response curve of $P_3$ vs. $E_\text{int}/E_\text{kin}$ sharpens with increasing particle number. This sharpening of the nonequilibrium response helps to motivate how the NLS simulation can provide a simple estimate for the critical $E_\text{int}/E_\text{kin}$ ratio separating the FG and QM regimes, which we describe now in the following Section.

\subsection{Mean-field estimate of the FG--QM crossover}

The dashed vertical line in Fig.~\pref{FIG:fig3}{C} marks an estimate of the crossover between free-gas and membrane behavior obtained from the mean-field equation~\eqref{eqn:nls}. In this description each atom's synthetic-space amplitudes $\psi_k$ ($k = 1,\ldots,5$) hop with amplitude $w$ and acquire a nonlinear energy shift $zV_0\,(|\psi_{k+1}|^{2} + |\psi_{k-1}|^{2})$ from the average occupation of neighboring synthetic levels. The real-space geometry enters only through the connectivity $z$, so the dynamics depend on the single parameter $zV_0/w$ (or a proportional quantity, such as $E_{\rm int}/E_{\rm kin} = zV_0/(2\sqrt{3}w)$), and one curve can be compared to the behavior of pairs, trimers, and arrays.

\begin{figure}[h]
    \includegraphics[width=0.6\textwidth]{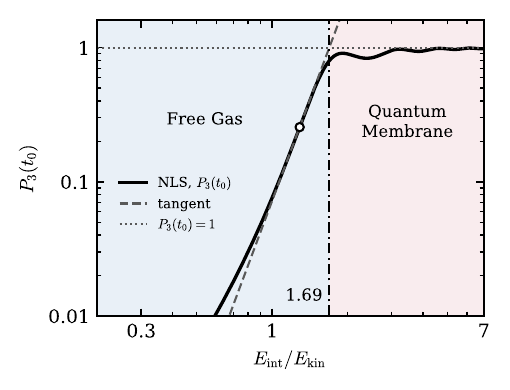}
    \vspace{-0.4cm}
\caption{\label{FIG:nlscrossover} \textbf{Mean-field estimate of the FG--QM crossover.}
        $P_3(t_0)$ from Eq.~\eqref{eqn:nls} versus $E_{\rm int}/E_{\rm kin} = zV_0/(2\sqrt{3}\,w)$ (solid line). The dashed line is the tangent at the steepest point of the log--log rise (open circle), and the dotted line is $P_3(t_0) = 1$. Their intersection, $E_{\rm int}/E_{\rm kin} = 1.69$ (dash-dotted line), is the crossover shown in Fig.~\pref{FIG:fig3}{C}.}
\end{figure}

We solve Eq.~\eqref{eqn:nls} with $\psi_k(0) = \delta_{k,3}$ and evaluate $P_3(t_0) = |\psi_3(t_0)|^{2}$ at $t_0 = h/(3\sqrt{3}w)$, the time at which a non-interacting atom first fully leaves $\ket{3}$. The result is shown in Fig.~\ref{FIG:nlscrossover}. For weak interactions, $P_3(t_0)$ grows as a power of $E_{\rm int}/E_{\rm kin}$. Its local power-law exponent on a log--log scale, $d\ln P_3(t_0)/d\ln(E_{\rm int}/E_{\rm kin})$, which does not depend on the base of the logarithm, increases up to a maximum of $5.0$ at $E_{\rm int}/E_{\rm kin} = 1.29$, where $P_3(t_0) = 0.26$.
For strong interactions, the nonlinear shift prevents population from leaving $\ket{3}$ within $t_0$, and $P_3(t_0)$ saturates near unity. We define the crossover as the intersection of the tangent at the steepest point of the rise with $P_3(t_0) = 1$, finding

\begin{equation}\label{eqn:nlscrossover}
\left( \frac{E_{\rm int}}{E_{\rm kin}} \right)_{\rm c} = 1.69 , \qquad \left( \frac{zV_0}{w} \right)_{\rm c} = 5.86 .
\end{equation}

This value is the dashed line in Fig.~\pref{FIG:fig3}{C}. Since Eq.~\eqref{eqn:nls} is a mean-field description, it does not reproduce the measured $P_3(t_0)$ in detail (see Fig.~\ref{FIG:figS10}); it is used only to make a simple prediction for where the FG-QM crossover should occur.

\subsection{Real-space evolution of connected correlators}

Figure~\ref{FIG:fig6} shows how the growth and decay of correlations (connected correlations and state $\ket{3}$ population variances), as appears in Fig.~4(C to E) of the main text, is accompanied by the spreading of correlations in space. We furthermore show the full histogram of single-shot (uncorrected) $N_b$ measures. Columns (A) to (C) of Fig.~\ref{FIG:fig6} relate, respectively, to the 2D array 5-state data, the 2D array 2-state data, and the 1D array 2-state data.

\begin{figure*}[!b]
    \vspace{-0.25cm}
	\includegraphics[width=0.8\textwidth]{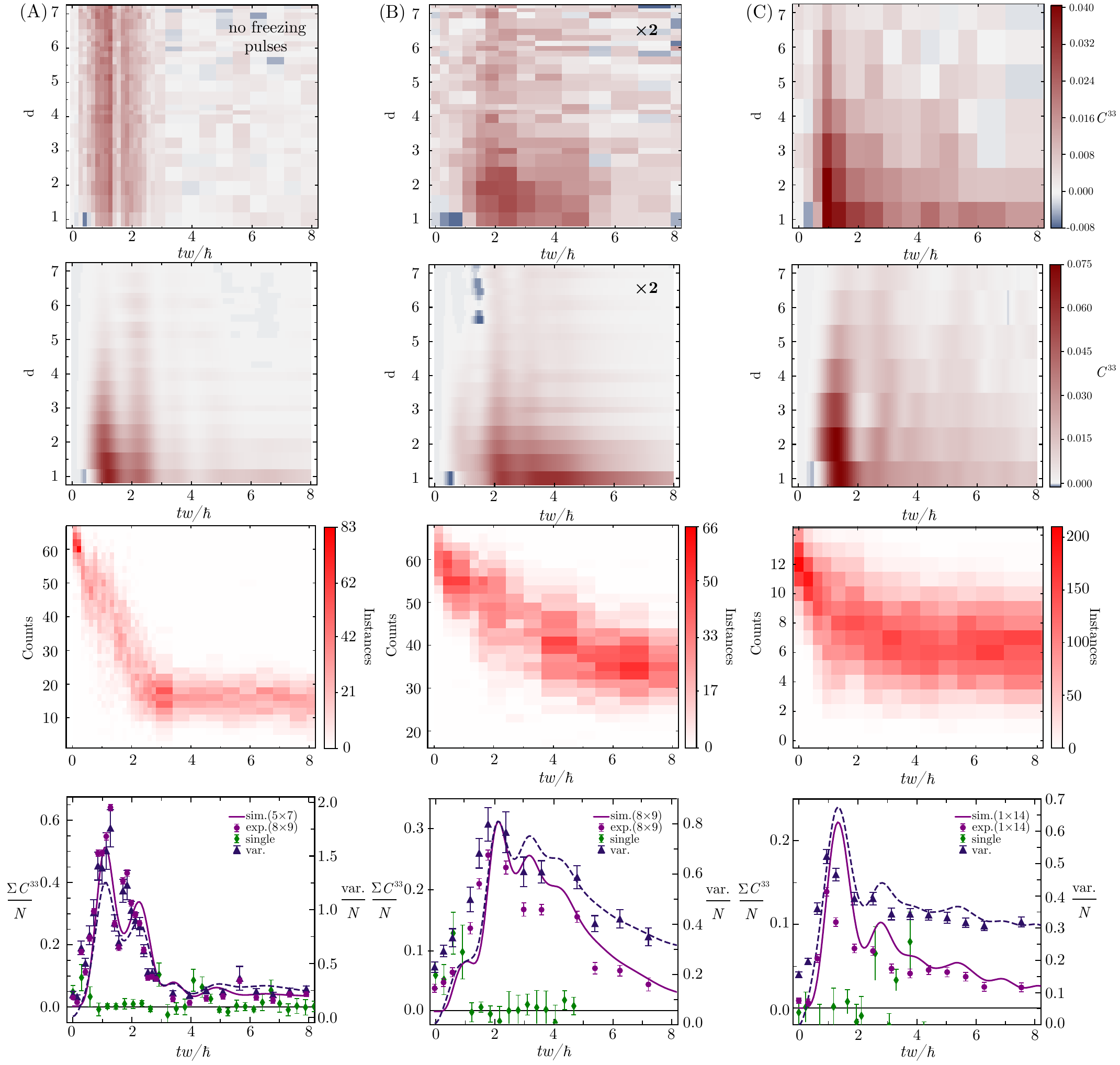}
        \centering
\caption{\textbf{Spatial and temporal growth of connected correlators and distributions of bright detections for the data of Fig.~\pref{FIG:fig4}{C to E}.}
        Columns: \textbf{(A)}~five-level 2D square-lattice array of Fig.~\pref{FIG:fig4}{C}, $V_0/w=1.20(1)$, realized experimentally without freezing pulses to immobilize interaction exchanges before readout; \textbf{(B)}~two-level 2D XY model of Fig.~\pref{FIG:fig4}{D}, $V_0/w=1.20(1)$; \textbf{(C)}~two-level XY model in 1D arrays of 14 atoms of Fig.~\pref{FIG:fig4}{E}, $V_0/w=2.88(3)$. Rows (top to bottom): measured connected correlator $C^{33}$ as a function of distance $d$, in units of the nearest-neighbor spacing, and evolution time $tw/\hbar$; corresponding TDVP simulations, with $V_0/w=1.08$ on a $5 \times 7$ array in (A), $V_0/w=0.98$ on an $8\times9$ array in (B), and $V_0/w=1.75$ on a $1\times14$ array in (C), where the color bars apply to all columns and panels marked $\times2$ are shown with the color scale multiplied by 2; measured histograms of the number of bright $|3\rangle$ detections per snapshot versus $tw/\hbar$, in (C) counted per chain, with the two chains of each snapshot treated as separate samples, with color indicating the number of instances; and reproduction of the summed connected correlator $\Sigma C^{33}/N$ (circles, left axis) and the variance $\mathrm{var}/N$ of the bright counts (triangles, right axis) from Fig.~\pref{FIG:fig4}{C to E} (lower), with single-atom controls (green).}
\label{FIG:fig6}
\end{figure*}

While only global measures are shown in the main text, we additionally plot the temporal evolution of distance-dependent connected correlations for both data and theory. Starting from an uncorrelated paramagnetic state where all atoms are initialized in $\ket{3}$, correlations can begin to build up with the quench of the hopping terms (transverse fields). While the global state populations, mean $P_3$ values, summed connected correlators, and $P_3$ variances are all completely fixed once the hopping terms are extinguished after some quench duration, the spatial distribution of correlations can continue to evolve under the influence of dipolar interactions. Thus, to measure the spatial distribution of  state $\ket{3}$ connected correlations ($C^{33}$) after some microwave-gated evolution time, we apply rapid ``freezing pulses'' to move population away from states that host dipolar interactions with state $\ket{3}$. We applied such freezing pulses when taking the data in columns (B) and (C) for the two-level system dynamics, allowing for a full comparison between experiment and theory in those cases. However, we note that freezing pulses were absent from our five-state data in Fig.~\pref{FIG:fig6}{A} [similarly for the inset to main text Fig.~3(F)], such that correlations could continue to spread out in space during the hundreds of ns between the end of our microwave-driven population dynamics and the subsequent optical de-excitation of state $\ket{3}$. 

With this important caveat regarding the distance-dependence of correlations in the top panel of column (A), we can still comment on the general agreement between theory and experiment. First, we can note that in all cases the growth of nearest-neighbor correlations is delayed with respect to those at longer range, with a negative correlation (blue color) built up at short times in both experiment and theory. For the two-state data, we find overall good qualitative agreement between theory and experiment, characterized by a fairly rapid spreading of correlations over the extent of the array (i.e., over separations of up to 7 sites) on timescales of just $t \approx \hbar/w$, followed by a decay of correlations at long range and an apparent persistence of short-range correlations over the timescales explored.

As mentioned above, the variance, the summed correlator $\Sigma C^{33}/N$, and the $N_b$ distributions are essentially frozen in place once the microwaves are extinguished, such that they are robust even in the absence of applied freezing pulses. Inspection of the bottom two rows reveals that the dynamics of the variances and summed correlators are reflected in the apparent growth in the width of the $N_b$ (counts) distributions on intermediate timescales.

\end{widetext}
\end{document}